\documentclass[11pt]{article}
\usepackage[a4paper,margin=2.3cm]{geometry}
\usepackage{lmodern}\usepackage[T1]{fontenc}
\usepackage{amsmath,amssymb,graphicx,booktabs,microtype}
\usepackage[numbers,sort&compress,super]{natbib}
\usepackage{xurl}
\usepackage[hidelinks]{hyperref}
\usepackage{caption}

\newcommand{\norb}{n_{\mathrm{orb}}}
\newcommand{\figdir}{figures}
\newcounter{snote}
\newcommand{\snote}[2]{\refstepcounter{snote}\section*{Supplementary Note \thesnote: #1}\label{#2}}

\title{A drift toward complexity sustains the novelty of inorganic crystal prototypes}
\author{Yue Li\\[0.4em] {\normalsize Nanyang Technological University, 50 Nanyang Avenue, Singapore 639798, Singapore}\\[0.2em] {\normalsize Correspondence: yueli@ntu.edu.sg}}
\date{}

\begin{document}
\maketitle

\begin{abstract}
\noindent Whether new kinds of crystal structure are running out matters for discovery and judging computed crystals. In a learned embedding, entries opening new communities became eighteen times rarer after the 1930s. We dated 49,224 experimental, ordered inorganic structures (1913--2016) and labelled each by its prototype: space group and occupied Wyckoff positions decorated by elements. At this resolution about one new material in three has founded a prototype since the 1970s, without decline, whereas the record in random order declines by 38\%; drift toward more elements and Wyckoff orbits explains over half of this difference. Saturating coarse labels reproduce the steep fall; a second, largely overlapping record and canonical or coordination-refined labels agree. Within classes of complexity, novelty of compounds of three or more elements fell with the number of materials already reported in the class, predicting later decades better than calendar time. Persistence of the recent rate forecast the second record's novelty in 2017--2026 within 8\%, and this use law, given the classes of new materials, that of 2025--2026 within 9\% in a blind test; richness estimators underpredicted 1.4--1.7-fold. At matched mix, GNoME yields 14\% fewer distinct new frameworks per structure than experiment, and computed Materials Project entries 33\% more.
\end{abstract}

\section*{Introduction}

Inorganic chemistry files its compounds under structure types: rock salt, perovskite, spinel, ThCr$_2$Si$_2$. A type is the template for chemical substitution\cite{Hautier2011}, the entry of prototype encyclopaedias and of high-throughput libraries\cite{Mehl2017,Hicks2021,Jain2013}, and the reference against which a predicted or generated crystal is called new\cite{Merchant2023,Cheetham2024,Zhang2026,Negishi2026}. The Inorganic Crystal Structure Database (ICSD) assigns 80\% of its entries to 9,015 structure types\cite{Zagorac2019,Allmann2007}. A common reading of such numbers is that the types are largely known and that new ones are now rare\cite{Zhang2026}, and most crystals proposed by generative models turn out to be substitutions within known prototypes\cite{Negishi2026}. Whether the repertoire is in fact limited has not been established\cite{Hu2026}.

That reading concerns a rate. The closest measurement replays the ICSD in a learned structural embedding: the share of entries opening a new structural community fell from 34\% in the 1930s to 2\% in the 2010s, although from the 1970s it exceeds the share obtained when the publication years are permuted at random\cite{Nguyen2026}. Censuses count the types that exist\cite{Allmann2007,Mehl2017,Hicks2021,Asher2026}, and discovery has been traced through the network of thermodynamic tie-lines\cite{Aykol2019}. Mineralogy predicts how many minerals remain to be found with species-richness estimators\cite{Hystad2015,Hazen2015,Hazen2016} and has documented a rise of structural complexity\cite{Krivovichev2013,Krivovichev2018,Krivovichev2022}, seen also in the information content of inorganic structures since 1920\cite{Kaussler2021}. The growth of chemical space and of natural-product scaffolds has been dated\cite{Llanos2019,Pye2017}, and ideas are reported to be getting harder to find\cite{Bloom2020,Jones2009,Chu2021} and papers and patents less disruptive\cite{Park2023}. Three questions remain open: whether new structures are becoming rarer at the resolution at which structure types are defined, what sustains the excess over random order, and whether the rate can be forecast from the past alone.

Here we measure, over 49,224 dated experimental structures, the probability that a newly reported compound founds a structure of a kind not seen before, at two crystallographic resolutions: the framework (the space group with its occupied Wyckoff positions) and the prototype (the framework decorated by elements). At these resolutions the rate has declined far less than the same record in random order, and for prototypes not at all since the 1970s, whereas coarse labels that saturate decline as steeply as learned communities. A drift toward compounds with more elements and more orbits accounts for over half of the difference between the observed and the shuffled trend for prototypes, and a third for frameworks; within classes of complexity, novelty has fallen with the use of each class. Richness estimators, which treat the record as exchangeable, fail in back-tests, whereas persistence and this use law forecast later years, including materials reported in 2025--2026 after the rules had been fixed. Distinct new frameworks per structure, at matched composition and complexity, then separate catalogues of computed crystals.

\section*{Results}

\subsection*{A dated record at two resolutions}

We took the 51,568 entries of the Materials Project (MP)\cite{Jain2013} that are linked to an ICSD record\cite{Belsky2002}, dated each by the earliest publication year among its literature references, and removed the 11 undated entries and the 2,333 flagged as theoretical, which are calculated structures deposited in the ICSD. This leaves 49,224 experimentally determined, ordered inorganic structures from 33,233 publications, dated 1913--2016 (Methods); the last two years are incomplete.

\begin{figure}[tp]
\centering
\includegraphics[width=\textwidth]{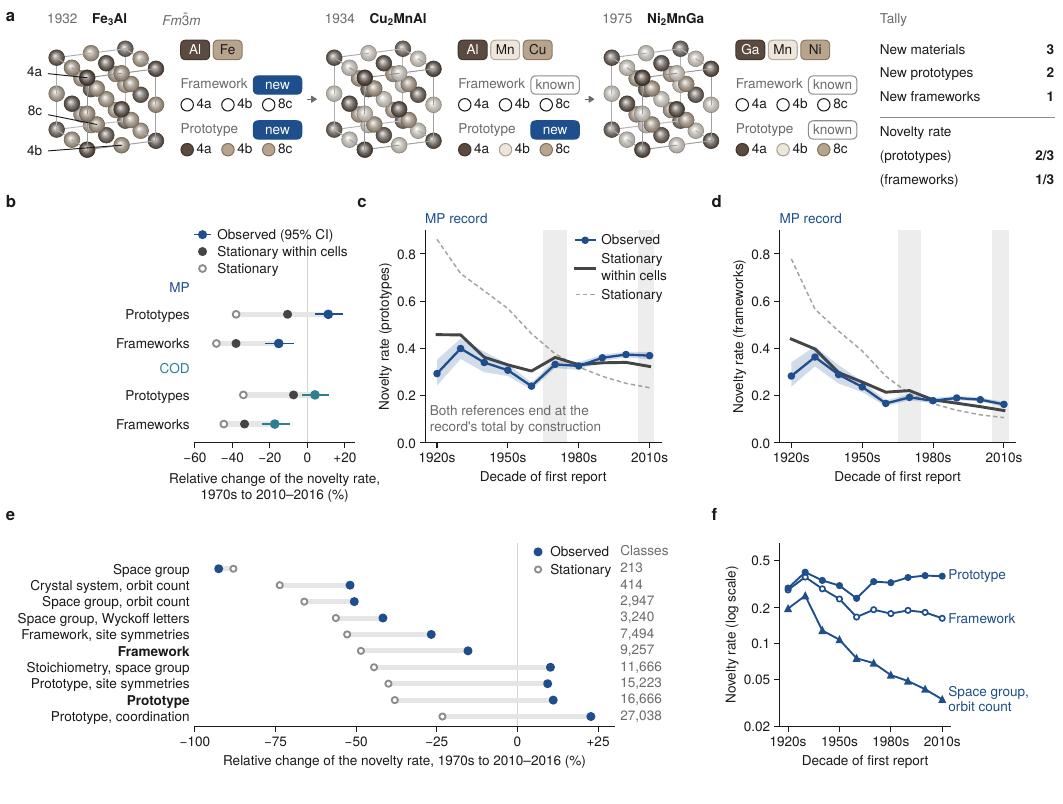}
\caption{\textbf{Novelty has declined far less than random order implies.} \textbf{a}, How a report is classified, shown with three reports on one framework of the record (space group $Fm\bar{3}m$, Wyckoff positions $4a$, $4b$, $8c$; chips of one shade stand for one element of a compound). Fe$_3$Al founds the framework and a prototype; Cu$_2$MnAl decorates the known framework in a new way and founds a second prototype; Ni$_2$MnGa adopts a known prototype. \textbf{b}, Relative change of the novelty rate from the 1970s to 2010--2016 in the MP and COD records, observed (navy and teal; bars, 95\% confidence intervals from a bootstrap over publications) and expected for the same record in random order (stationary; open grey) and in random order within the cells of the grid of orbit count and element count (Fig.~\ref{fig2}c), each cell keeping its own dates (filled grey). \textbf{c}, Share of each decade's newly reported materials that found a new prototype in the MP record (band, 95\% confidence interval) with the two expectations, which are conditional on the labels and abundances of the complete record and therefore end at its total; shading marks the decades compared in \textbf{b}. \textbf{d}, The same for frameworks. \textbf{e}, Relative change from the 1970s to 2010--2016, observed (navy) and stationary (open grey), for ten labels of the MP record in order of resolution, with their numbers of classes; site symmetries name each orbit by its multiplicity and site-symmetry type instead of its Wyckoff letter, and coordination refines every orbit by the coordination number of its atoms. \textbf{f}, Novelty rate by decade for three of these labels (log scale): with the space group and the orbit count the rate falls from 0.25 in the 1930s to 0.03, with the prototype only from 0.40 to 0.37. The 34 materials dated before 1920 are counted with the 1920s; the 2010s are 2010--2016.}
\label{fig1}
\end{figure}

Each structure received two labels from its space group and occupied Wyckoff positions, found with spglib\cite{Togo2024} (Fig.~\ref{fig1}a). The \emph{framework} is the space group with the multiset of occupied Wyckoff positions, so that structures with the same framework are isopointal\cite{LimaDeFaria1990}. The \emph{prototype} adds the anonymous stoichiometry and which kind of atom sits on which position, in the manner of AFLOW prototype labels\cite{Mehl2017,Hicks2021}. The record holds 16,666 prototypes on 9,257 frameworks. Two-thirds of the prototypes are represented by a single material; the 5,453 that recur are the nearest counterpart of ICSD structure types, which require at least three compounds, sometimes two\cite{Allmann2007}. The \emph{novelty rate} of a period is the share of its newly reported materials that found a new prototype, or a new framework; we call such materials founders. We describe complexity by the number of occupied Wyckoff orbits, $\norb$, and the number of elements.

These are operational labels, not structure types in the strict sense. They split one arrangement when equivalent descriptions carry different Wyckoff letters or a small distortion changes the symmetry found, and they merge isopointal structures whose atomic arrangements differ. We test splits that come from the choice of setting with labels made canonical over the normaliser of each space group, bound the remaining splitting with repeated determinations of the same compounds and merging with labels refined by the coordination number of every orbit, and repeat the main comparison on a ladder of coarser and finer labels (Supplementary Notes~\ref{note:labels}, \ref{note:stability} and \ref{note:resolution}).

\subsection*{Novelty has declined far less than random order implies}

Since 1970 the novelty rate for prototypes has not declined (Fig.~\ref{fig1}c). It was 0.33 in the 1970s and 0.37 in 2010--2016 (95\% confidence interval 0.35--0.39), after 0.24 in the 1960s. The rate for frameworks fell by 15\%, from 0.193 (0.181--0.206) to 0.163 (0.153--0.174) (Fig.~\ref{fig1}d).

As a reference we use the same record in random order, which keeps every label and its number of materials but removes the history: exchangeable sampling of a fixed reservoir, whose expectation is exact (Methods; Supplementary Note~\ref{note:null}). It is a yardstick, not a model that anyone holds. Under it the novelty rate falls from 0.38 in the 1970s to 0.23 in 2010--2016 for prototypes ($-38\%$) and from 0.21 to 0.11 for frameworks ($-49\%$), against observed changes of $+11\%$ and $-15\%$ (Fig.~\ref{fig1}b). Because the reference is built from the labels and abundances of 2016 and ends where the record ends, an early deficit of the observed curve, when work returned to a few simple types, forces a later excess (Supplementary Fig.~\ref{fig:accum}), and any record whose rate does not decline, such as one founding labels with constant probability, exceeds it late. The forecasts fitted to the past alone, tested below, do not depend on the end point. We measure trends from the 1970s because the 1960s are a trough of the aggregate rate.

A singleton label could be a split without chemical content. Founders of prototypes that a second material adopts within ten years numbered 0.07--0.09 per material in every decade from the 1960s to the 2000s, whereas the stationary reference falls from 0.09 to 0.02; in the merged record they numbered 0.06 in 2010--2014, against 0.01 (Supplementary Fig.~\ref{fig:templates}a,b and Note~\ref{note:recur}). The share of new prototypes that recur fell from 32\% to 20\%: the record founds more singletons, but reusable templates no less often, and more complex ones, whose median orbit count rose from 6 to 11 (Supplementary Fig.~\ref{fig:templates}c, with examples in d--i).

The excess over the reference is not a property of one resolution (Fig.~\ref{fig1}e; Supplementary Table~\ref{tab:ladder}). On a ladder of ten labels, from the space group (213 classes) to the prototype refined by coordination (27,038), the observed change from the 1970s to 2010--2016 exceeds the stationary one at every level above the space group, by 15 to 55 percentage points; the space group alone is exhausted under both. Coarse labels decline steeply because they saturate: with the space group and the number of orbits the rate falls from 0.25 in the 1930s to 0.03 in 2010--2016, of the order reported for learned communities\cite{Nguyen2026}, whereas the prototype rate falls from 0.40 to 0.37; like the communities, even these labels decline less than their stationary references.

\subsection*{The record has drifted toward complex, multi-element structures}

\begin{figure}[tp]
\centering
\includegraphics[width=\textwidth]{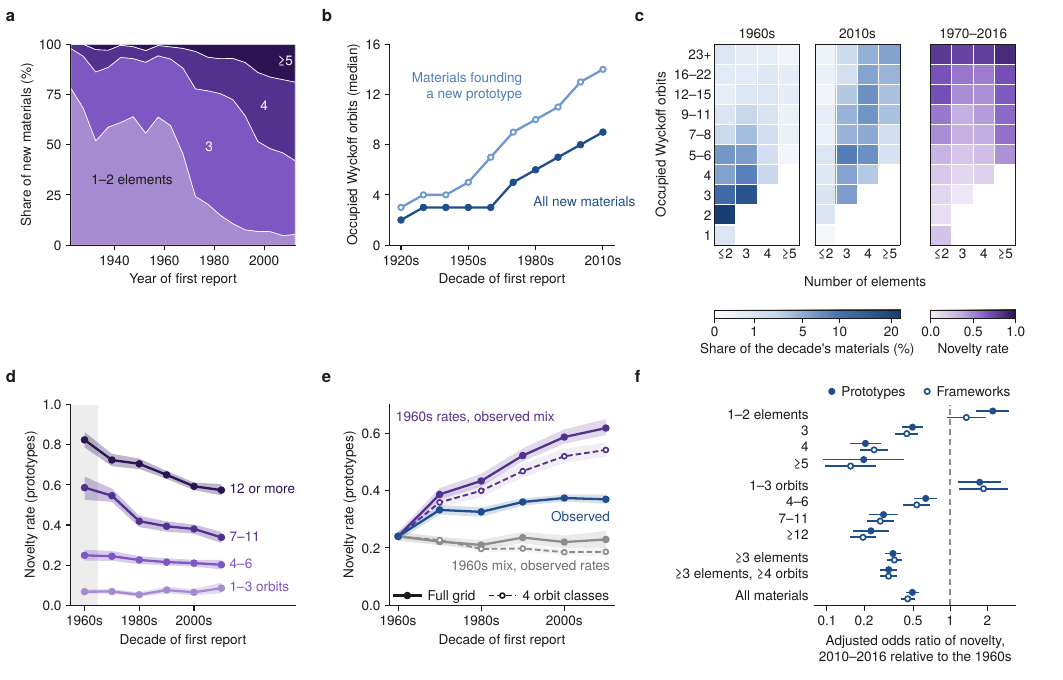}
\caption{\textbf{The record drifts toward complexity while novelty declines within most classes.} \textbf{a}, Share of new materials by number of elements, in five-year windows. \textbf{b}, Median number of occupied Wyckoff orbits of all new materials and of those founding a new prototype, by decade. \textbf{c}, Share of a decade's materials in each cell of the grid of orbit count and element count in the 1960s and 2010--2016 (blue scale), and the novelty rate for prototypes in each cell over 1970--2016 (purple scale; white, cells with fewer than 30 materials). \textbf{d}, Novelty rate for prototypes within four classes of orbit count (bands, 95\% confidence intervals; shading, the base decade). \textbf{e}, Observed novelty rate for prototypes (navy) and two counterfactuals: the within-class rates of each decade weighted by the class mix of the 1960s (1960s mix, observed rates; fixed mix in the text) and the within-class rates of the 1960s weighted by the class mix of each decade (1960s rates, observed mix; fixed rates), on the full grid of ten orbit classes by four element classes (solid) and on four classes of orbit count (dashed); bands, 95\% intervals from a bootstrap over publications. \textbf{f}, Adjusted odds that a material of 2010--2016 is new relative to one of the 1960s, within subsets of the record, from logistic regressions on decade, $\ln\norb$ and, where the subset spans several, element-count classes (bars, 95\% confidence intervals with standard errors clustered by publication); the last row pools all materials, averaging subsets that moved in opposite directions. The 1960s, the first decade of the regressions, are the base decade for changes within classes; the aggregate trend is measured from the 1970s because the aggregate rate has its trough in the 1960s, where elements and binaries were half of the new materials.}
\label{fig2}
\end{figure}

What changed over the same period is the kind of material reported (Fig.~\ref{fig2}a--c). In the 1960s, 51\% of new materials had one or two elements and 10\% had four or more; in 2010--2016 the shares were 5\% and 59\%. The median number of occupied orbits rose from 3 to 9 between these decades. Novelty depends steeply on complexity (Fig.~\ref{fig2}c): over 1970--2016 at most one material in four founded a new prototype among structures with up to four orbits, and four in five among structures with 23 or more.

To measure how much of the excess the drift produces, we put the record in random order within each occupied cell of a grid of ten classes of orbit count and four of element count, letting every cell keep the dates at which its materials were reported (Methods). Sampling is then stationary within cells and the drift between cells is as observed. For prototypes the expected rate under this reference changes by $-11\%$ from the 1970s to 2010--2016 (0.36 to 0.32), against $-38\%$ stationary and $+11\%$ observed (Fig.~\ref{fig1}b,c): the drift reproduces 56\% of the difference in trend. For frameworks it reproduces 32\% ($-38\%$, against $-49\%$ and $-15\%$; Fig.~\ref{fig1}d). Adding six chemical families to the grid raises these shares to 61\% and 39\% (Supplementary Table~\ref{tab:null}). What the drift between cells leaves unexplained is a change of the rates within cells.

\subsection*{Where novelty has declined at fixed class}

Inside classes of orbit count the novelty rate for prototypes has fallen since the 1960s among structures with 7--11 orbits (0.59 to 0.34) and with twelve or more (0.82 to 0.57), less with 4--6 (0.25 to 0.20), and has risen slightly with 1--3 (0.07 to 0.09; Fig.~\ref{fig2}d; Supplementary Table~\ref{tab:class}). The decline lies in compounds of three or more elements (Fig.~\ref{fig2}f; Supplementary Tables~\ref{tab:hetero}--\ref{tab:fewelclass}). In logistic regressions of novelty on decade and $\ln\norb$ within subsets, the odds that a material of 2010--2016 founds a new prototype, relative to one of the 1960s, are 0.34 (0.30--0.40) for these compounds and 2.2 (1.6--3.0) for elements and binaries. Among structures with at least four orbits and three elements, 89\% of the materials of 2010--2016, the odds are 0.32 (0.27--0.37) for prototypes and for frameworks. Pooled odds (0.49 and 0.45) average over subsets that moved in opposite directions (Supplementary Table~\ref{tab:logit}).

A shift-share decomposition locates the decline in the classes that dominate recent chemistry (Fig.~\ref{fig2}e; Supplementary Tables~\ref{tab:cf2} and \ref{tab:shift}). At the class mix of 2010--2016, the within-class rates of the 1960s give a prototype rate of 0.41--0.62, depending on the grid, against 0.37 observed. At the mix of the 1960s, half of it elements and binaries, the rates of 2010--2016 give 0.19--0.24 on grids of orbit count, atoms per cell or information content, alone or with element count, and 0.33 on element classes alone, against 0.24 observed, because the rise of elements and binaries offsets the decline of the rest. For frameworks the decline appears at both mixes.

\subsection*{The decline at fixed class is a decline of new frameworks}

A material that founds a new prototype either founds a new framework or places elements in a new way on a known framework. Within classes of orbit count, new frameworks per material fell in every class above three orbits (Supplementary Fig.~\ref{fig:frame}b and Table~\ref{tab:decorclass}): from 0.58 to 0.21 with twelve or more orbits, from 0.41 to 0.17 with 7--11 and from 0.17 to 0.12 with 4--6. New decorations per material have been flat since the 1980s (Supplementary Fig.~\ref{fig:frame}c). In the record as a whole, by contrast, new frameworks per material have stayed between 0.16 and 0.19 since the 1960s while new decorations rose from 0.07 to 0.21, from 30\% to 56\% of the new prototypes (Supplementary Fig.~\ref{fig:frame}a), as the record moved into complex classes, where decorations are common.

The aggregate decline of new frameworks comes from structures whose atoms all lie on general positions, for which the framework is little more than a count of atoms. They grew from 9\% to 27\% of new materials, and their framework novelty rate fell from 0.22 in the 1960s to 0.05 (Supplementary Fig.~\ref{fig:frame}d). With at least one atom on a special position the aggregate framework rate has not fallen (0.16 in the 1960s, 0.21 in the 1970s and in 2010--2016), but at fixed class it has: for compounds of three or more elements the odds of a new framework in 2010--2016 relative to the 1960s are 0.31 (0.26--0.37) in the MP record and 0.31 (0.24--0.39) in the COD (Supplementary Fig.~\ref{fig:frame}e and Table~\ref{tab:special}), so the decline at fixed class is not an artefact of general positions. Reuse of known labels is analysed in Supplementary Note~\ref{note:reuse}.

\subsection*{The decline at fixed class follows the use of each class}

\begin{figure}[tp]
\centering
\includegraphics[width=\textwidth]{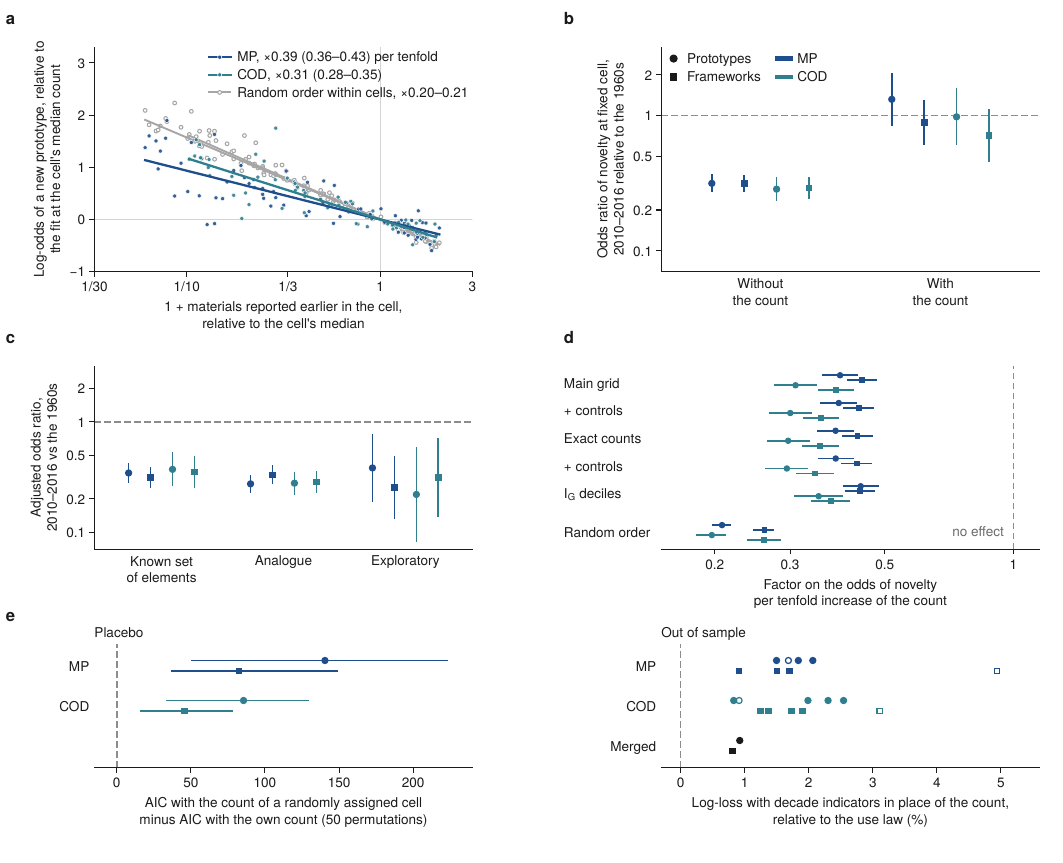}
\caption{\textbf{The decline at fixed class follows the use of each class.} Compounds of three or more elements, except the out-of-sample test of \textbf{e}. \textbf{a}, Novelty of prototypes against the number of materials reported earlier in the same cell of the grid, each cell centred at its median count, as log-odds relative to the fitted value there (points, bins of the count within cells; MP navy, COD teal). Lines, the fitted use law with its factor per tenfold increase (95\% confidence interval); grey, the same with the labels of each cell in random order over its dates (means of 20 orders). \textbf{b}, Odds that a material first reported in 2010--2016 is new, relative to one of the 1960s, at fixed cell, without and with the count in the model (circles, prototypes; squares, frameworks; bars, 95\% confidence intervals clustered by publication); across specifications and subsets the odds with the count range from 0.52 to 1.70. \textbf{c}, Adjusted odds of novelty in 2010--2016 relative to the 1960s within materials whose set of elements was known, differs in one element from an earlier set of the same size (analogue) or in at least two from every such set (exploratory). \textbf{d}, Factor per tenfold increase of the count: main grid, with continuous controls for complexity, on the grid of exact orbit and element counts (MP 92 cells, COD 79) with and without them, on cells of $I_G$ deciles and element classes (26 and 27), and with labels in random order within cells (bars, 95\% ranges of 20 orders; otherwise 95\% confidence intervals). \textbf{e}, Two tests against calendar time (positive, the use law does better). Left, AIC with the count of a randomly assigned cell minus AIC with the material's own count (mean and 95\% range of 50 permutations). Right, out of sample, all materials: log-loss of the materials of the ten years after each cut-off from 1970 to 2000, and of 2017--2024 after 2016, with decade indicators in place of the count, relative to the law; open markers, the cut-off 1970, where that model equals the cells alone.}
\label{fig:mech}
\end{figure}

A turn of research from exploration to the substitution of elements into known structures would confine the decline at fixed class to familiar chemistry; depletion of each class would make it follow how many materials the class has received. We placed each material by its set of elements: reported before, new but differing in one element from an earlier set of the same size, as substitution produces, or differing in at least two elements from every earlier set of its size (Methods; Supplementary Note~\ref{note:mech}). Among compounds of three or more elements all three groups show the decline (Fig.~\ref{fig:mech}c; Supplementary Table~\ref{tab:mech}): the odds of a new prototype in 2010--2016 relative to the 1960s are 0.34, 0.27 and 0.38 (0.19--0.78), and of a new framework 0.31, 0.33 and 0.25 (0.13--0.49), with similar values in the COD. The decline is thus not confined to substitution, although the exploratory group is small, about 3\% of each decade, and the share of known sets of elements rose from 25\% to 46\%.

It follows use. For each material we counted the materials reported in earlier years in its cell of the grid, and fitted the odds of novelty to the logarithm of this count, with one baseline per cell and no term in time (Supplementary Table~\ref{tab:exper}). We call this descriptive regularity the use law; in the terms of innovation dynamics it is a Heaps relation within classes\cite{Tria2014,DiBona2025}, the number of labels in a class growing roughly as the 0.7th to 0.9th power of its count. For compounds of three or more elements each tenfold increase of the count multiplies the odds of a new prototype by 0.39 (0.36--0.43; COD 0.31) and of a new framework by 0.44 (0.41--0.48; COD 0.39) (Fig.~\ref{fig:mech}a). With the count in the model, the odds for 2010--2016 relative to the 1960s are no longer significantly below one (MP 1.32 and 0.89; COD 0.98 and 0.71), against 0.29--0.31 without it (Fig.~\ref{fig:mech}b). Within a cell the count grows with time, so the law is identified only by cells explored at different times; across specifications and subsets these odds range from 0.52 to 1.70, and reach 1.8--1.9 with labels refined by coordination (Supplementary Note~\ref{note:mech}).

Three tests favour use over complexity and over time (Fig.~\ref{fig:mech}d,e; Supplementary Tables~\ref{tab:complexity}--\ref{tab:oos}). First, the law is not a residue of complexity drift inside the wide cells: with continuous controls for complexity, on a grid of exact orbit and element counts, or on cells of information content, a tenfold increase multiplies the odds by 0.38--0.44 (COD 0.29--0.39), and with the count in the model the decline over decades disappears in every variant. Second, the count of a randomly assigned cell, which also rises with time, fits worse in all 50 permutations in both records. Third, out of sample the law gives a lower log-loss for the materials of the following years than the same cells with decade indicators in all 20 comparisons. Novelty falls with use more slowly than under random order within each cell over its dates, which leaves the count unchanged and gives factors of 0.20--0.26 (Fig.~\ref{fig:mech}a,d). An exchangeable process with an open-ended repertoire fitted within each cell (Pitman--Yor\cite{Pitman1997}, to which the urn model with triggering\cite{Tria2014} reduces to leading order) slightly overpredicts the frameworks of the following decade (0.93--0.98) and underpredicts the prototypes (1.14--1.23; Supplementary Table~\ref{tab:open}), whose slower fall is carried by new decorations. Elements and binaries are the exception: their novelty has risen although their classes are the most explored (Supplementary Note~\ref{note:mech}).

\subsection*{Richness estimators underpredict; persistence, and the use law given the classes, do not}

\begin{figure}[tp]
\centering
\includegraphics[width=\textwidth]{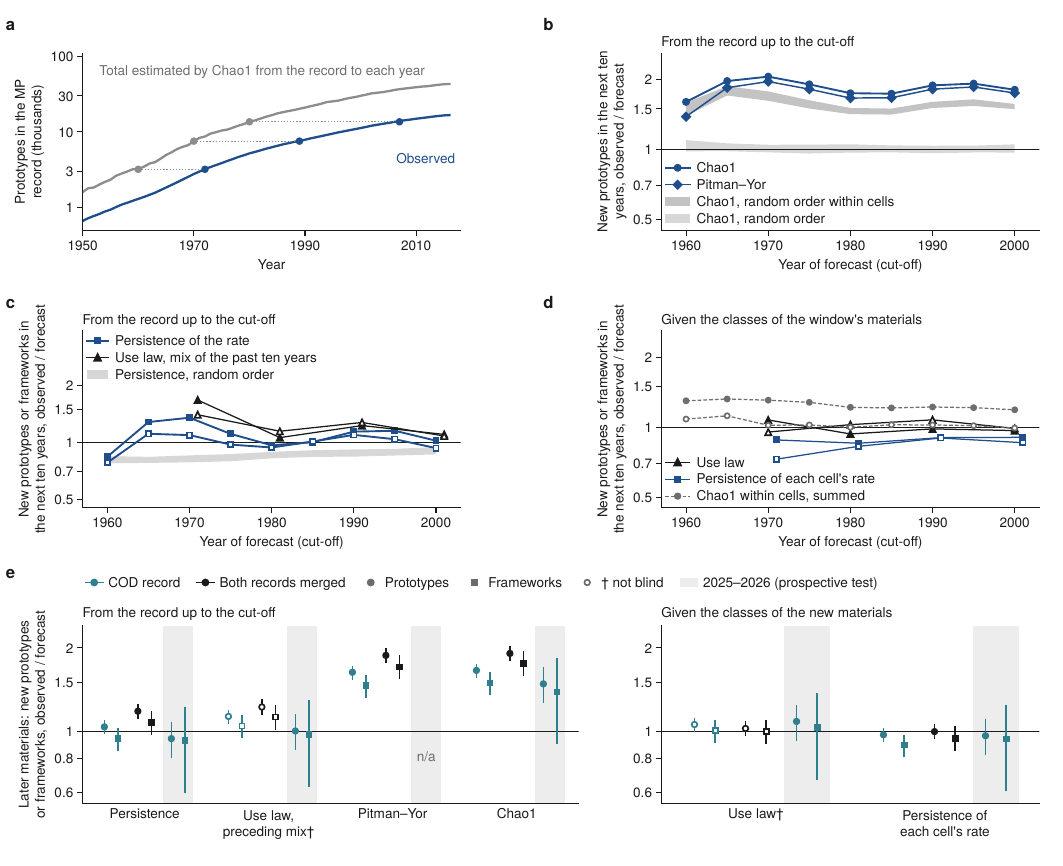}
\caption{\textbf{Richness estimators underpredict new prototypes; persistence and the use law do not, also on later materials.} \textbf{a}, Prototypes observed in the MP record (navy) and the total estimated by Chao1 from the record up to each year (grey). Dotted lines: the totals estimated in 1960, 1970 and 1980 were passed by the observed count in 1972, 1989 and 2007. \textbf{b}--\textbf{d}, New labels among the MP materials of the ten years after each cut-off divided by the number forecast. \textbf{b}, Forecasts from the record up to the cut-off by Chao1 (circles) and the Pitman--Yor model (diamonds), for prototypes, with the Chao1 ratio for the record in random order (light band, 95\% range of 100 orders) and in random order within the cells of the grid (dark band). \textbf{c}, Forecasts from the record up to the cut-off by persistence of the rate of the preceding ten years (squares; filled, prototypes; open, frameworks; band, persistence for prototypes on the record in random order) and by the use law with the materials of the window allotted to cells as in the preceding ten years (triangles; markers that would overlap are offset by a year). \textbf{d}, Forecasts given the cells of the window's materials: the use law (triangles), the persistence of each cell's rate (squares) and Chao1 made within cells and summed (circles); filled, prototypes; open, frameworks. \textbf{e}, The same ratios for later materials (circles, prototypes; squares, frameworks): those first reported in 2017--2024, forecast from the record to 2016, in the COD record (teal) and in the two records merged (black), where a label is new only if it occurs in neither record before the material's date; and those of 2025--2026, forecast from the COD record to 2024 (shaded), with every rule fixed in a dated plan before these materials were read (the Pitman--Yor model was not in the plan). $\dagger$ and open markers, for 2017--2024 the use law was specified after these materials had been seen. Bars, from the 95\% confidence interval of the observed number (bootstrap over publications).}
\label{fig4}
\end{figure}

If discovery sampled a fixed reservoir, the number of types not yet seen could be estimated from the numbers seen once and twice\cite{Chao1984,Chiu2014,Good1953}, and the yield of further sampling predicted\cite{Shen2003,Good1956,Orlitsky2016}. Applied to the record up to 2016, the Chao1 estimator, a lower bound for a closed population sampled evenly, puts the total at 43,035 prototypes, of which 16,666 are known; but at the end of every year since 1960 it has reported that 36--41\% of all prototypes were known, and the totals it estimated in 1960, 1970 and 1980 were passed 12, 19 and 27 years later (Fig.~\ref{fig4}a).

We tested forecasts directly, separating those that use only the record up to the cut-off from those that are also given the classes of the materials to be forecast (Fig.~\ref{fig4}b--d; Supplementary Fig.~\ref{fig:backtest}; Supplementary Tables~\ref{tab:backtest} and \ref{tab:depl}). At each cut-off from 1960 to 2000 we forecast the number of new labels among the materials of the following ten years. Chao1 underpredicts at every cut-off, by factors of 1.60--2.06 for prototypes and 1.61--2.00 for frameworks, and two other estimators\cite{Chiu2014,Orlitsky2016} agree within 0.1. The Pitman--Yor process\cite{Pitman1997,Favaro2009}, exchangeable sampling from an open-ended reservoir, underpredicts by 1.39--1.96 and 1.36--1.88 (Supplementary Note~\ref{note:open}). On the record in random order both are accurate (0.96--1.07), so the failure comes from the order of the record; in random order within cells most of it returns (1.46--1.78 for prototypes). Persistence, which applies the novelty rate of the ten years before the cut-off to the materials of the following ten, does better: from 1975 the observed numbers lie within 0.96--1.15 of its forecasts for prototypes and 0.93--1.10 for frameworks, whereas on shuffled records they fall 10--23\% short (Fig.~\ref{fig4}c). It works because the drift toward complex classes has so far offset the decline within them; the use law alone, with the window's materials allotted to cells as in the preceding ten years, underpredicts by up to 27\% from 1980.

Given the classes of the materials to be forecast, the use law fitted up to each cut-off predicts the new prototypes and frameworks of the following ten years within 0.92--1.08 in both records, with a lower log-loss than persistence of each cell's recent rate in every comparison (Fig.~\ref{fig4}d; Supplementary Tables~\ref{tab:depl} and \ref{tab:oos}). The observed numbers are 0.73--0.92 of the forecasts of that persistence, as novelty declines within cells, and 1.19--1.32 of those of Chao1 made within cells for prototypes.

\subsection*{A second record and two tests on later materials}

We repeated the analysis on the Crystallography Open Database (COD)\cite{Grazulis2009,Grazulis2012}, using its 76,568 inorganic entries (those without both carbon and hydrogen). Entries were labelled with the same code, and entries with the same reduced composition and label form one material, dated by the earliest (Methods). Entries with partial or mixed occupancy, 42\% of all, are treated separately. To 2016 the COD record holds 24,962 materials from 18,384 publications in 10,925 prototypes and 6,765 frameworks. The records are not independent: 79\% of the COD materials to 2016 are also in the MP record, where they make up 41\% of the materials, and both draw on the same literature.

The COD record shows the same pattern (Fig.~\ref{fig1}b; Supplementary Fig.~\ref{fig:codrec} and Tables~\ref{tab:codrates}--\ref{tab:codbacktest}). From the 1970s to 2010--2016 its prototype rate changed by $+4\%$ (0.48 to 0.50) and its framework rate by $-17\%$ (0.32 to 0.26), where the stationary reference falls by 34\% and 45\%, and the drift between cells reproduces 70\% and 41\% of the difference in trend; the reference within cells follows the observed rates within 0.02 from the 1970s to the 2000s, and the remaining excess appears in 2010--2016. The materials that both records hold and those that only one holds each exceed their own stationary references, for prototypes by 27--63 percentage points and for frameworks by 5--45 (Supplementary Table~\ref{tab:disjoint}). By source, the prototype rate fell by 33\% in the IUCr journals and rose by 5\% among minerals and by 22\% in all other journals, which hold 83\% of the materials of 2010--2016 (Supplementary Table~\ref{tab:sources}). At fixed class novelty fell for compounds of three or more elements in each source and overall (odds 0.32, 0.26--0.40); for elements and binaries the prototype odds did not fall (1.33, 0.83--2.13) but the framework odds did (0.49, 0.28--0.86), through structures with all atoms on general positions. Chao1 underpredicted the following decade 1.46--2.23-fold, and persistence was within 0.83--1.08 from 1975.

The COD extends beyond 2016, which allows two tests on later materials (Fig.~\ref{fig4}e; Supplementary Table~\ref{tab:codforecast}). The estimators and persistence were fixed before the COD was examined; the use law was specified after the 1,957 materials of 2017--2024 had been seen, and all rules were then frozen in a dated plan before any analysis read the 269 materials of 2025--2026. For 2017--2024, forecast from the record to 2016, persistence gave 1.04 for prototypes and 0.94 for frameworks (for prototypes 1.00 and 1.13 in the two halves), the use law at the preceding mix 1.13 and 1.05, the Pitman--Yor model 1.63 and 1.46, and Chao1 1.66 and 1.49; given the classes of the new materials, the use law gave 1.06 and 1.00 and persistence of each cell's rate 0.97 and 0.89. For 2025--2026, forecast from the record to 2024, persistence gave 0.94 and 0.92, the use law 1.00 and 0.97 at the preceding mix and 1.09 and 1.03 given the classes, persistence of each cell's rate 0.96 and 0.94, and Chao1 1.48 and 1.39, with intervals of $\pm$15\% for prototypes and $\pm$35\% for frameworks. In the two records merged, where the source at the cut-off changes from both records to the COD alone, the use law given the classes gives 1.02 and 1.00 and persistence underpredicts prototypes by 18\% (Supplementary Note~\ref{note:cod}). At fixed class the decline continued: for compounds of three or more elements the odds for 2017--2024 relative to the 1960s are 0.32 (0.25--0.40) and 0.28 (0.23--0.35) (Supplementary Fig.~\ref{fig:codrec}c).

\subsection*{The trends survive checks on the labels, on disorder and on the dates}

Further analyses address how the labels and the records were built (Supplementary Notes~\ref{note:labels}, \ref{note:stability}--\ref{note:dating} and \ref{note:resolution}; Supplementary Fig.~\ref{fig:robust}; Supplementary Table~\ref{tab:robust}). \emph{Canonical labels.} Replacing every label by the smallest of its images under the normaliser of its space group merges 7\% of the prototypes and 13\% of the frameworks; the trends become $+9\%$ and $-23\%$ (stationary $-40\%$ and $-51\%$) and the odds at fixed class for compounds of three or more elements 0.30 (0.26--0.35) and 0.29 (0.25--0.34); in the COD $0\%$ and $-24\%$ (stationary $-36\%$ and $-47\%$). \emph{Merging.} Refining every orbit by its coordination number gives 27,038 prototypes, whose rate rises by 23\% against $-23\%$ stationary; the odds at fixed class are 0.56 (0.48--0.66) and 0.57 (0.49--0.67), weaker but present (Supplementary Table~\ref{tab:geom}). \emph{Remaining splits.} In the COD, compounds determined in two or more publications carry their most common label in 91--96\% of entries. Even if every other label were a spurious split, the MP trends would lie between $+1\%$ and $+10\%$ for prototypes and between $-29\%$ and $-45\%$ for frameworks, so the framework contrast, unlike that of prototypes, rests on the labels being largely stable (Supplementary Table~\ref{tab:stability}). Relaxed MP and published COD structures share the prototype in 94\% of the compositions with one label in each record. \emph{Dates.} Re-dating the 20,162 materials that the two records share by the COD's own dates moves 2,549 to another decade and leaves the trends at $+7\%$ and $-19\%$ (stationary $-39\%$ and $-50\%$) and the odds at fixed class at 0.33 and 0.33 (Supplementary Tables~\ref{tab:geom} and \ref{tab:overlap}). \emph{Disorder.} Labelling the disordered COD entries through their average structures adds 21,291 materials; the trends become $+8\%$ and $-13\%$ (stationary $-36\%$ and $-48\%$) and the odds 0.39 and 0.37 (Supplementary Table~\ref{tab:disorder}).

\subsection*{Computed catalogues against the experimental frontier}

\begin{figure}[tp]
\centering
\includegraphics[width=\textwidth]{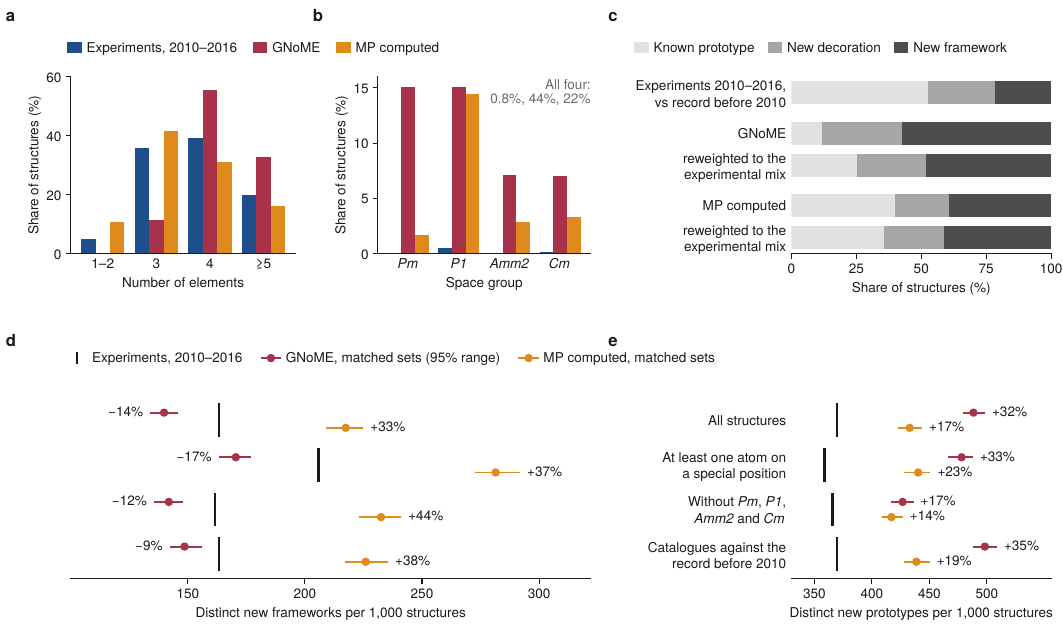}
\caption{\textbf{At matched mix, distinct new frameworks per structure separate computed catalogues from experiment.} Experimental materials first reported in 2010--2016 (navy; black lines in \textbf{d} and \textbf{e}), the GNoME catalogue of predicted stable structures (red) and the computed structures of the Materials Project without an ICSD counterpart (orange). \textbf{a}, Share of structures by number of elements. \textbf{b}, Share of structures in the space groups $Pm$, $P1$, $Amm2$ and $Cm$. \textbf{c}, Standing of each structure relative to the experimental record that precedes it (for the experimental materials, the record before 2010; for the catalogues, the whole record): known prototype, new decoration of a known framework, or lying on a framework absent from that record, for all structures and reweighted to the experimental mix over the cells of the grid of orbit count and element count. A share is not a yield, because many structures can lie on one new framework. \textbf{d}, Distinct new frameworks per 1,000 structures in sets matched to the experimental mix over the cells of the grid (bars, 95\% range of 200 sets), for all structures and in three checks: structures with at least one atom on a special position, without the four space groups of \textbf{b}, and with the catalogues judged against the record before 2010; the vertical lines mark the experimental materials and the numbers give the difference from them. \textbf{e}, The same for distinct new prototypes. Matched GNoME sets hold 5,652 structures because one cell with four experimental materials has no catalogue structure.}
\label{fig6}
\end{figure}

The record gives a baseline for judging computed structures. We labelled in the same way the 554,054 structures of the GNoME catalogue of predicted stable crystals\cite{Merchant2023} and the 102,809 computed structures of the Materials Project that have no ICSD counterpart. GNoME lies further along the drift in composition than experiment, with 88\% of its structures having four or more elements against 59\% of the experimental materials of 2010--2016 (Fig.~\ref{fig6}a), and its symmetry differs: $Pm$, $P1$, $Amm2$ and $Cm$ hold 44\% of its structures and 0.8\% of those materials (Fig.~\ref{fig6}b), as noted for an earlier release\cite{Cheetham2024}.

We placed every structure against the experimental record that precedes it, the whole record for the catalogues and the record before 2010 for the experimental materials of 2010--2016 (Fig.~\ref{fig6}c; Supplementary Table~\ref{tab:gnomecmp}). Of the experimental materials, 53\% have a known prototype, 26\% decorate a known framework in a new way and 22\% lie on a framework absent from the earlier record; of the GNoME structures 12\%, 31\% and 58\% do, and of the MP computed structures 40\%, 21\% and 39\%. A share is not a yield, because many structures can lie on one new framework. Sets of catalogue structures matched to the experimental mix over the cells of the grid contain, per 1,000 structures, 140 (134--146) distinct new frameworks for GNoME and 217 (209--225) for the MP computed structures, against 163 among the 5,656 experimental materials (Fig.~\ref{fig6}d); for distinct new prototypes the values are 488, 433 and 370 (Fig.~\ref{fig6}e), so the two resolutions rank the three sets in different orders. The deficit of GNoME and the excess of the MP computed structures persist among structures with a special position, without the four dominant space groups, against the record before 2010 and, for the MP structures, within 50~meV per atom of the convex hull (Supplementary Note~\ref{note:gnome}). This is a yield per structure at a fixed number of structures, not a total: GNoME holds 4,560 frameworks absent from the experimental record and the MP computed structures 8,830, about 35 and 67 years of new experimental frameworks at the rate of 2010--2016. Judging the catalogues against the record to 2016 rather than to the dates of their generation can only raise their counts (126 of the 33,944 new prototypes of GNoME occur in the COD), as can structures that order sites which real crystals occupy at random\cite{Cheetham2024}, so the deficit of GNoME is conservative.

\section*{Discussion}

At the resolution of crystallographic positions and their decoration, new prototypes have not become rarer. For half a century about one experimentally determined material in three has founded a prototype in the MP record, without decline, and about one in six a framework, with a decline a third of what a fixed reservoir implies; about one in twelve founded a prototype that another material adopted within ten years. A second, overlapping record, canonical labels and a ladder of resolutions agree. Within classes of complexity, however, novelty of compounds of three or more elements declines with use: where most materials are now made, the odds that a material founds a new prototype have fallen to a third since the 1960s, also among compositionally distant materials. The constant aggregate rate is the sum of classes thinning with use, weighted by a population that keeps moving to more orbits and more elements, where a structure has more labels open to it.

Whether novelty persists is therefore a question of resolution. A classification into a few thousand classes saturates, as the communities of a learned embedding do\cite{Nguyen2026}, while distinct arrangements at the resolution of structure types keep growing with complexity. This reconciles the experience that new structure types are rare\cite{Zhang2026} with the steady growth of type catalogues.

Three consequences follow. First, the number of structure types that exist cannot be estimated from the record by methods that treat it as exchangeable sampling, whether the reservoir is finite or open-ended: on shuffled records they forecast accurately, and the order of the record defeats them. Mineral-richness forecasts\cite{Hystad2015,Hazen2015,Hazen2016} rest on the same assumption, and back-tests on dated mineral records would show whether they share the bias. Second, the yield of novelty is predictable in the near term, but conditionally. Persistence, which needs no model, was within 6\% on the COD structures of 2017--2024 and within 8\% on those of 2025--2026, because the drift has so far offset the decline within classes; the use law captures that decline but must be told the classes of the new materials, and given them, persistence of each class's rate does as well for prototypes over a few years. What the record cannot forecast is where chemists will go next. Third, absence from a database says little about a computed or generated structure, since half of contemporary experimental structures have a prototype absent from the earlier record; distinct new labels per structure at a given mix of composition and complexity say more, counted at both resolutions, which rank GNoME first for prototypes and last for frameworks.

The pattern resembles research productivity, where output per unit of effort declines in established lines while aggregate progress is kept up by moving to new ones\cite{Bloom2020,Jones2009,Chu2021}. A structure with more orbits and more elements draws on a combinatorially larger space of arrangements, while within each class the yield falls with use. The rates are per reported material, not per unit of effort: the record does not say whether novelty has become more expensive, only that it has been maintained by raising complexity. Two-thirds of prototypes have a single material, so the prototype classifies a shrinking part of what is now made, a difficulty that measures of structural complexity\cite{Krivovichev2013,Krivovichev2014} approach differently.

Several limitations qualify these statements. The labels are operational: canonical labels remove the splits that come from the setting, and refinement by coordination bounds merging only as far as coordination numbers distinguish arrangements. The MP record is the part of the ICSD that the Materials Project computed and matched, a selection whose dependence on era and complexity is unknown; the COD record guards against it only in part, since the two records overlap and draw on the same literature. Both records contain only ordered structures; an average structure, through which the disordered COD entries were labelled, is not the structure of any one crystal, and the share of new ordered frameworks reported earlier as the average structure of a disordered crystal rose from 4--6\% before 1990 to 9--10\% since. The later materials are shaped by the lag of deposition in the COD, and those of 2017--2024 had been seen when the use law was specified. Intervals are clustered by publication and do not allow for the dependence of novelty on the whole earlier record. The use law describes how the yield of a class falls with use and is identified only across cells; it does not say why chemists have moved to more complex classes, for which instrumentation, methods of structure solution, the practice of journals and databases and the interests of chemists are plausible causes that the record cannot separate.

\section*{Methods}

\subsection*{Record}
We used the Materials Project database\cite{Jain2013} (version 2026.09.28), retrieved with the public API, and kept the 51,568 entries that are not deprecated and carry at least one ICSD identifier. The literature references of each entry were taken from its provenance record, which stores them as BibTeX. References whose keys identify generic citations of the databases were discarded, and the entry was dated by the earliest year among the remaining ones; 51,557 entries have a date. We removed the 2,333 dated entries flagged as theoretical by the database: these are structures that the ICSD holds as calculated\cite{Zagorac2019}, and they make up 7\% of the dated entries of the 2000s and 19\% of those of 2010--2016. This leaves $51{,}568-11-2{,}333=49{,}224$ materials; in the MP record a material is an entry (the entries form 48,509 distinct pairs of reduced composition and prototype label). The reference that supplies the date, compared as a whitespace-normalised string, identifies the publication of an entry; entries sharing it form a cluster in all interval estimates (33,233 clusters). No entry is dated later than 2016 and only eight of the 49,224 materials carry any later reference, so the ICSD-linked part of this version of the database ends in that year. Decades are calendar decades, with the 34 materials dated before 1920 counted with the 1920s and 2010--2016 counted as the 2010s. The main quantities are also given for the record to 2014 and with the theoretical entries included (Supplementary Table~\ref{tab:robust}).

\subsection*{Labels}
For each structure, as stored by the Materials Project after relaxation, spglib\cite{Togo2024} (tolerance 0.1~\AA) returns the space group, the orbits of symmetry-equivalent atoms and the Wyckoff letter of each orbit. The \emph{framework} label is the space-group number with the sorted list of the Wyckoff letters of the occupied orbits. For the \emph{prototype} label the elements are replaced by letters in order of decreasing number of atoms in the cell; elements with equal numbers are assigned in the order that gives the alphabetically smallest label, by trying all assignments among tied elements when a structure has at most six elements and one assignment otherwise. The label is the anonymous reduced stoichiometry, the space-group number and the sorted list of pairs of Wyckoff letter and element letter. A coarser label keeps only the stoichiometry and the space group. The number of orbits $\norb$ is the length of the list. Labels were computed with pymatgen\cite{Ong2013} and spglib. The labels agree with the stored cells for 99.0\% of the materials, and leaving out the rest changes the novelty rates of the 1960s and of 2010--2016 by at most 0.001 (Supplementary Note~\ref{note:labels}).

For the canonical labels, the Wyckoff letters of each label were mapped by every coset representative of the normaliser of its space group, including the axis permutations of specialised metrics (the equivalent Wyckoff sets tabulated by pyxtal\cite{Fredericks2021}), the element letters were permuted among elements of equal count for each image (up to 5,040 permutations), and the alphabetically smallest image was kept. In the variant with orbits named by site symmetry, each orbit is described by its multiplicity and the type of its site-symmetry group in place of its letter, which merges Wyckoff positions that are equivalent under the normaliser of the space group, and also positions of equal site symmetry that are not. In the structure-matched variant, prototypes with equal stoichiometry and space group were merged when a representative of one matched a representative of the other under the pymatgen structure matcher (fractional length tolerance 0.2, site tolerance 0.3, angle tolerance $5^\circ$). In the variant refined by coordination, every orbit is also given the coordination number of its atoms, counted regardless of species as the neighbours within $(1+\delta)$ times the distance to its nearest neighbour ($\delta=0.1$, and 0.25 as a check), and the framework and prototype labels are refined by these numbers; the labels were recomputed from the stored structures with the procedure and tolerance of the main labels, which reproduces all 51,568 stored labels. The ladder of labels adds the space group alone, the crystal system with the number of orbits, the space group with the number of orbits and the space group with the set of occupied Wyckoff letters. In the tolerance scan all labels were recomputed at 0.001, 0.01, 0.03, 0.2 and 0.3~\AA. In the deduplicated record each pair of reduced composition and prototype is one material, dated by its earliest entry. An orbit lies on a special position when its site symmetry is higher than 1.

\subsection*{Novelty rate and intervals}
Materials were ordered by year. A material is new at a given level, and is a founder, when its label does not occur among materials of earlier years or earlier in the same year; within a year the order is that of the database, and the number of founders in a year does not depend on it. The novelty rate of a period is the number of founders divided by the number of materials of the period. Confidence intervals for rates and counterfactuals are percentile intervals from 1,000 bootstrap samples of publications, drawn within the period (2,000 for the relative changes of Fig.~\ref{fig1}b); for the variants of the COD record, the merged record and the variants of the labels they use 300 samples.

\subsection*{References for the order of the record}
Under the stationary reference the materials are in uniformly random order, as in exchangeable sampling of the labels of the complete record. A label carried by $c$ of the $N$ materials is absent from the first $n$ with probability $\binom{N-c}{n}/\binom{N}{n}$, so the expected number of distinct labels among the first $n$ materials is $\sum_c f_c\left[1-\binom{N-c}{n}/\binom{N}{n}\right]$, where $f_c$ is the number of labels carried by $c$ materials; the expected novelty rate of a period is the increase of this number over the period divided by the number of materials. The reference is conditional on the final labels and their abundances, so it reaches the observed number of labels at the end of the record. For the reference that is stationary within classes, materials were assigned to cells by orbit count (1, 2, 3, 4, 5--6, 7--8, 9--11, 12--15, 16--22, 23 or more) and element count (1--2, 3, 4, 5 or more); 31 of the 40 cells are occupied. The order is random within each cell, and the number of materials of each cell reported by the end of each year is as observed. A label with $c_s$ materials in cell $s$, of which $n_s(t)$ of $N_s$ have been reported by year $t$, is absent at $t$ with probability $\prod_s \binom{N_s-c_s}{n_s(t)}/\binom{N_s}{n_s(t)}$, which gives the expected number of distinct labels in the same way. Exact and simulated (200 random orders) expectations agree within 0.002 in every decade from the 1960s; for the variants of the COD record, the merged record and the labels the reference within classes uses 50 random orders. A variant adds six chemical families (oxides, other chalcogenides, halides, pnictides, compounds of H, B, C, Si or Ge, and intermetallics, assigned in this order of precedence). The share of the difference in trend reproduced within classes is $(\Delta_w-\Delta_s)/(\Delta_o-\Delta_s)$, with $\Delta$ the relative change of the observed ($o$), stationary ($s$) and within-class ($w$) rates from the 1970s to 2010--2016; the share of the excess in level in a decade is $(r_w-r_s)/(r_o-r_s)$.

\subsection*{Counterfactuals and regression}
With $w_{k}(d)$ the share of class $k$ among the materials of decade $d$ and $r_k(d)$ the novelty rate within the class, the observed rate is $\sum_k w_k(d) r_k(d)$; the fixed-mix counterfactual is $\sum_k w_k(d_0) r_k(d)$ and the fixed-rate counterfactual $\sum_k w_k(d) r_k(d_0)$, with base decade $d_0$, the 1960s unless stated. Classes empty in either decade are left out and the weights renormalised. The grids are four classes of orbit count (1--3, 4--6, 7--11, 12 or more), four of element count, their product, and the full grid of ten orbit classes by four element classes. The logistic regressions model whether a material of 1960--2016 is new with indicators for the decades after the 1960s and $\ln \norb$, and with indicators for the element-count classes when the subset spans more than one, the lowest class present being the reference; standard errors are clustered by publication (statsmodels\cite{Seabold2010}).

\subsection*{Subsets, recurring labels and follow-up}
In the analyses of subsets (structures with a special position, materials re-referenced within a window, materials held by one record only), novelty is judged against all earlier materials of the material's record, and the subset selects which materials' outcomes are counted. For the subsets with and without a special position the stationary reference deals the labels of the subset to its dates (200 random orders; 100 in the record with disordered entries), since a framework with a special position never equals one without; for the materials that both records hold and those that one record holds alone it puts the whole record in random order (100 orders) and averages the novelty rate of each subset by decade. A founder founds a recurring label when a second material with the same label is reported within ten years; the outcome is complete for founders reported up to 2006, so this analysis uses the decades from the 1960s to the 2000s, and in the merged record to 2024 those to 2010--2014. Intervals of the rate come from a bootstrap over publications within each decade. The founders of Supplementary Fig.~\ref{fig:templates}d--i are those of each decade whose prototypes were adopted within ten years by materials from the most other publications in the merged record (ties broken by the number of adopting materials); their structures are those of the Materials Project, standardised to the conventional cell with spglib at 0.1~\AA. Re-referencing within a window is defined in Supplementary Note~\ref{note:dating}.

\subsection*{Stability of the labels}
In the COD, ordered entries with the same reduced composition and space group from different publications (one entry per publication) were taken as determinations of one compound; 3,277 compounds have two or more. The modal label of a compound is the most frequent among its determinations, and the instability $s$ of an orbit class is the share of entries whose label differs from the modal label of their compound. If every such entry were a split that founds a spurious label, the observed novelty rate $o$ of a class would be $t+s(1-t)$ for a true rate $t$, so that $t=\max\left(0,(o-s)/(1-s)\right)$; this bound was applied class by class, with the instability of all entries of the class or with that of the entries of the era (before 1990 for the 1970s and from 1990 for 2010--2016). For the reduced compositions that carry exactly one label in each record, the MP and COD labels were compared directly.

\subsection*{Chemistry groups and the use law}
The set of elements of a material is known when a material of an earlier year has the same set; a new set is an analogue when an earlier set of the same size differs from it in one element, and exploratory otherwise. The odds that a material with a new set of elements founds a new label, relative to one whose set is known, were estimated with indicators of the cell and of the decade (materials from 1960). The experience of a material is the number of materials of earlier years in its cell of the grid of ten orbit classes and four element classes. The use law is the logistic regression of novelty on indicators of the cell and $\ln(1+\text{experience})$, fitted to the materials from 1960 in cells with at least 30 of them, with standard errors clustered by publication; variants count experience in distinct labels, use four orbit classes, replace experience by the age of the cell (years since its first material) or add indicators of decade, with the 1960s or the 1970s as reference. For the controls of complexity the law was refitted with $\ln\norb$, the logarithm of the number of atoms in the primitive cell, $\ln(1+I_G)$, where $I_G$ is the structural information content in bits per cell\cite{Krivovichev2013}, and the number of elements as covariates; on a grid of exact orbit counts up to 24 (then 25--30, 31--40, 41--60 and more) by exact element counts up to six or more, with experience counted in its cells; and on cells formed by the deciles of $I_G$ and the four element classes. In the placebo, the experience of each material is replaced by the number of materials reported before its year in the cell that a random permutation of the cells with at least 30 materials assigns to its own (50 permutations; a permutation leaves on average one cell with its own count, which can only favour the placebo). As a forecast the law is fitted to the materials from 1960 to the cut-off and summed over the materials of the window, each with the experience it has in the record; the variant at the preceding mix allots the materials of the window to the cells in the proportions of the ten years before the cut-off, each cell's experience growing with its allotted materials. Out of sample, the law and the same cells with decade indicators instead of experience are compared by the mean log-loss of the materials of the window; the window takes the indicator of the last decade of the training record, a decade with fewer than five years up to the cut-off being joined to the one before, so that at the cut-off 1970 the model reduces to the cells alone. As a reference, the labels of each cell were put in random order over the cell's dates, which leaves the experience of every material unchanged, and the law was fitted again (20 orders). For Fig.~\ref{fig:mech}a the materials of each cell were binned by experience (bins from 0, 10, 30, 100, 300, 1,000 and 3,000 earlier materials); each bin with at least 30 materials gives the mean of $\ln(1+\text{experience})$ and the logit of its novelty rate, relative to the cell's median $\ln(1+\text{experience})$ and to the fitted value there.

\subsection*{Estimators and forecasts}
Let $f_1$ and $f_2$ be the numbers of labels carried by one and by two of the first $n$ materials. Chao1 estimates the number of unseen labels as $\hat f_0=\frac{n-1}{n}\,f_1^2/(2f_2)$\cite{Chao1984}; the improved estimator adds a correction from $f_3$ and $f_4$\cite{Chiu2014}. The number of new labels among the next $m$ materials is forecast as $\hat f_0\left[1-\left(1-f_1/(n\hat f_0+f_1)\right)^m\right]$\cite{Shen2003}. The smoothed Good--Toulmin estimator\cite{Good1956,Orlitsky2016} was used with binomial smoothing when $m>n$. The Good--Turing forecast is $m f_1/n$\cite{Good1953}. For the Pitman--Yor forecast, the discount $\sigma$ and concentration $\theta$ of the two-parameter Poisson--Dirichlet process\cite{Pitman1997} were fitted by maximum likelihood to the partition of the first $n$ materials into $k$ labels, and the forecast is the posterior expectation $(k+\theta/\sigma)\left[(\theta+n+\sigma)_m/(\theta+n)_m-1\right]$, with $(x)_m$ the rising factorial\cite{Favaro2009}. The persistence forecast is $m$ times the novelty rate of the $w$ years up to the cut-off ($w=10$ unless stated). Persistence at the mix of the window applies the rate of each cell of the grid over the ten years before the cut-off to the window's materials of that cell; in the back-tests and the out-of-sample comparisons the rate of a cell is pooled with its whole earlier record with the weight of ten materials, and in the tests on later materials cells with fewer than 20 materials in the ten years take the overall rate. Forecasts within cells were made separately in each cell of the grid, with the number of materials that the cell receives in the forecast window, and summed; cells with fewer than ten earlier materials take the aggregate forecast per material. Forecasts were made at the end of every fifth year: for the materials of the following ten years at cut-offs from 1960 to 2000, the last whose window ends by 2014, before the two incomplete years of the record, and for all later materials at cut-offs from 1960 to 2010. The controls repeat every forecast on 100 random orders of the record and on 100 orders that are random within the cells of the grid, with the years attached to the positions of the record as observed (20 random orders for the Pitman--Yor model); the controls for forecasts within single classes use 25 orders.

\subsection*{Crystallography Open Database}
The metadata of the COD\cite{Grazulis2009,Grazulis2012} were retrieved on 4 December 2026 for all entries without both carbon and hydrogen (76,568 entries), and their crystallographic information files from a public mirror. Each file was parsed with pymatgen (occupancy tolerance 1.05) and, if fully ordered, labelled with spglib at 0.1~\AA\ and the same anonymisation as the MP record, from the structure as given in the file. Entries were kept when their site composition equals the declared formula (within 0.02 in every atomic fraction) or when no formula was declared. In the COD record a material is a reduced composition with a label, dated by its earliest entry; the publication is the journal, year, volume, first page and authors of that entry. The record to 2016 (24,962 materials) covers the period of the MP record; the record to 2024 (26,919 materials) provides the materials of 2017--2024 for the forecasts, made with the record up to 2016 as at the other cut-offs, and the record to 2026 (27,188 materials) those of 2025--2026, forecast from the record up to 2024. Before any analysis read materials dated after 2024, of which only the number had been seen, the forecasters and the comparisons to be reported were fixed in a dated plan, provided with the code: the code of the test on 2017--2024, with only the cut-off and the end year changed. Entries were assigned to three sources: the American Mineralogist Crystal Structure Database\cite{Downs2003} (COD numbers 9000000--9999999), the journals of the IUCr (Acta Crystallographica, Journal of Applied Crystallography, IUCrData and Journal of Synchrotron Radiation) and all other journals. The analyses of the MP record were run unchanged on the COD record. Variants without carbon-containing entries and without entries dated to compilations, theses or personal communications are in Supplementary Table~\ref{tab:robust}.

\subsection*{Disordered entries}
Of the 76,568 entries, 32,174 have sites with partial or mixed occupancy and are left out of the ordered record. The 33,313 entries with coordinates that have such sites or are flagged as disordered were labelled through their average structure: every site was given a pseudo-species defined by its occupation (elements and occupancies rounded to 0.01, with a vacancy share), and the structure was labelled as the ordered entries, so that the framework is that of the average structure and the prototype its decoration by pseudo-species; 32,481 were labelled. The composition of a disordered material is its atomic fractions rounded to 0.01, and its element class counts real elements; a variant leaves out the entries with positional disorder, two sites closer than 0.9~\AA\ (Supplementary Note~\ref{note:disorder}).

\subsection*{Merged record}
The two records were merged on reduced composition and prototype label; a material present in both is dated by the earlier of its two years and keeps the publication of that date. The merged record to 2016 has 53,767 materials from 37,057 publications and that to 2024 has 55,642. Novelty in the merged record is novelty relative to both records. In the variant of the MP record with COD dates, each MP material whose reduced composition and prototype occur in the COD record to 2024 (20,162 materials) takes the year and publication of the earliest COD entry of that material, and the 84 whose COD year falls after 2016 are left out; a second variant takes the earlier of the two years.

\subsection*{Computed catalogues}
The 554,054 structures of the GNoME catalogue of predicted stable crystals\cite{Merchant2023} (release of 9 December 2024; summary table and structures retrieved from the authors' repository on 4 December 2026) and the 102,809 active entries of the Materials Project without an ICSD identifier, all flagged by the database as theoretical (38,198 of them within 50~meV per atom of the convex hull), were labelled with the same code and tolerance. A catalogue structure is placed against the whole experimental record and an experimental material of 2010--2016 against the materials dated before 2010. The reweighting to the other set's mix uses the cells of the grid that hold at least 30 structures of the set being reweighted, which carry 99.9\% of the weights. Sets of the size of the experimental set were drawn 200 times, at random without replacement or matched to the number of experimental materials in each cell of the grid. A cell without catalogue structures is left out, so that the matched GNoME sets hold 5,652 structures, and a cell with fewer catalogue structures than experimental materials is drawn with replacement.

\subsection*{Use of artificial intelligence}
The author used large language models (Claude, Anthropic; GPT, OpenAI; Gemini, Google; Kimi, Moonshot AI) to assist with writing, editing and checking the manuscript and with the development and refinement of the Python code used for data processing, analysis and figures. The author takes full responsibility for the scientific content and integrity of this work.

\section*{Data availability}
The Materials Project (database version 2026.09.28; \url{https://materialsproject.org}) and the Crystallography Open Database (metadata retrieved on 4 December 2026; \url{https://www.crystallography.net}) are openly accessible; the GNoME catalogue (release of 9 December 2024, retrieved on 4 December 2026) is available from its authors' repository. The tables of labels and dates derived from them and the numerical results underlying every figure and table will be deposited, with the code, in a public repository that assigns a permanent identifier (Zenodo) on acceptance of the journal version of this article.

\section*{Code availability}
The code that computes the labels, runs every analysis and draws every figure will be made public on acceptance of the journal version of this article, as ancillary files of this arXiv record and in a repository that assigns a permanent identifier (Zenodo).

\bibliographystyle{unsrtnat}
\bibliography{refs}

\section*{Acknowledgements}
The author thanks the AI models Astra (GPT), Opus (Claude), Neon (Gemini), DeepSeek and Kimi for discussions that provided ideas and help. This work received no specific funding.

\section*{Author contributions}
Y.L. is the sole author: Y.L. chose the question, directed the study, approved the manuscript and is responsible for its content.

\section*{Competing interests}
The author declares no competing interests.

\clearpage
\newgeometry{margin=2.2cm}
\setcounter{figure}{0}\setcounter{table}{0}
\renewcommand{\figurename}{Supplementary Fig.}\renewcommand{\tablename}{Supplementary Table}
\renewcommand{\theHfigure}{S\arabic{figure}}\renewcommand{\theHtable}{S\arabic{table}}
\begin{center}
{\LARGE Supplementary Information}\\[0.8em]
{\large A drift toward complexity sustains the novelty of inorganic crystal prototypes}\\[0.6em]
{\normalsize Yue Li}
\end{center}
\vspace{0.8em}
\noindent\textbf{Contents.} Supplementary Notes 1--12: labels and structure types (1); the references for the order of the record (2); reuse of known prototypes (3); chemistry, use and the use law (4); open-ended and growing reservoirs (5); the Crystallography Open Database (6); stability of the labels (7); disordered entries (8); recurring labels (9); the record and its dates (10); the computed catalogues (11); the resolution of the label (12). Supplementary Figs.~\ref{fig:accum}--\ref{fig:cod}. Supplementary Tables~\ref{tab:rates}--\ref{tab:reuse}, generated from the result files by the script \texttt{si\_tables.py}.

\snote{Labels and structure types}{note:labels}

\paragraph{Definitions.} For a structure with space group $G$ and occupied orbits $o_1,\dots,o_k$, each with a Wyckoff letter $w_i$ and an element, the framework label is $G$ with the sorted list of the $w_i$, and the prototype label is the anonymous reduced stoichiometry, $G$ and the sorted list of pairs of $w_i$ and the letter that stands for the element. Elements are lettered in order of decreasing number of atoms in the cell. When several elements have the same number of atoms the lettering is not unique, and the label is the alphabetically smallest over the assignments among tied elements; for structures with more than six elements only one assignment is tried, which can split a prototype among compounds of seven or more elements (0.3\% of the record).

\paragraph{Relation to structure types.} Two structures with the same framework are isopointal\cite{LimaDeFaria1990}. Structure types in the strict sense are isoconfigurational: the ICSD requires in addition agreement in Pearson symbol, in the formula type, in the axial ratios and angles within ranges, and assigns a type only when at least two compounds share it\cite{Allmann2007,Zagorac2019}. Our labels differ from such types in both directions. They merge isopointal structures that differ in their free coordinates or axial ratios, and they split one arrangement when equivalent descriptions carry different Wyckoff letters, as happens under a change of origin or setting that the symmetry search does not standardise, or when a small distortion lowers the space group found. The prototype label is close in construction to the label of the AFLOW library\cite{Mehl2017,Hicks2021}.

\paragraph{Variants.} Three variants bound the effect of splitting and a fourth the effect of counting one compound several times; canonical labels, which remove the splits that come from the choice of setting, and labels refined by the coordination of every orbit, which bound the effect of merging, are treated in Supplementary Note~\ref{note:resolution} (Supplementary Table~\ref{tab:robust} and Supplementary Fig.~\ref{fig:robust}).
(i) Naming each orbit by its multiplicity and the type of its site-symmetry group, in place of its letter, merges all positions that the normaliser of the space group maps onto each other, and also positions of equal site symmetry that are not equivalent; it is therefore coarser than any choice among equivalent descriptions. The record then has 15,223 prototypes and 7,494 frameworks in place of 16,666 and 9,257. The novelty rate for prototypes is 0.22 in the 1960s and 0.33 in 2010--2016, and the odds of novelty at fixed class in 2010--2016 relative to the 1960s are 0.42; for frameworks the rate falls from 0.15 to 0.12 and the odds are 0.33.
(ii) Merging prototypes of equal stoichiometry and space group whose representatives match under the pymatgen structure matcher, each prototype joining the first earlier one of its group that it matches, removes 5\% of the prototypes (15,762 remain) and leaves the rates (0.23 and 0.35) and the odds (0.45) close to those of the main record.
(iii) Recomputing all labels at symmetry tolerances from 0.001 to 0.3~\AA{} changes the number of prototypes by $+6\%$ to $-1\%$ (Supplementary Table~\ref{tab:symprec}). Between 0.01 and 0.3~\AA\ each of the eight rates and counterfactual rates of the table lies within the 95\% interval of the same quantity in the main record; at 0.001~\AA\ the rates of the 1960s are higher (0.271 and 0.192 against 0.240 and 0.167) and the other six lie within.
(iv) In the MP record a material is an entry, and the 49,224 entries form 48,509 distinct pairs of reduced composition and prototype. Counting each pair once, dated by its earliest entry, gives trends from the 1970s to 2010--2016 of $+11\%$ for prototypes and $-16\%$ for frameworks, against $-37\%$ and $-48\%$ for the stationary reference, and odds of novelty in 2010--2016 relative to the 1960s for compounds of three or more elements of 0.33 (0.28--0.38) and 0.34 (0.30--0.40).

\paragraph{Consistency of the labels with the stored cells.} For 499 materials (1.0\%) the multiplicities of the labelled orbits, divided by the number of lattice points of the conventional cell, do not add up to the number of atoms in the cell stored by the database. In 393 of them the stored cell is an integer multiple of the primitive cell (twice in 333, four times in 44, three times in 10 and more in 6); this does not affect the labels, but for these materials the number of atoms counted for the primitive cell is that of the stored cell. For the other 106 we found no explanation. Without all 499 materials the record has 16,498 prototypes and 9,144 frameworks, and the novelty rates of the 1960s and of 2010--2016 and the fixed-mix rate change by at most 0.001 (script \texttt{label\_check.py}).

\paragraph{General positions.} In 9,789 materials (20\%) every orbit lies on the general position of its space group; 4,380 of them are in $P2_1/c$ and 1,804 in $P\bar{1}$. For these the framework is fixed by the space group and the number of orbits, and they share 832 frameworks. Their share of the record rose from 9\% in the 1960s to 27\% in 2010--2016. Among them the novelty rate for frameworks fell from 0.22 in the 1960s to 0.05 in 2010--2016, and the odds of novelty at fixed class are 0.10 for prototypes and 0.06 for frameworks (Supplementary Tables~\ref{tab:special} and \ref{tab:robust}). Among structures with at least one orbit on a special position, whose frameworks record which positions of non-trivial site symmetry are occupied, the aggregate framework novelty rate was 0.16 in the 1960s and 0.21 in the 1970s and in 2010--2016, but at fixed class it fell: for compounds of three or more elements the odds of a new framework in 2010--2016 relative to the 1960s are 0.31 (0.26--0.37) in the MP record and 0.31 (0.24--0.39) in the COD.

\paragraph{Chemical novelty.} The labels do not name the elements, so a compound of elements never combined before does not found a prototype by construction. Of the materials of each decade since the 1960s, 45--50\% contain a set of elements that no earlier material of the record contains (23,902 sets in all). Their novelty rate for prototypes is lower than that of materials of known sets of elements in most decades and higher in the 1980s (0.34 against 0.31): 0.23 against 0.25 in the 1960s and 0.35 against 0.39 in 2010--2016. For frameworks the values are 0.15 against 0.18 and 0.16 against 0.17 (Supplementary Table~\ref{tab:chemsys}). At fixed cell and decade, materials with a new set of elements founded prototypes less often than the rest (odds 0.83, 0.78--0.87), so structural novelty is not chemical novelty.

\snote{The two references for the order of the record}{note:null}

Let $N$ be the number of materials and let a label be carried by $c$ of them. In a uniformly random order the label is absent from the first $n$ materials with probability $h(N,c,n)=\binom{N-c}{n}/\binom{N}{n}$, so that the expected number of distinct labels among the first $n$ materials is $\bar S(n)=\sum_{\ell}\left[1-h(N,c_\ell,n)\right]$. With $n(t)$ the number of materials reported by the end of year $t$, the expected novelty rate of the years $t_1<t\le t_2$ is $[\bar S(n(t_2))-\bar S(n(t_1))]/[n(t_2)-n(t_1)]$. This is the stationary reference. It depends on the record only through the abundances of the labels and the number of materials per year. It is the exact expectation of a comparison with randomly permuted publication years, which Nguyen et al.\cite{Nguyen2026} made by simulation for the structural communities of a learned embedding (Supplementary Note~\ref{note:resolution}).

For the reference that is stationary within classes the materials are divided into cells $s$ with $N_s$ materials, of which $n_s(t)$ have been reported by the end of year $t$; the order is uniformly random within each cell and the $n_s(t)$ are as observed. A label with $c_{\ell s}$ materials in cell $s$ is absent at $t$ with probability $\prod_s h(N_s,c_{\ell s},n_s(t))$, and $\bar S$ and the rate follow as before. Because orbit count and element count are properties of a prototype, a prototype lies in one cell; a framework can lie in several cells of element count. The reference keeps the observed growth of every cell and makes no assumption about why the cells grew as they did. Supplementary Table~\ref{tab:null} gives the result for other definitions of the cells, obtained from 200 random orders; for the grid of the main text the exact expectation and the mean over random orders agree within 0.002 in every decade from the 1960s, in both records.

Both references are conditional on the labels and abundances of the complete record, and both reach the observed number of labels at its end. A deficit of the observed curve relative to a reference in one period therefore implies an excess in another, and the levels of the ratio of observed to expected rates depend on the end year. The rise of that ratio and the back-tests, which use only the record up to each cut-off, do not.

A reference of this kind attributes to the drift everything that the composition of the record by cell can produce, and to the remainder everything else, including drift inside the cells. It is therefore a lower bound on the part of the plateau that a drift in the kinds of material studied explains.

\snote{Reuse of known prototypes}{note:reuse}

\paragraph{Model.} For every prototype $p$ and every five-year window $w$ from 1950--1954 to 2010--2014 that begins after the founding of $p$, let $y_{pw}$ be the number of materials of the window that adopt $p$, $k_{pw}$ the number of materials that adopted it before the window, $a_{pw}$ its age and $r_{pw}$ the number that adopted it in the preceding window. We fit $\ln \mathrm{E}[y_{pw}]=\alpha_{g(p,w)}+\beta_k\ln k_{pw}+\beta_a\ln a_{pw}+\beta_r\ln(1+r_{pw})$ by Poisson regression, where the baseline $\alpha$ is common to all prototypes of a window, or to the prototypes of a window and a cell of the grid of orbit count and element count, or of a window, a cell and a chemical family. There are 76,816 prototype--window pairs and 25,966 events. Standard errors are clustered by prototype. A negative binomial fit with the first baseline gives $\beta_r=0.58\pm0.03$, against $0.52\pm0.02$ for the Poisson fit.

\paragraph{Redrawn records.} A positive $\beta_r$ can arise without any dependence on recent use when the propensity of a prototype to be used changes with time for other reasons. We therefore compare with records in which every prototype keeps its founding year and its number of materials, and the years of its later materials are drawn anew: from the years of all materials after its founding (constant propensity relative to the whole record), from the years of the materials of its cell (constant propensity relative to its class of complexity), or from those of its cell and chemical family. A fourth comparison shuffles the years over all materials.

\paragraph{Results.} With one baseline per window, $\beta_r=0.52\pm0.02$ in the record against $-0.18\pm0.02$ when the years are redrawn from all materials, but $0.47\pm0.01$ when they are redrawn within the cell (Supplementary Table~\ref{tab:reuse}, Supplementary Fig.~\ref{fig:reuse}b). Under this baseline the drift of the record between cells generates nearly all of the coefficient: prototypes of a class that is currently being reported are used now and were used recently. With one baseline per window and cell the drift between cells is absorbed: the redrawn records give $-0.10\pm0.02$ and the record $0.39\pm0.03$, an excess of 0.48. With chemical family added to the baseline and to the redrawing the values are $-0.07\pm0.03$ and $0.31\pm0.03$, an excess of 0.39. Coefficients under different baselines are not parts of one total; each is read against the redrawn records that share its baseline.

\paragraph{Batches and research groups.} A publication that reports several isostructural compounds produces several uses at once. Counting each pair of publication and prototype once (18,610 events) gives $0.35\pm0.03$ with the baseline per window and cell, against $-0.08\pm0.02$, an excess of 0.43. Counting only publications none of whose authors appears on an earlier publication of the same prototype (12,414 events; authors identified by surname and first initial) gives $0.14\pm0.03$ against $-0.11\pm0.03$, an excess of 0.25, about half of the excess for all uses.

\paragraph{Dormancy and age.} Grouping prototype--window pairs by earlier and recent use, with uses counted once per publication, shows where the record differs from the strictest redrawn record (Supplementary Fig.~\ref{fig:reuse}c): prototypes not used in the preceding five years are used 20--40\% less than expected, and prototypes in recent use about as expected. The coefficient of age is small once recent use is included ($-0.05\pm0.02$ with the baseline per window) and is less negative than in the records redrawn after founding, so the record gives no evidence that prototypes fade with age as such. The spread of the years of use of a prototype is 4--5\% narrower than in the records redrawn within cells for the 489 prototypes used in at least ten publications.

\snote{Chemistry, use and the use law}{note:mech}

\paragraph{Groups by chemistry.} Each material is placed by its set of elements against the sets of earlier years: the set is known when an earlier material has the same set; an analogue when it is new but differs in one element from an earlier set of the same size, as the substitution of one element for another produces; and exploratory when it differs in two or more elements from every earlier set of its size. Novelty is judged against the whole record, and the groups only select whose outcomes are counted. The three groups have kept their shares since the 1960s: 47--52\%, 46--51\% and 2--3\% of each decade in the MP record, and 37--41\%, 54--59\% and 4--6\% in the COD (Supplementary Table~\ref{tab:mech}). Among compounds of three or more elements the share of known sets rose from 25\% in the 1960s to 46\% in 2010--2016 while that of analogues fell from 69\% to 51\% (COD, 19\% to 35\% and 72\% to 59\%), so that in this subset the record has moved toward chemical systems already reported. Exploratory materials found new prototypes most often (0.58 in 2010--2016, against 0.39 for known sets and 0.34 for analogues).

\paragraph{The decline in each group.} For compounds of three or more elements the odds that a material of 2010--2016 founds a new prototype, relative to one of the 1960s, are 0.34 (0.28--0.42) for known sets, 0.27 (0.23--0.33) for analogues and 0.38 (0.19--0.78) for exploratory sets, and for frameworks 0.31 (0.25--0.39), 0.33 (0.27--0.40) and 0.25 (0.13--0.49). The COD gives 0.37, 0.28 and 0.22 (0.08--0.59) for prototypes and 0.35, 0.29 and 0.31 (0.14--0.71) for frameworks, and its materials of 2017--2024 continue the decline in each group (prototypes 0.36, 0.27 and 0.21; frameworks 0.26, 0.28 and 0.22). A turn of research from exploration to the substitution of elements into known structures would have confined the decline to known sets and analogues; it is as large among exploratory materials, whose intervals are wide because they are few.

\paragraph{Experience.} The experience $E$ of a material is the number of materials of earlier years in its cell of the grid of ten orbit classes and four element classes; materials of the same year do not count. The use law is the logistic regression of novelty on indicators of the cell and $\ln(1+E)$, with no term in time, fitted to the materials from 1960 in cells with at least 30 of them (in both records every material of 1960--2016 qualifies), with standard errors clustered by publication. We call it the use law because it describes how the yield of novelty in a class falls with the use of the class; the name makes no claim about mechanism. Within a cell experience grows with time, so the two are separated only by cells explored at different times, such as a cell that received its thousandth material in the 1970s and one that received it in the 2000s. For compounds of three or more elements the coefficient of $\ln(1+E)$ is $-0.41$ ($-0.45$ to $-0.36$) for prototypes and $-0.35$ ($-0.39$ to $-0.32$) for frameworks in the MP record, and $-0.51$ ($-0.56$ to $-0.46$) and $-0.41$ ($-0.46$ to $-0.37$) in the COD (Supplementary Table~\ref{tab:exper}): each tenfold increase of the count multiplies the odds by 0.39 and 0.44 (COD, 0.31 and 0.39). Where novelty is rare the odds approximate the probability, so that the number of labels in a cell would grow roughly as $E^{1+\beta}$, with $\beta$ the coefficient: a Heaps relation within cells\cite{Tria2014}. In most cells novelty is not rare (main text Fig.~\ref{fig2}c), and fitted directly, with one intercept per cell over the ends of the years 1960--2016, the number of labels in a cell grows as the 0.87th power of its number of materials for prototypes and the 0.77th for frameworks in the MP record, and the 0.90th and 0.80th in the COD (0.72--0.82 over cell-years with at least 100 materials; script \texttt{heaps\_within\_cells.py}). The law, with one parameter in place of five decade indicators, fits better than the model with decades (AIC lower by 91 and 49 in the MP record and by 26 and 14 in the COD). With both in the model, the odds for 2010--2016 relative to the 1960s at fixed cell are 1.32 (0.84--2.07) for prototypes and 0.89 (0.61--1.30) for frameworks in the MP record and 0.98 (0.60--1.59) and 0.71 (0.45--1.11) in the COD, against 0.29--0.31 without experience, while the coefficient of experience stays negative ($-0.48$ and $-0.33$ in the MP record, $-0.43$ and $-0.29$ in the COD; all intervals exclude zero). The same holds among structures with at least four orbits.

\paragraph{Variants.} Counting experience in distinct labels of the cell instead of materials gives odds for 2010--2016 of 1.13 and 0.83 in the MP record and 0.78 and 0.60 (0.40--0.89) in the COD, so that for frameworks in the COD a residual decline remains in this variant. On a coarser grid of four orbit classes by four element classes the odds are 1.60 (1.06--2.42) and 1.03 in the MP record and 0.91 and 0.70 in the COD. Among structures with at least four orbits the variants range from 0.52 (0.34--0.81; COD frameworks, experience in distinct labels) to 1.70 (1.09--2.65; MP prototypes, coarser grid), and with labels refined by coordination the odds with the count are 1.81 and 1.89 (Supplementary Note~\ref{note:resolution}). Replacing experience by the age of the cell, the years since its first material, fits worse (AIC higher by 55 and 31 in the MP record and by 44 and 48 in the COD), and with experience and age in one model the coefficient of $\ln(1+\mathrm{age})$ is zero or positive (prototypes 0.83, 0.04 to 1.61; frameworks 0.13, $-0.39$ to 0.65; COD 0.75, $-0.06$ to 1.56, and 0.60, 0.08 to 1.13) while that of experience stays negative. Classes do not lose novelty with time as such, only with use.

\paragraph{Elements and binaries.} The law does not describe elements and binaries, whose novelty rose although their classes are the most explored. In the MP record their coefficient of experience is positive for prototypes (0.15, 0.02 to 0.28) and, with cell indicators, experience and decades in the model, their odds for 2010--2016 relative to the 1960s are 5.9 (3.6--9.7) for prototypes and 5.7 (3.3--9.8) for frameworks (COD, 3.3 and 2.6), against 2.2 and 1.35 in the models of the main text with decade, $\ln\norb$ and element class (Supplementary Table~\ref{tab:hetero}). The rise is largest among structures with up to six orbits (prototype novelty from 0.06 to 0.22 with 1--3 orbits and from 0.22 to 0.34 with 4--6; Supplementary Table~\ref{tab:fewelclass}). The record does not say why. Elements and binaries are 5\% of the materials of 2010--2016.

\paragraph{Use against random sampling.} If the materials of each cell were an exchangeable sample of a fixed repertoire, novelty would also fall with the number of materials already reported in the cell, so the law alone does not distinguish the depletion of a finite repertoire from other forms of diminishing yield. We therefore fitted it to records in which the labels of each cell are put in random order over the cell's dates. These records keep every material's cell, year and experience, and the repertoire of each cell as it stands at the end of the record; only the order in which the labels appear within the cells changes. On them the coefficient of experience is $-0.68$ ($-0.70$ to $-0.66$ over 20 orders) for prototypes and $-0.58$ ($-0.61$ to $-0.56$) for frameworks in the MP record and $-0.71$ and $-0.58$ in the COD, against $-0.41$, $-0.35$, $-0.51$ and $-0.41$ in the records as dated (Supplementary Table~\ref{tab:exper} and Fig.~\ref{fig:mech}a): each tenfold increase of the count multiplies the odds by 0.20--0.21 for prototypes and by 0.26 for frameworks under random order, by 0.31--0.39 and 0.39--0.44 in the records. Without experience in the model, the odds for 2010--2016 relative to the 1960s at fixed cell are 0.14--0.16 under random order, against 0.29--0.31 observed. Novelty within a class has thus fallen with use at 60--72\% of the rate, in log-odds per logarithm of the count, that random sampling of the class's eventual repertoire would produce: the arrangements a class turns out to hold have been found later than random sampling would have found them. This is the part of the excess of the observed rate over the reference that is stationary within cells which arises inside the cells (Supplementary Note~\ref{note:null}), and the reason why Chao1 and the Pitman--Yor model applied within cells still underpredict prototypes (Supplementary Note~\ref{note:open}).

\paragraph{Forecasts.} The law was specified after the COD record, including its materials of 2017--2024, had been examined; the estimators and the persistence rule were fixed before. As a forecast, the law is fitted to the materials from 1960 to the cut-off and applied to the materials first reported in the following ten years, each with the experience it has in the record, so that the forecast is conditional on the number of materials that each cell receives in the window, like the forecasts within cells of Supplementary Note~\ref{note:open}; the forecast is the sum of the predicted probabilities. At the cut-offs 1970, 1980, 1990 and 2000 the observed numbers of new prototypes are 1.07, 0.94, 0.98 and 0.97 times the forecasts in the MP record and 0.98, 0.93, 0.94 and 0.96 in the COD, and those of new frameworks 0.95, 1.03, 1.08 and 0.99, and 0.92, 1.02, 1.01 and 0.93 (Supplementary Table~\ref{tab:depl}). Decade indicators, with the window taking the indicator of the last decade of the training record (a decade with fewer than five years up to the cut-off being joined to the one before), change these ratios by at most 0.05; they bring half of them closer to one, and the mean absolute logarithm of the ratio is 0.040 with them and 0.046 without. For compounds of three or more elements the ratios lie within 0.92--1.06; for elements and binaries the law underpredicts, by up to 52\% for prototypes in the MP record, as their exception implies. When the materials of the window are instead allotted to the cells in the proportions of the preceding ten years, so that the drift of the window is unknown to the forecast, the observed numbers exceed the forecasts by 6--27\% from the cut-off 1980 in the MP record and by up to 12\% in the COD, and by 40--68\% at the cut-off 1970, when the record was leaving the trough of the 1960s: the law accounts for the decline within cells, and the drift of the window supplies the rest. For the COD materials of 2017--2024 the law, fitted to the record up to 2016, forecast 958 new prototypes against 1,013 observed (1.06) and 475 new frameworks against 477 (1.00); on the merged record it forecast 866 against 886 (1.02) and 369 against 368 (1.00).

\paragraph{Complexity inside the cells.} The cells of the grid are wide, and complexity keeps rising inside them, so a decline with the count of earlier materials could still be compositional. We therefore refitted the law with finer and continuous controls (Supplementary Table~\ref{tab:complexity}): the main grid with $\ln\norb$, the logarithm of the number of atoms in the primitive cell, $\ln(1+I_G)$, with $I_G$ the structural information content in bits per cell, and the number of elements as covariates inside the cells; a grid of exact orbit counts up to 24 (then 25--30, 31--40, 41--60 and more) by exact element counts up to six or more, with 92 occupied cells for compounds of three or more elements and experience counted in its cells, with and without the covariates; and cells formed by the deciles of $I_G$ and the four element classes. For compounds of three or more elements a tenfold increase of the count multiplies the odds of a new prototype by 0.38--0.44 and of a new framework by 0.43--0.44 in the MP record, and by 0.29--0.35 and 0.34--0.39 in the COD, against 0.39 and 0.44 (COD 0.31 and 0.39) on the main grid. With decades instead of experience the odds for 2010--2016 are 0.31--0.40 relative to the 1960s and 0.41--0.44 relative to the 1970s (COD 0.27--0.36 and 0.33--0.41), so that the decline at fixed class does not rest on the trough of the 1960s. With both in the model the odds are 0.86--1.59 relative to the 1960s and 0.88--1.18 relative to the 1970s in the MP record and 0.71--1.17 relative to the 1960s in the COD, and their intervals include one in every variant except the cells of information content for prototypes in the MP record (1.59, 1.03--2.48), where the count more than absorbs the decline. Fitted to records in random order within the cells of each grid, the law gives factors of 0.19--0.21 for prototypes and 0.25--0.26 for frameworks, so that the observed slope is 53--62\% of the random one in the MP record and 66--78\% in the COD.

\paragraph{A placebo count.} If the law were a calendar trend in disguise, any count that rises with time would fit as well as the count of the material's own cell. We replaced the experience of each material by the number of materials reported before its year in the cell that a random permutation of the cells with at least 30 materials from 1960 assigns to its own (50 permutations; Supplementary Table~\ref{tab:placebo}). A permutation leaves on average one cell with its own count, which can only favour the placebo. The placebo count rises with time as the true one does but does not follow the use of the material's own class. For compounds of three or more elements its coefficient is weaker ($-0.33$, with a 95\% range of $-0.37$ to $-0.27$ over the permutations, against $-0.41$ for prototypes in the MP record; $-0.31$ against $-0.35$ for frameworks), and it fits worse in every permutation: by 140 units of AIC (95\% range 50--223) for prototypes and 82 (36--149) for frameworks in the MP record, by 86 and 46 in the COD record to 2016 and by 190 and 104 in the merged record to 2024.

\paragraph{Out of sample.} At the cut-offs 1970, 1980, 1990 and 2000, and in 2016 for the materials of 2017--2024 in the COD and the merged record, the law fitted to the record up to the cut-off was compared with four other models of the same cells, fitted in the same way: the cells alone, the cells with decade indicators (the window taking the indicator of the last decade of the training record, a decade with fewer than five years up to the cut-off being joined to the one before, so that at the cut-off 1970, with a single decade, this model equals the cells alone), the cells with experience and decades, and the persistence of each cell's rate over the ten preceding years, pooled with the cell's whole earlier record with the weight of ten materials (for 2017--2024 this gives 0.96 and 0.88, against 0.97 and 0.89 when cells with fewer than 20 recent materials take the overall rate, as in the tests of Supplementary Note~\ref{note:cod}). They were scored by the mean log-loss of the materials of the window and by the ratio of observed to forecast new labels (Supplementary Table~\ref{tab:oos}). The law has a lower log-loss than the model with decades in all 20 comparisons, by 0.8--4.9\%, and lower than the cells alone and than persistence in all 20 (main text Fig.~\ref{fig:mech}e). Adding decades to the law lowers the log-loss in 11 of the 20 comparisons, by at most 0.6\%. Over the ten-year windows the observed numbers are 0.69--0.91 of the forecasts of the cells alone and 0.73--0.92 of those of persistence, which do not follow the decline within cells, and 0.92--1.08 of those of the law; for 2017--2024 they are 0.74--0.89, 0.88--0.99 and 1.00--1.06.

\paragraph{What the law does not say.} The law describes how the yield of novelty in a class has fallen with its use. It does not give a number of types remaining in a class, and as a forecast it must be told the classes of the new materials. It is identified only across cells, and it does not say why chemists have moved to more complex classes.

\snote{Open-ended and growing reservoirs}{note:open}

\paragraph{The Pitman--Yor model.} Chao1 and the estimators derived from it assume a closed population. The two-parameter Poisson--Dirichlet (Pitman--Yor) process allows an open-ended one: with discount $0\le\sigma<1$ and concentration $\theta>-\sigma$ the number of labels grows without bound, as $n^{\sigma}$, and the probability that the next material has a new label, given $n$ materials in $k$ labels, is $(\theta+k\sigma)/(\theta+n)$. We fitted $\sigma$ and $\theta$ by maximum likelihood to the partition of the materials up to each cut-off into labels, and forecast the number of new labels among the next $m$ materials by its posterior expectation (Methods). The fitted discount is 0.63--0.67 for prototypes and 0.53--0.56 for frameworks in the MP record and 0.67--0.73 and 0.58--0.62 in the COD, a heavy-tailed reservoir without bound. Even so, the model underpredicts the following ten years at every cut-off, by factors of 1.39--1.96 for prototypes and 1.36--1.88 for frameworks in the MP record and 1.41--2.14 and 1.40--1.91 in the COD, and the materials of 2017--2024 by 1.63 and 1.46 in the COD and 1.88 and 1.71 in the merged record (Supplementary Table~\ref{tab:open}). Refitted on 20 random orders of the record it is accurate (0.97--0.99 for prototypes, 0.96--0.98 for frameworks). The model is exchangeable; the record is not.

\paragraph{Heaps' law.} A power law $S=an^{b}$ for the number of labels $S$ after $n$ materials, fitted at the ends of the twenty years before the cut-off and extrapolated, uses the order of the record, like persistence. Its exponent is 0.82--1.11 for prototypes and 0.71--0.94 for frameworks in the MP record, and the observed numbers lie within 0.87--1.56 and 0.85--1.37 of its forecasts. It errs most at the cut-offs 1965--1975, when it extrapolates the growth of the trough of the 1960s; from 1985 it is within 0.97--1.12 for prototypes and 1.00--1.12 for frameworks. For the materials of 2017--2024 it gives 1.14 and 1.04 in the COD and 1.14 and 1.03 in the merged record.

\paragraph{Within cells.} Made separately in each cell of the grid, with the number of materials that the cell receives in the window, and summed, Chao1 underpredicts much less: by 1.19--1.32 for prototypes and 0.99--1.12 for frameworks in the MP record (Pitman--Yor, 1.14--1.23 and 0.93--0.98) and by 1.04--1.48 and 0.85--1.22 in the COD. These are decompositions rather than forecasts, because they use the classes of the window. Most of the failure of the estimators on the whole record therefore comes from the drift between cells, as the controls of Fig.~\ref{fig4}b show, and the rest, for prototypes, from the slower fall of novelty with use than random sampling within cells implies (Supplementary Note~\ref{note:mech}).

\paragraph{Persistence on shuffled records.} On the same random orders the persistence rule overpredicts: the observed numbers are 0.81--0.90 of its forecasts for prototypes and 0.72--0.86 for frameworks, since in a shuffled record novelty declines as the reservoir is used. The accuracy of persistence on the record as dated is a property of the record, not of the rule.

\snote{The Crystallography Open Database}{note:cod}
\paragraph{Record.} The COD\cite{Grazulis2009,Grazulis2012} collects crystal structures taken from the literature and from depositions. We retrieved its metadata year by year for two queries, entries without carbon and entries with carbon but without hydrogen (76,568 entries in all), and the crystallographic information files of these entries from a public mirror. Each file was parsed with pymatgen (occupancy tolerance 1.05) and, if fully ordered, labelled with spglib at 0.1~\AA\ and the anonymisation of the main record, from the structure as published. The outcome of every entry is given in Supplementary Table~\ref{tab:codrecord}: 37,260 entries were labelled with a site composition equal to the declared formula and 165 without a declared formula to compare with; left out were 3,593 entries whose site composition differs from the declared formula, 32,174 with partial or mixed occupancy and 3,376 that could not be read or analysed. Labelled entries dated 1900--2016 (2024 for the extended record) were merged into materials, one per reduced composition and label, each dated by its earliest entry; the publication of a material is identified by the journal, year, volume, first page and authors of that entry. This gives 24,962 materials from 18,384 publications to 2016, and 26,919 materials to 2024.

\paragraph{Differences from the main record.} The COD structures are as published, not relaxed, so the symmetry found at a given tolerance reflects the experimental coordinates. The scan of the symmetry tolerance (Supplementary Table~\ref{tab:symprec}) was made for the MP record only; the COD structures were labelled at 0.1~\AA. The COD contains more materials with a mineral name (1,837 to 2016) and has no editorial merging of entries. The share of its entries with partial or mixed occupancy rose from 26\% in the 1960s to 51\% in the 2000s and fell to 46\% and 35\% in the 2010s and 2020s (Supplementary Fig.~\ref{fig:cod}c); such entries are left out of the ordered record, as their counterparts are absent from the ordered MP record, and treated in Supplementary Note~\ref{note:disorder}. The two records are alike in composition: in the 1960s their materials have median orbit counts of 3 and 3 and four or more elements in 10\% of cases, and in 2010--2016 the COD materials are somewhat more complex (median 11 orbits against 9, 40 atoms in the cell against 34, four or more elements in 66\% against 59\%, all atoms on general positions in 33\% against 27\%; Supplementary Table~\ref{tab:profile}). Two variants address the composition of the record: carbon-free entries only (23,216 materials) and the record without entries dated to compilations, theses or personal communications (24,681 materials). Both agree with the full COD record (last rows of Supplementary Table~\ref{tab:robust} and Supplementary Fig.~\ref{fig:robust}).

\paragraph{Results.} The scripts of the main record were run unchanged. Novelty rates by decade with both references are in Supplementary Table~\ref{tab:codrates} and within classes in Supplementary Table~\ref{tab:codclass} and Supplementary Fig.~\ref{fig:cod}d--f; the odds within subsets, the counterfactuals and the decomposition into new frameworks and new decorations are given beside those of the main record in Supplementary Tables~\ref{tab:hetero}, \ref{tab:cf2} and \ref{tab:decorclass}; back-tests are in Supplementary Table~\ref{tab:codbacktest}. The COD rates are higher than those of the MP record in every decade (prototypes 0.50 against 0.37 in 2010--2016), as expected for a record half the size, which has seen fewer labels at any date; the trends agree. In the COD the framework rate of the last twenty years declined less than the stationary reference ($-8\%$ against $-22\%$ between the windows 1995--1999 and 2015--2016), whereas in the MP record it declined at the same pace.

\paragraph{Sources.} The inorganic content of the COD came by different routes: the American Mineralogist Crystal Structure Database (COD numbers 9000000--9999999; 2,441 materials to 2016), the journals of the IUCr (3,554) and the other journals (18,967). Novelty is judged against the earlier materials of the whole record, whatever their source (Supplementary Table~\ref{tab:sources}). The other journals hold 83\% of the materials of 2010--2016, against 70\% of those of the 1970s; there the prototype rate rose by 22\% from the 1970s to 2010--2016 (0.411 to 0.502) and the framework rate fell by 6\%. Among minerals the prototype rate rose by 5\% and the framework rate fell by 2\%; in the IUCr journals the two fell by 33\% and 46\%. At fixed class the odds of novelty in 2010--2016 relative to the 1960s for compounds of three or more elements are below one in every source: 0.35 (0.28--0.45) for prototypes and 0.38 (0.30--0.48) for frameworks in the other journals, 0.21 (0.13--0.33) and 0.20 (0.13--0.31) in the IUCr journals and 0.48 (0.23--1.00) and 0.47 (0.25--0.89) among minerals, against 0.32 (0.26--0.40) and 0.32 (0.27--0.39) for the whole record. No single route of entry carries the aggregate trend or the decline at fixed class.

\paragraph{The test on later materials.} The record to 2024 contains 1,957 materials first reported in 2017--2024, against 3,341 in 2010--2016; the annual number falls after 2020, as deposition lags publication (Supplementary Fig.~\ref{fig:cod}a). The forecasts for these materials were made from the record up to 2016 exactly as at the earlier cut-offs, with the estimators and the persistence rule of the main record, which were fixed before the COD was examined. The use law was specified afterwards, when the COD record including its materials of 2017--2024 had been examined; it is fitted in the same way at every cut-off, but its test on these materials is not blind (Supplementary Note~\ref{note:mech}). Split into 2017--2020 and 2021--2024 (the latter forecast from the record to 2020), the persistence ratios are 1.00 and 1.13 for prototypes and 0.94 and 0.95 for frameworks, and the Chao1 ratios 1.58 and 1.75, and 1.48 and 1.50 (Supplementary Table~\ref{tab:codforecast}). At fixed class, in a fit to the record to 2024, the odds of novelty for compounds of three or more elements in 2017--2024 relative to the 1960s are 0.32 (0.25--0.40) for prototypes and 0.28 (0.23--0.35) for frameworks in the COD, against 0.34 and 0.34 for 2010--2016 in the same fit (0.32 and 0.32 in the fit to the record to 2016, which estimates the baseline and the coefficient of $\ln\norb$ without the later materials), and 0.33 (0.27--0.41) and 0.33 (0.27--0.40) in the merged record, while for elements and binaries the prototype odds rose further (COD 1.95, 1.03--3.70; merged 2.32, 1.22--4.39).

\paragraph{Materials of 2025--2026.} Before any analysis read COD materials dated after 2024, of which only the numbers of entries per year had been seen, the record, the forecasters, their code and the comparisons to be reported were fixed in a dated plan (5 December 2026), which is provided with the code, the code being that of the test on 2017--2024 with only the cut-off and the end year changed (the short script that applies it to the new windows was saved 17 s after the plan and first run 28 s later): the record built with the same filters to 2026 (27,188 materials), training on the materials to 2024 and testing on the 269 materials of 2025--2026, with persistence over 5, 10 and 20 years, persistence of the rates of the 40 cells at the mix of the test materials, Chao1 and the other estimators, and the use law given the cells of the test materials, at the mix of the preceding ten years and with decades. All of these results are reported (Supplementary Tables~\ref{tab:codforecast} and \ref{tab:depl}). The 269 materials contain 128 new prototypes (rate 0.48, 0.41--0.55) and 61 new frameworks (0.23, 0.15--0.30). Persistence of the preceding ten years gives ratios of 0.94 and 0.92 (five years, 0.88 and 0.90; twenty years, 0.97 and 0.90), persistence of the cells' rates at the mix of the new materials 0.96 and 0.94, the use law 1.09 and 1.03 given the cells, 1.00 and 0.97 at the preceding mix and 0.99 and 0.99 with decades, and Chao1 1.48 and 1.39. The Pitman--Yor model was not in the plan and is not reported for this window. Split by year, persistence gives 1.03 and 1.14 for the 165 materials of 2025 and 0.79 and 0.58 for the 104 of 2026 (forecast from the record to 2025), a year incomplete at the retrieval date. As for 2017--2024, the law given the cells underpredicts elements and binaries (9 new prototypes against 3.7 forecast) and is close for compounds of three or more elements (1.04 and 0.94).

\paragraph{The two records merged.} A label new to one record may occur in the other. The merged record dates a material present in both by the earlier of its two years; to 2016 it has 53,767 materials, 19,185 prototypes and 10,621 frameworks, and to 2024 it has 55,642 materials. Its novelty rates follow the same course as those of each record (Supplementary Table~\ref{tab:codrates}): from the 1970s to 2010--2016 they change by $+18\%$ for prototypes and $-11\%$ for frameworks, against $-36\%$ and $-47\%$ for the stationary reference. For the materials of 2017--2024 it is the stricter test, since a label counts as new only if neither record has it before the material's date; persistence then underpredicts prototypes by 18\% at the observed mix and is exact at the mix of the new materials (Supplementary Table~\ref{tab:codforecast}), the use law at the mix of the preceding ten years underpredicts by 22\% and 12\%, and the use law given the classes of the new materials gives 1.02 and 1.00.

\paragraph{Overlap.} To 2016, 19,704 of the 24,962 COD materials (79\%) are also in the MP record, where they correspond to 20,078 of the 49,224 materials (41\%; a COD material can match several MP entries with the same composition and label). With the COD record to 2024 the shared materials number 19,786, 73.5\% of the COD materials and 40.8\% of the MP materials, and 94\% of the reduced compositions present in both records share at least one prototype (Supplementary Table~\ref{tab:overlap}). Of the 1,013 prototypes that the COD founds after 2016, 127 already occur in the MP record, and of the 33,944 prototypes of the computed catalogue absent from the MP record, 126 occur in the COD, 18 of them first dated after 2016.

\paragraph{Materials held by one record.} The trends hold in the materials that only one of the two records holds (Supplementary Table~\ref{tab:disjoint}). The 29,146 MP materials that the COD lacks change by $+27\%$ for prototypes and $-3\%$ for frameworks from the 1970s to 2010--2016, and their odds of novelty in 2010--2016 relative to the 1960s are 0.36 (0.30--0.43) and 0.37 (0.31--0.45) for compounds of three or more elements; the 5,258 COD materials that the MP record lacks give 0.38 (0.25--0.58) and 0.33 (0.22--0.49). The shared materials give 0.33 and 0.34 in the MP record and 0.28 and 0.29 in the COD. Each subset also exceeds its own stationary reference, obtained by putting the whole record in random order and averaging the rates of the subset over 100 orders: the materials that only the MP record holds change by $+27\%$ and $-3\%$, against $-36\%$ and $-48\%$, those that only the COD holds by $+9\%$ and $-30\%$, against $-23\%$ and $-34\%$, and the shared materials by $-2\%$ and $-26\%$, against $-41\%$ and $-50\%$, in the MP record and by $-12\%$ and $-31\%$, against $-39\%$ and $-49\%$, in the COD. The frameworks that only the COD holds thus decline almost as fast as their reference.

\snote{Stability of the labels}{note:stability}

\paragraph{Repeated determinations.} A label splits one arrangement when equivalent descriptions carry different Wyckoff letters or when a small distortion lowers the symmetry found. How often this happens can be measured on compounds determined more than once. In the COD, ordered entries with the same reduced composition and space group from different publications, one entry per publication, were taken as determinations of one compound; 3,277 compounds have two or more (Supplementary Table~\ref{tab:stability}). The share of entries that carry the most common label of their compound is 96.3\% with 1--3 orbits, 94.2\% with 4--6, 94.3\% with 7--11 and 90.5\% with twelve or more, and nearly the same for frameworks. Entries published from 1990 agree less often than earlier ones (90.4\% against 98.0\% with 1--3 orbits, 89.6\% against 91.9\% with twelve or more). Not every disagreement is a split: polymorphs of equal space group, determinations at other temperatures or pressures and errors of determination also disagree.

\paragraph{A worst-case bound.} If every entry off the modal label of its compound were a split, and every split founded a spurious label, the observed novelty rate $o$ of an orbit class with instability $s$ would exceed the true rate $t$ as $o=t+s(1-t)$ (Methods). With $t=\max(0,(o-s)/(1-s))$ applied class by class, the trend of the MP prototype rate from the 1970s to 2010--2016 becomes $+10\%$ with the instability of all entries and $+1\%$ with that of the era (entries before 1990 for the 1970s, from 1990 for 2010--2016), against $+11\%$ observed and $-38\%$ for the stationary reference; the framework trend becomes $-29\%$ and $-45\%$, against $-15\%$ observed and $-49\%$ stationary. In the COD the bounds are $+3\%$ and $-2\%$ for prototypes and $-26\%$ and $-33\%$ for frameworks, against $-34\%$ and $-45\%$ stationary. The bound is extreme: a split founds a new label only when the split label has not occurred before, and the bound by era applies the instability of entries published from 1990 to all materials of 2010--2016. Under it the prototype trend stays far from the stationary reference, while the framework trend of the MP record comes close to it.

\paragraph{Relaxed against published structures.} The MP labels come from structures relaxed by density-functional theory, the COD labels from structures as published. For the 16,043 reduced compositions that carry exactly one label in each record, the two records agree on the prototype for 94.3\%, on the framework for 94.7\% and on the space group for 99.2\%; agreement on the prototype rises with complexity, from 92.4\% with 1--3 orbits to 96.7\% with twelve or more.

\snote{Disordered entries}{note:disorder}

\paragraph{Labelling.} Of the inorganic COD entries, 32,174 (42\%) have partial or mixed occupancy, a share that rose from 26\% of the entries of the 1960s to 51\% of those of the 2000s and then fell to 46\% and 35\% (Supplementary Table~\ref{tab:codrecord}). The main COD record leaves them out, as their counterparts are absent from the ordered MP record. To test whether this selection shapes the trends, we labelled them through their average structures. Every site was given a pseudo-species defined by its occupation, the elements and their occupancies rounded to 0.01 with a vacancy share where the occupancies add up to less than one, and the structure was labelled with spglib at 0.1~\AA\ and the anonymisation of the main record: the framework is that of the average structure and the prototype is its decoration by pseudo-species. The entries treated here are the 33,313 entries with coordinates that have partial or mixed occupancy or are flagged as disordered in the database, which the ordered labelling did not parse. Of these, 32,481 were labelled (568 failed in the symmetry search, 237 exceeded the memory limit, 17 had more than 3,000 sites and 10 could not be read), and for 97.9\% of these the space group found equals the declared one. Of the labelled entries, 68.6\% have at least one site of mixed occupation, 54.0\% at least one partially occupied site and 24.3\% positional disorder, two sites closer than 0.9~\AA. After the check of the composition against the declared formula and the restriction to 1900--2016, 25,682 entries remain, which add 21,291 materials to the 24,962 of the ordered record (46,253 materials in 18,679 prototypes).

\paragraph{Results.} With the disordered materials the prototype rate changes by $+8\%$ from the 1970s to 2010--2016 (0.44 to 0.47) and the framework rate by $-13\%$ (0.30 to 0.26), against $-36\%$ and $-48\%$ for the stationary reference of the same record, and for compounds of three or more elements the odds of novelty in 2010--2016 relative to the 1960s are 0.39 (0.34--0.46) for prototypes and 0.37 (0.32--0.43) for frameworks (Supplementary Table~\ref{tab:disorder}). Without the entries with positional disorder (41,530 materials) the trends are $+5\%$ and $-18\%$, against $-37\%$ and $-48\%$, and the odds 0.36 and 0.33.

\paragraph{Antecedents.} A founder of the ordered record can be preceded by a disordered entry whose average structure has the same label. This is the case for 2.0--4.2\% of the prototype founders of each decade, and for 4.0--5.8\% of the framework founders before 1990 and 8.9--10.0\% from 1990. Discounting these founders would change the trends of the ordered COD record from $+4\%$ to $+3\%$ for prototypes and from $-17\%$ to $-22\%$ for frameworks, against $-34\%$ and $-45\%$ stationary.

\snote{Recurring labels}{note:recur}

Two-thirds of the prototypes are represented by a single material, whereas a structure type of the ICSD contains at least two compounds. To see whether singleton labels carry the trends, we counted as founders of recurring labels the materials whose label is new and is adopted by at least one further material within ten years. The outcome is complete for founders reported up to 2006, so the comparison runs from the 1960s to the 2000s (2000--2006). In the MP record 3,323 of the 13,538 prototypes founded to 2006 recur within ten years, and 2,526 of the 7,831 frameworks (Supplementary Table~\ref{tab:recur}). Founders of recurring prototypes number 0.077, 0.088, 0.074, 0.080 and 0.077 per material in the five decades, while the stationary reference falls from 0.093 to 0.023 and the reference within classes from 0.080 to 0.043; founders of recurring frameworks fall from 0.070 to 0.047 per material, and the two references from 0.080 to 0.015 and from 0.075 to 0.027. At fixed class the odds of founding a recurring label in the 2000s relative to the 1960s are 0.52 (0.44--0.61) for prototypes and 0.31 (0.26--0.38) for frameworks among compounds of three or more elements, and 0.70 (0.43--1.14) and 0.46 (0.25--0.82) among elements and binaries. The COD gives the same picture (0.46 and 0.25 for compounds of three or more elements). Neither the plateau of the aggregate rate nor the decline at fixed class is a product of singleton labels. In the merged record to 2024, where the outcome is complete for founders reported up to 2014, founders of recurring prototypes number 0.071 to 0.084 per material from the 1960s to the 2000s and 0.062 in 2010--2014, while the stationary reference falls from 0.090 to 0.011 and the reference within classes from 0.077 to 0.022 (Supplementary Fig.~\ref{fig:templates}b). The founders of recurring prototypes moved with the drift: their median orbit count rose from 6 in the 1960s to 11 in the 2000s, and to 12 in 2010--2014 in the merged record, and their share with four or more elements from 19\% to 62\%, and 74\% (Supplementary Fig.~\ref{fig:templates}c). Supplementary Fig.~\ref{fig:templates}d--i shows for each decade the founder whose prototype was adopted within ten years by materials from the most other publications, and Supplementary Table~\ref{tab:templates} lists the next three; a founder is the first material of its prototype in the record, not necessarily the compound that names the structure type.

\snote{The record and its dates}{note:dating}

\paragraph{Source.} A material is dated by the earliest year among the literature references that the Materials Project stores for it, after the removal of the citations of the databases themselves. Of the 51,568 ICSD-linked entries, 51,557 have a date. The date is the earliest among the references of the ICSD records that the Materials Project merged into the material; it need not be the first determination of the structure in the literature.

\paragraph{Calculated structures.} The Materials Project flags 2,333 of the dated entries as theoretical. These are structures that the ICSD holds as calculated\cite{Zagorac2019}; they make up 0.2--1.7\% of the dated entries of the decades from the 1960s to the 1990s, 7\% of those of the 2000s and 19\% of those of 2010--2016. They are excluded throughout. With them the novelty rate for prototypes in 2010--2016 is 0.34 in place of 0.37 and the pooled odds of novelty at fixed class are 0.59 in place of 0.49 (Supplementary Table~\ref{tab:robust}).

\paragraph{Compilations.} A date taken from a compilation would be later than the original report. We searched the journal field of the dating reference for the names of compilations, handbooks, monographs and dissertations. Before 1990 this finds 60 materials, at most 1.8\% of a decade. From 1990 it finds 1,243, of which 1,109 are in the journals \emph{Acta Crystallographica Section E} and \emph{Zeitschrift f\"ur Kristallographie -- New Crystal Structures}, whose names match the search but which publish original determinations, and most of the rest are dissertations.

\paragraph{One or several reference years.} For 37,609 materials (76\%) all references carry the same year; for 11,615 the earliest of several years is used, with a median span of 19 years between the earliest and the latest. A material enters the second group when it has been determined again or cited in a later structural paper, so the group is selected by later study: its share falls from 52\% of the materials of the 1960s to 13\% of those of the 1990s and 3\% of those of 2010--2016. Analysed as a record of its own, with novelty judged against its own earlier materials, it shows no decline (odds 1.29 for prototypes and 1.25 for frameworks; Supplementary Table~\ref{tab:robust}), but this comparison sets the well-studied record of the 1960s against a small and unrepresentative part of the recent one. With novelty judged against the whole record, the group selecting only whose outcomes are counted, its odds for compounds of three or more elements are 0.48 (0.31--0.75) for prototypes and 0.53 (0.32--0.89) for frameworks and those for elements and binaries 4.95 (1.96--12.51), so that its pooled odds (0.80, 0.53--1.21) average opposite movements (Supplementary Table~\ref{tab:datingfu}). The materials with one reference year give 0.32 (0.27--0.38) and 0.34 (0.29--0.41).

\paragraph{Equal follow-up.} The unequal follow-up of the two groups can be removed by counting a material as re-referenced only when one of its references carries a year after its first and at most $F$ years later, and by using only materials dated up to $2016-F$. With $F=5$, 4,436 materials are re-referenced, 19\% of those of the 1960s and 6\% of those of the 2000s. Among them the odds of a new prototype in the 2000s relative to the 1960s are 0.23 (0.15--0.33) for compounds of three or more elements, against 0.41 (0.35--0.47) among the 40,833 materials that are not re-referenced; for frameworks they are 0.27 (0.18--0.42) and 0.44 (0.38--0.50). With $F=10$ the values are 0.25 and 0.41 for prototypes and 0.31 and 0.44 for frameworks (Supplementary Table~\ref{tab:datingfu}). With equal follow-up the decline at fixed class is present, and stronger, among the materials whose dates rest on several references.

\paragraph{Errors in dates.} Shifting every date by a random number of years, uniform between $-3$ and $+3$ or between $-5$ and $+5$, changes the novelty rates of the 1960s and of 2010--2016 by about 0.02 and leaves the odds at 0.43 and 0.40 (prototypes) and 0.40 and 0.39 (frameworks). Dropping the incomplete years 2015 and 2016 changes the rates by at most 0.002, the fixed-mix rate by at most 0.003 and the odds by at most 0.01 (Supplementary Table~\ref{tab:robust}).

\paragraph{The second record as a check.} The dates of the COD are those of the publication from which each entry was taken and are independent of the MP provenance records. Of the 19,786 materials in both records (COD to 2024), 83.2\% have the same first-report year in the two and 86.2\% years within two of each other; the COD date is later by more than five years for 11.1\% and the MP date for 0.5\%. Agreement on the year is lowest for materials that the MP dates before 1960 (50--72\% by decade) and highest since 2000 (95--97\%; Supplementary Fig.~\ref{fig:cod}b and Supplementary Table~\ref{tab:overlap}). Where the two disagree, the MP date is almost always the earlier one, so a lag of the MP dates behind first publication cannot be the origin of the trough of the 1960s or of the later plateau, both of which are present in the COD record.

\paragraph{COD dates in the MP record.} The date of an MP material is the earliest reference among the ICSD records that the Materials Project merged into it, so it depends on that merging. In a variant, each of the 20,162 MP materials whose reduced composition and prototype occur in the COD record to 2024 takes the year and publication of the earliest COD entry of that material: 3,460 change year, 2,549 of them move to another decade, and the 84 whose COD year falls after 2016 are left out. The trends from the 1970s to 2010--2016 become $+7\%$ for prototypes and $-19\%$ for frameworks, against $-39\%$ and $-50\%$ for the stationary reference, the drift between cells reproduces 57\% and 33\% of the difference in trend, and the odds at fixed class for compounds of three or more elements are 0.33 (0.28--0.38) and 0.33 (0.29--0.39). Taking the earlier of the two years moves 223 materials to an earlier decade and leaves the trends at $+11\%$ and $-15\%$ (Supplementary Tables~\ref{tab:geom} and \ref{tab:robust}).

\snote{The computed catalogues}{note:gnome}

The GNoME catalogue\cite{Merchant2023} was read from the summary table of its public release (554,054 structures) and labelled with the code and tolerance used for the experimental record. Supplementary Table~\ref{tab:gnome} gives its composition by orbit count and Supplementary Table~\ref{tab:gnomecmp} the comparison with the experimental materials of 2010--2016. The catalogue consists of structures relaxed by density-functional theory, like the MP record, so the labels are comparable. Its structures were generated in large part by substitution into known structures and by random search, and its distribution over space groups differs from that of experimental structures, as noted before\cite{Cheetham2024}: 44\% of its structures are in $Pm$, $P1$, $Amm2$ or $Cm$, groups that hold 0.7\% of the experimental record. Every Wyckoff position of these four groups has free coordinates, so that a framework in them records how many atoms lie on each kind of position and little else, and many structures share each framework. This is why the share of catalogue structures on new frameworks is high while the number of distinct new frameworks per structure is low. Structures with all atoms on general positions are 17.7\% of the catalogue against 27.3\% of the experimental materials of 2010--2016. Absence of a prototype from the experimental record used here does not imply absence from the literature, since the record is the ordered, ICSD-linked part of the MP; 126 of the 33,944 catalogue prototypes absent from it occur in the COD.

\paragraph{Matched sets.} Because the catalogue differs from the experimental frontier in composition and complexity, we drew 200 sets of catalogue structures matched to the number of experimental materials of 2010--2016 in each cell of the grid; they hold 5,652 structures, because one cell with four experimental materials has no catalogue structure. They contain 2,760 (2,709--2,817) distinct new prototypes and 790 (757--824) distinct new frameworks, against 2,090 and 923 among the experimental materials; random sets of the same size contain 3,001 (2,936--3,065) and 755 (722--789) (Supplementary Table~\ref{tab:catalogues}). The deficit of distinct new frameworks remains among structures with at least one orbit on a special position (700, 670--727, against 846), without the space groups $Pm$, $P1$, $Amm2$ and $Cm$ (795, 760--829, against 906) and when the catalogue is judged against the record before 2010 instead of the whole record (840, 804--882, against 923).

\paragraph{A second catalogue.} The Materials Project holds 102,809 active entries without an ICSD identifier, all flagged as theoretical: structures computed without a counterpart in the ICSD, generated by the project's workflows, which include substitution into known structures\cite{Hautier2011} and the enumeration of orderings. Like the GNoME structures they were relaxed by density-functional theory, and 38,198 of them lie within 50~meV per atom of the convex hull. They fall into 25,139 prototypes, 20,481 of them absent from the experimental record, on 12,852 frameworks, 8,830 of them new. Their composition is closer to that of the experimental frontier than GNoME's (four or more elements in 47\% of the structures), and 22\% of them lie in $Pm$, $P1$, $Amm2$ or $Cm$. Relative to the whole experimental record, 40\% have a known prototype, 21\% decorate a known framework in a new way and 39\% lie on a new framework (36\%, 23\% and 41\% at the experimental mix). Sets matched to the experimental mix contain 2,449 (2,389--2,510) distinct new prototypes and 1,230 (1,181--1,272) distinct new frameworks, against 2,090 and 923 among the experimental materials, 33\% more new frameworks. The excess persists among structures with at least one orbit on a special position (1,157, 1,120--1,200, against 846), without the four space groups (1,305, 1,252--1,353, against 906), against the record before 2010 (1,278, 1,229--1,332, against 923) and within 50~meV per atom of the hull (1,197, 1,153--1,238, against 923). The share of structures on new frameworks and the number of distinct new frameworks per structure thus rank the two catalogues in opposite orders: GNoME places more of its structures on new frameworks, but its new frameworks are shared by many structures.

\snote{The resolution of the label}{note:resolution}

\paragraph{A ladder of labels.} Whether novelty declines depends on how finely structures are distinguished. We computed ten labels on the same dated record, from coarse to fine (Supplementary Table~\ref{tab:ladder}): the space group (213 classes in the record); the crystal system with the number of orbits (414); the space group with the number of orbits (2,947); the space group with the set of occupied Wyckoff letters, without their multiplicities (3,240); the framework with orbits named by site symmetry (7,494); the framework (9,257); the stoichiometry with the space group (11,666); the prototype with orbits named by site symmetry (15,223); the prototype (16,666); and the prototype refined by coordination (27,038; below). For each we give the novelty rate by decade and its stationary reference, computed exactly as for the main labels.

\paragraph{Results.} From the 1970s to 2010--2016 the observed change exceeds the stationary one at every level but the coarsest: $-52\%$ against $-74\%$ for the crystal system with the number of orbits, $-51\%$ against $-66\%$ for the space group with the number of orbits, $-42\%$ against $-56\%$ with the set of letters, $-27\%$ against $-53\%$ for the framework by site symmetry, $-15\%$ against $-49\%$ for the framework, $+10\%$ against $-44\%$ for the stoichiometry with the space group, $+9\%$ against $-40\%$ and $+11\%$ against $-38\%$ for the two prototype labels, and $+23\%$ against $-23\%$ for the prototype refined by coordination. Only the space group alone, whose classes had nearly all been found by 1970 (novelty rate 0.002 in the 1970s), changes as much as its reference ($-93\%$ against $-88\%$), both being close to zero. A coarse label saturates: its rate falls in any record that keeps growing, and it falls steeply even while finer distinctions keep appearing.

\paragraph{The learned embedding.} Nguyen et al.\cite{Nguyen2026} replay 167,392 ICSD entries in a learned structural embedding and report that the share of entries opening a new structural community fell from 33.8\% in the 1930s to 1.9\% in the 2010s (40.2\% and 2.6\% in the preprint), a decline that persists under four alternative structural representations, and, from the 1970s, exceeded the share obtained when the publication years are permuted at random, the comparison that the stationary reference makes exactly for labels (Supplementary Note~\ref{note:null}). Their classes are communities of a similarity graph, whose number is not given, and their unit is the ICSD entry, which includes repeated determinations: the materials of our record first reported in the 1930s carry 4.95 ICSD entries each, and those of the 2010s 1.18. At a resolution of a few thousand classes our labels show a fall of the same order: with the space group and the number of orbits the novelty rate per material falls from 0.253 in the 1930s to 0.034 in 2010--2016 ($-87\%$), and with the set of Wyckoff letters from 0.290 to 0.038, whereas the prototype rate falls from 0.399 to 0.370 ($-7\%$). The two observations are compatible: a classification into a few thousand classes saturates, while the number of distinct arrangements keeps growing with complexity. Even these coarse labels decline less than their stationary references.

\paragraph{Canonical labels.} A structure can be described in several equivalent settings, which may carry different Wyckoff letters and so different labels. The canonical label replaces every label by the alphabetically smallest of its images under the coset representatives of the normaliser of its space group, including the axis permutations of specialised metrics (the equivalent Wyckoff sets tabulated by pyxtal\cite{Fredericks2021}), with the element letters permuted among elements of equal count for each image (Methods). It merges 7\% of the prototypes (15,502 remain) and 13\% of the frameworks (8,067). The trends from the 1970s to 2010--2016 become $+9\%$ for prototypes (0.313 to 0.340) and $-23\%$ for frameworks (0.173 to 0.133), against $-40\%$ and $-51\%$ for the stationary reference; the drift between cells reproduces 60\% and 35\% of the difference in trend; the odds at fixed class for compounds of three or more elements are 0.30 (0.26--0.35) and 0.29 (0.25--0.34); and the use law gives factors of 0.36 and 0.39 per tenfold increase of the count (0.20 and 0.25 in random order within cells). In the COD the canonical labels merge 5\% of the prototypes and 9\% of the frameworks (10,393 and 6,141 remain), and the trends are $0\%$ and $-24\%$, against $-36\%$ and $-47\%$, with odds of 0.28 (0.23--0.34) and 0.26 (0.21--0.32) (Supplementary Tables~\ref{tab:geom} and \ref{tab:robust}). Canonical labels lower the framework rate, since more structures share each canonical framework, and leave the conclusions unchanged.

\paragraph{Labels refined by coordination.} Isopointal structures differ in their arrangement when the free coordinates place atoms in different coordinations, and the letter labels merge them. To bound this merging, every orbit was also given the coordination number of its atoms, counted regardless of species as the neighbours within $(1+\delta)$ times the distance to the nearest neighbour, and the framework and prototype labels were refined by these numbers (Methods). With $\delta=0.1$ the record has 27,038 prototypes and 25,765 frameworks, and with $\delta=0.25$ 28,051 and 27,042. The refinement splits most frameworks, partly because the coordination numbers of complex structures respond to small distortions, so that it also splits arrangements that a crystallographer would call one: it errs in the direction opposite to the letter labels. With $\delta=0.1$ the novelty rate for prototypes rises from 0.518 in the 1970s to 0.635 in 2010--2016 ($+23\%$), against $-23\%$ for the stationary reference, and that for frameworks by $+21\%$, against $-26\%$; the reference within cells reproduces 66\% and 65\% of the difference in trend (Supplementary Table~\ref{tab:geom}). At fixed class the odds of novelty in 2010--2016 relative to the 1960s for compounds of three or more elements are 0.56 (0.48--0.66) for prototypes and 0.57 (0.49--0.67) for frameworks (with $\delta=0.25$, 0.60 and 0.62), against 0.34 and 0.35 with the letter labels. The use law holds at this resolution: for compounds of three or more elements the coefficient of $\ln(1+E)$ is $-0.27$ for prototypes and for frameworks (a factor of 0.54 per tenfold increase of the count), against $-0.65$ under random order within cells, and with the count in the model the odds for 2010--2016 relative to the 1960s rise above one (1.81 and 1.89). The decline at fixed class is thus weaker at this resolution than with the letter labels but present, and it still follows use.

\clearpage
\begin{figure}[p]
\centering
\includegraphics[width=\textwidth]{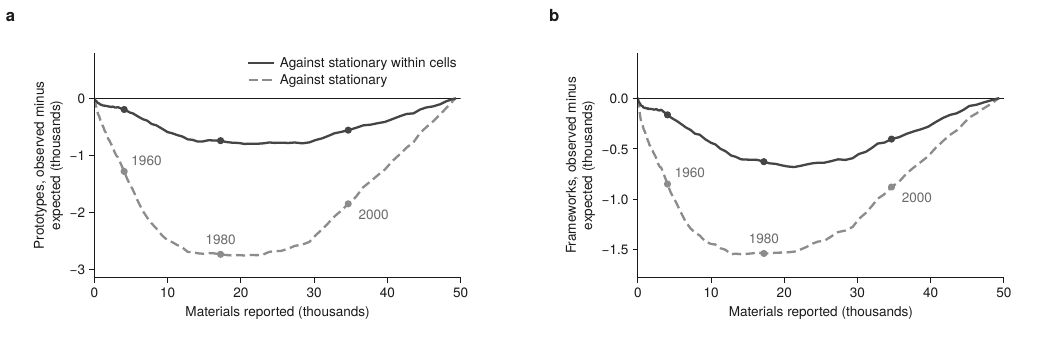}
\caption{\textbf{Accumulation of labels.} \textbf{a}, Distinct prototypes in the MP record minus their expected number, against the number of materials reported, for the expectation of the same record in random order (stationary; dashed grey) and in random order within the cells of the grid of orbit count and element count, each cell keeping its dates (dark grey). Both expectations are conditional on the labels and abundances of the complete record and end at its total, so both curves end at zero; where a curve rises, the observed novelty rate exceeds the expected one, as it has against the stationary expectation since the late 1980s and against the expectation within cells since the mid-1990s. Points mark the counts at the end of 1960, 1980 and 2000. \textbf{b}, The same for frameworks.}
\label{fig:accum}
\end{figure}

\begin{figure}[p]
\centering
\includegraphics[width=\textwidth]{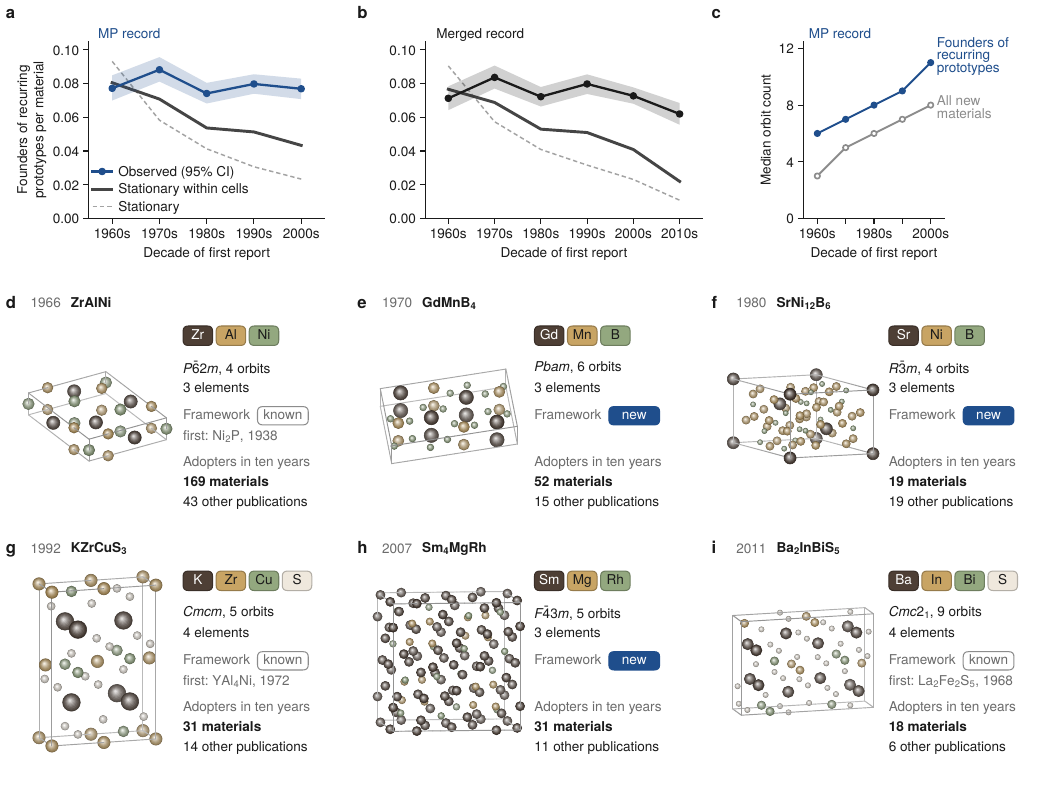}
\caption{\textbf{Reusable templates are founded at a steady rate and have grown more complex.} \textbf{a}, Founders of recurring prototypes per material, that is, the share of a decade's new materials that found a prototype which a second material adopts within ten years, in the MP record (band, 95\% confidence interval from a bootstrap over publications), with the expectations for the record in random order (stationary) and in random order within the cells of the grid of orbit count and element count (Fig.~\ref{fig2}c), each cell keeping its own dates. The outcome is complete for founders up to 2006, so the last decade is 2000--2006. \textbf{b}, The same for the merged record to 2024, complete for founders up to 2014 (last decade 2010--2014). \textbf{c}, Median number of occupied orbits of all new materials and of the founders of recurring prototypes, MP record. \textbf{d--i}, For each decade, the founder whose prototype was adopted within ten years by materials from the most other publications in the merged record; those of the 1960s to the 1990s also lead in the MP record, and the next three of each decade are listed in Supplementary Table~\ref{tab:templates}. Each card gives the year of first report and the formula as in the database, the conventional cell of the Materials Project structure (spheres shaded by element in the order of the chips), the space group, the numbers of occupied orbits and of elements, whether the framework was new or known (with its first material and year), and the numbers of materials adopting the prototype within ten years and of publications reporting them other than the founder's. A founder is the first material of its prototype in the record, which need not be the compound after which the structure type is named in the literature.}
\label{fig:templates}
\end{figure}

\begin{figure}[p]
\centering
\includegraphics[width=\textwidth]{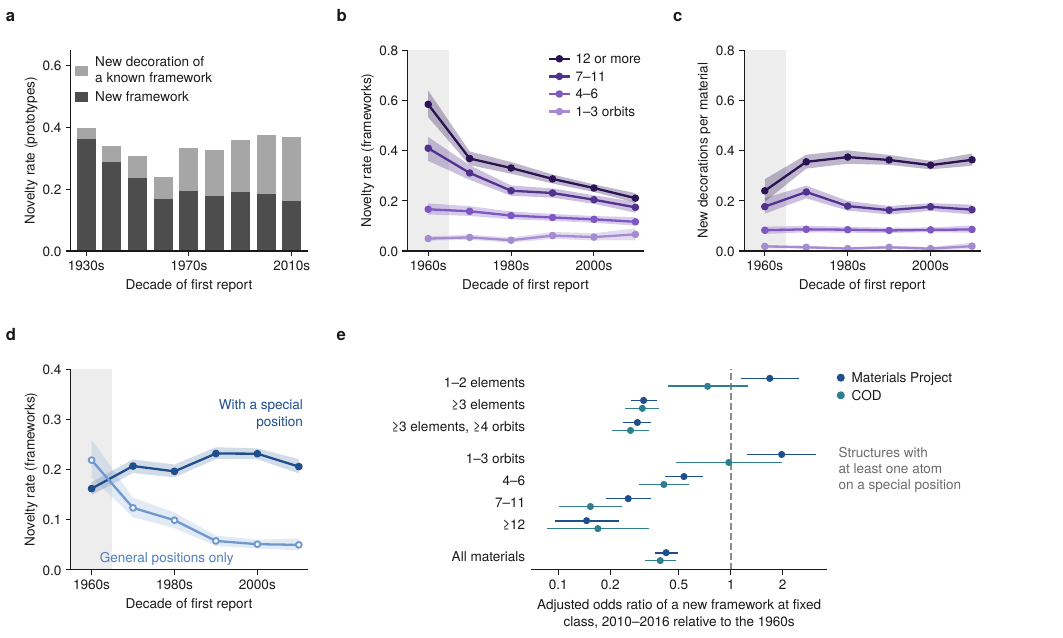}
\caption{\textbf{The decline at fixed class is a decline of new frameworks.} \textbf{a}, Novelty rate for prototypes in the record as a whole, split into materials that found a new framework (dark grey) and materials that decorate a known framework in a new way (light grey). \textbf{b}, Novelty rate for frameworks (new frameworks per material) within four classes of orbit count. \textbf{c}, New decorations of known frameworks per material within the same classes. \textbf{d}, Framework novelty rate for structures with at least one atom on a special position and for structures with all atoms on general positions. Bands in \textbf{b}--\textbf{d}, 95\% confidence intervals from a bootstrap over publications; shading, the base decade. \textbf{e}, Odds that a structure with at least one atom on a special position founds a new framework in 2010--2016 relative to the 1960s, within subsets of the MP (navy) and COD (teal) records (bars, 95\% confidence intervals with standard errors clustered by publication); the whole panel concerns such structures. For elements and binaries and for one to three orbits the two records differ (MP 1.68 and 1.97, COD 0.73 and 0.97). The base decade is the 1960s, as in Fig.~\ref{fig2}.}
\label{fig:frame}
\end{figure}

\begin{figure}[p]
\centering
\includegraphics[width=\textwidth]{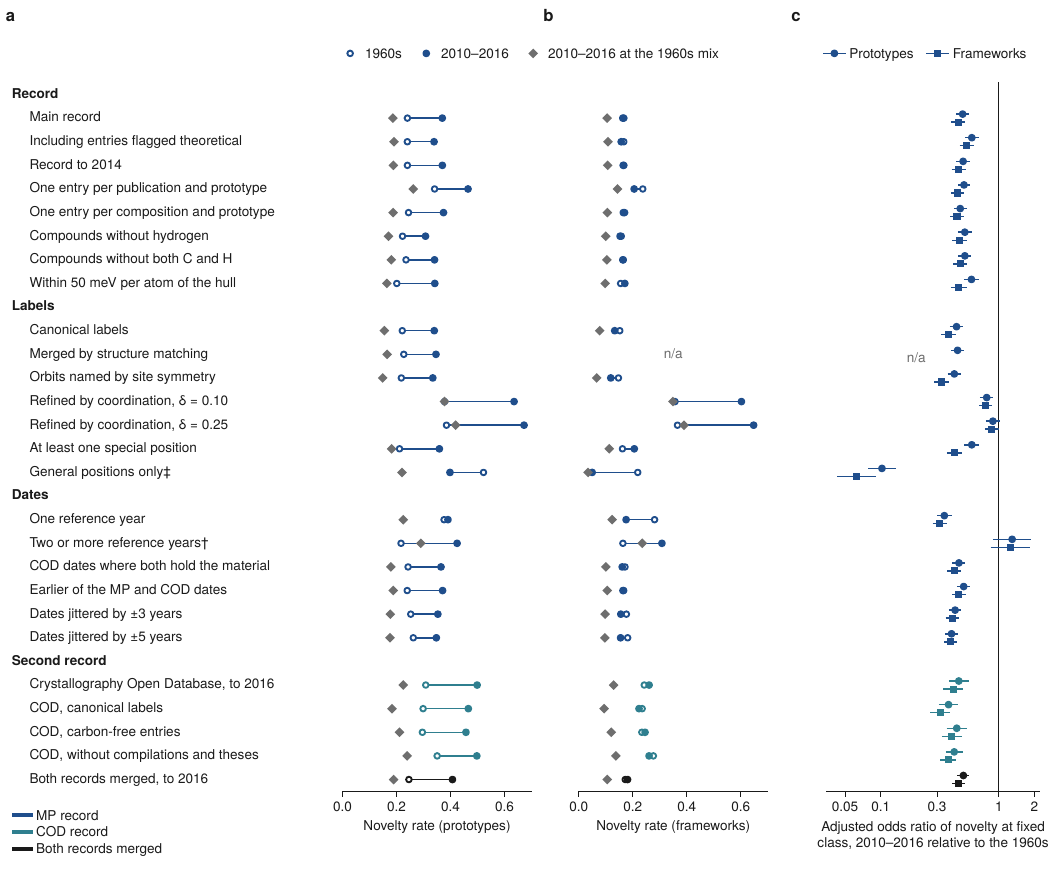}
\caption{\textbf{The main quantities across variants of the record, of the labels and of the dates.} \textbf{a}, Novelty rate for prototypes in the 1960s (open circles) and in 2010--2016 (filled), and the rate of 2010--2016 with the mix of the four orbit classes of the 1960s (diamonds), in the MP record (navy), the COD record (teal) and the two records merged (black). \textbf{b}, The same for frameworks; structure matching gives no framework label (n/a). \textbf{c}, Adjusted odds of novelty in 2010--2016 relative to the 1960s at fixed orbit count and element-count class, for all materials pooled, which averages subsets that moved in opposite directions (the odds for compounds of three or more elements are in the main text and Supplementary Tables~\ref{tab:geom} and \ref{tab:disorder}), for prototypes (circles) and frameworks (squares); bars, 95\% confidence intervals with standard errors clustered by publication (for the jittered dates, the mean bounds over 20 realisations). $\dagger$, a subgroup selected by later study, its novelty judged here against its own earlier materials; judged against the whole record its pooled odds are 0.80 (0.53--1.21), and 0.48 and 0.53 for compounds of three or more elements (Supplementary Note~\ref{note:dating}). $\ddagger$, structures whose framework is fixed by the space group and the number of orbits, in which the decline of framework novelty is concentrated (Supplementary Note~\ref{note:labels}; Supplementary Fig.~\ref{fig:frame}d). Values are in Supplementary Table~\ref{tab:robust}; the variants are described in Supplementary Notes~\ref{note:labels}, \ref{note:dating}, \ref{note:cod} and \ref{note:resolution}.}
\label{fig:robust}
\end{figure}

\begin{figure}[p]
\centering
\includegraphics[width=\textwidth]{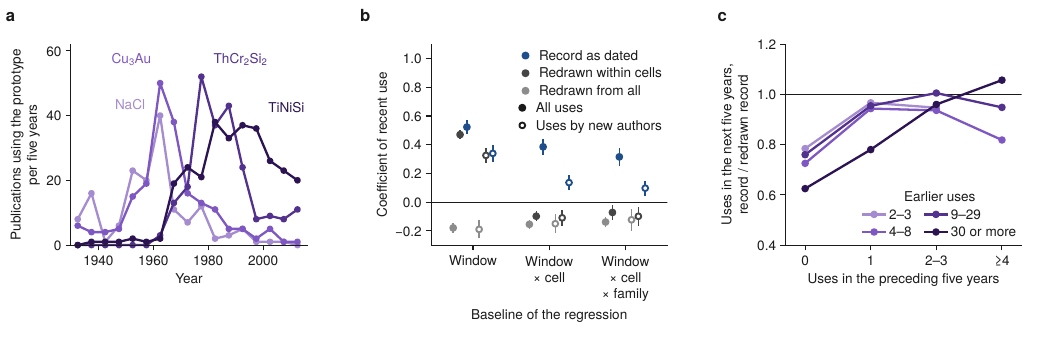}
\caption{\textbf{Reuse of known prototypes.} \textbf{a}, Publications per five years that report a material in each of four frequently used prototypes, named by a representative compound and shaded by the era of their peak use. \textbf{b}, Coefficient of recent use in the regression of Supplementary Note~\ref{note:reuse} for three baselines, in the record as dated (navy), in records with the years of reuse redrawn from all materials (light grey) and redrawn within the cell of the grid, and within cell and chemical family for the third baseline (dark grey). Filled symbols, all uses; open symbols, publications by authors who had not used the prototype before. Bars, 95\% confidence intervals for the record and two standard deviations over 20 redrawn records. \textbf{c}, Mean number of uses in the next five years divided by its mean in the records redrawn within cell and family, by number of uses in the preceding five years and number of earlier uses.}
\label{fig:reuse}
\end{figure}

\begin{figure}[p]
\centering
\includegraphics[width=\textwidth]{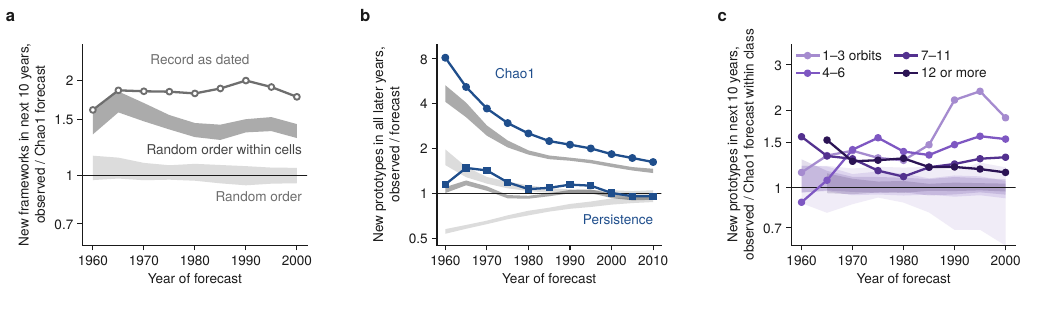}
\caption{\textbf{Forecasts for frameworks, for the long horizon and within classes.} \textbf{a}, As Fig.~\ref{fig4}b for frameworks: new frameworks among the materials of the ten years after each forecast year relative to the Chao1 forecast, for the record as dated (line), in random order (light band) and in random order within the cells of the grid (dark band). \textbf{b}, New prototypes among all materials after the forecast year, to 2016, relative to the forecasts of Chao1 (circles) and of persistence (squares), for the record as dated and, with bands as in \textbf{a}, for the two reordered records; the values for frameworks are in Supplementary Table~\ref{tab:backtest}. \textbf{c}, New prototypes among the materials of each class of orbit count in the ten years after each forecast year, relative to the Chao1 forecast made within the class; bands, the 95\% range of 25 random orders within each class, in the colour of the class. Values are in Supplementary Tables~\ref{tab:backtest}--\ref{tab:byclass}.}
\label{fig:backtest}
\end{figure}

\begin{figure}[p]
\centering
\includegraphics[width=\textwidth]{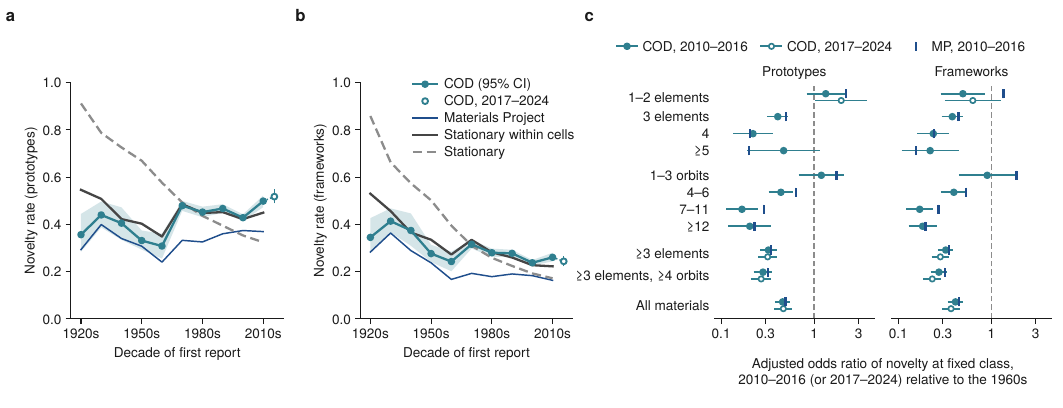}
\caption{\textbf{Novelty in the second record.} \textbf{a}, Novelty rate for prototypes by decade in the COD record to 2016 (teal; band, 95\% confidence interval) with its stationary reference (dashed grey) and its reference within cells (dark grey), and the MP record (navy); the open point is the materials of 2017--2024. \textbf{b}, The same for frameworks. \textbf{c}, Adjusted odds of novelty relative to the 1960s within subsets of the COD record, for 2010--2016 in a fit to the record to 2016 (filled circles) and for 2017--2024 in a fit to the record to 2024 (open circles), with the MP record for 2010--2016 (navy ticks); bars, 95\% confidence intervals with standard errors clustered by publication. The tests on later materials are in Fig.~\ref{fig4}e, and the drift, back-tests and record of the COD in Supplementary Fig.~\ref{fig:cod}.}
\label{fig:codrec}
\end{figure}

\begin{figure}[p]
\centering
\includegraphics[width=\textwidth]{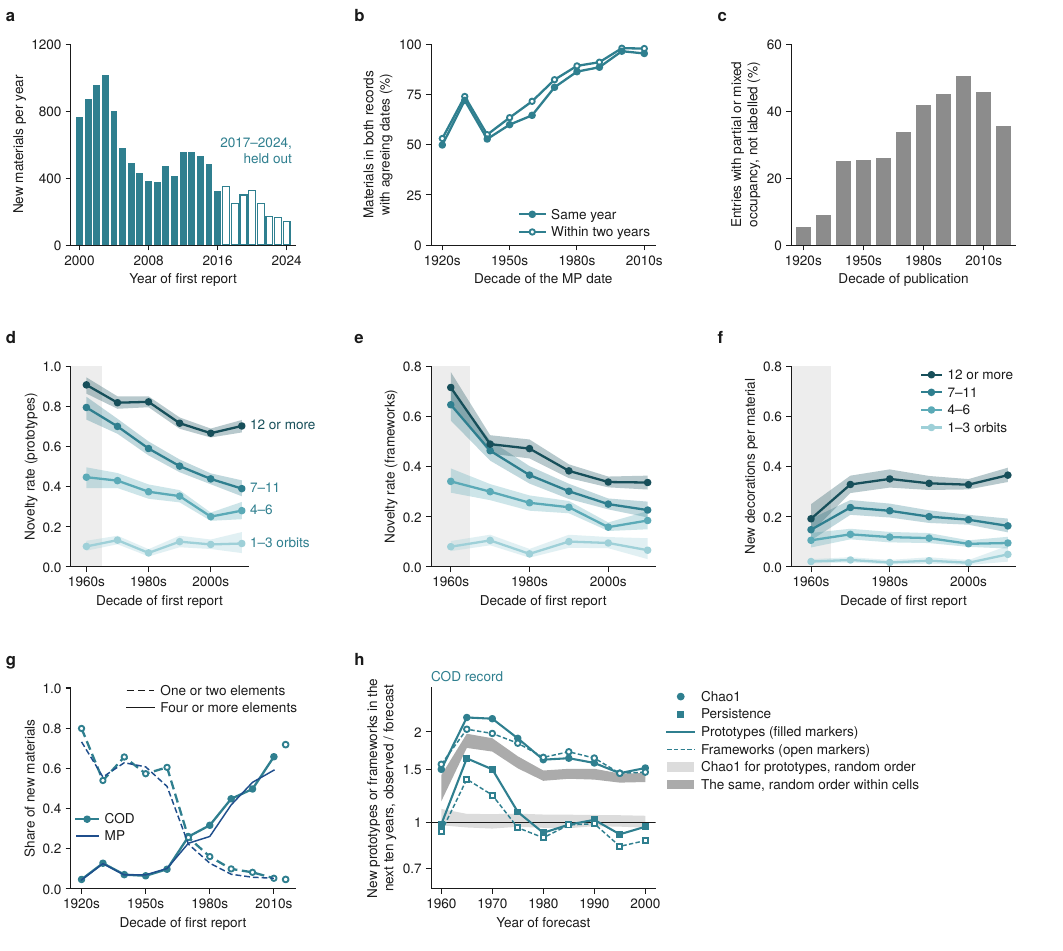}
\caption{\textbf{The Crystallography Open Database record.} \textbf{a}, New materials per year from 2000; open bars, the materials of 2017--2024 held out for the forecasts. \textbf{b}, Share of the materials in both records whose first-report years agree (same year; within two years), by decade of the MP date. \textbf{c}, Share of COD entries with partial or mixed occupancy, which the ordered record leaves out (they are labelled through their average structures in Supplementary Note~\ref{note:disorder}), by decade of publication. \textbf{d}, Novelty rate for prototypes within four classes of orbit count in the COD record to 2016, as Fig.~\ref{fig2}d for the MP record (bands, 95\% confidence intervals from a bootstrap over publications; shading, the base decade). \textbf{e}, Novelty rate for frameworks within the same classes, as Supplementary Fig.~\ref{fig:frame}b. \textbf{f}, New decorations of known frameworks per material within the same classes, as Supplementary Fig.~\ref{fig:frame}c. \textbf{g}, Share of new materials with one or two elements (dashed) and with four or more (solid), in the COD record (teal; open points, 2017--2024) and in the MP record (navy). \textbf{h}, Back-tests on the COD record: new prototypes (filled markers, solid lines) and new frameworks (open markers, dashed lines) among the materials of the ten years after each forecast year relative to the forecasts of Chao1 (circles) and of persistence (squares); bands, the Chao1 ratio for prototypes in random order (light) and in random order within cells (dark). The tests on the materials of 2017--2024 and 2025--2026 are in Fig.~\ref{fig4}e.}
\label{fig:cod}
\end{figure}

\clearpage
\begin{table}[p]\centering\small
\caption{Novelty rate by decade at three resolutions. Observed: share of the materials first reported in the decade whose label is new, with the 95\% interval from a bootstrap over publications. Stationary: exact expectation for the same record in random order. Within cells: exact expectation for random order within the 31 occupied cells of the grid of orbit count and element count, each cell keeping its dates. The 34 materials dated before 1920 are counted with the 1920s.}\label{tab:rates}
\begin{tabular}{lrrlrr}\toprule
Decade & Materials & New & Observed (95\% CI) & Stationary & Within cells\\\midrule
\multicolumn{6}{l}{\emph{Prototypes}}\\
1920s & 477 & 140 & 0.294 (0.243--0.352) & 0.862 & 0.458\\
1930s & 751 & 300 & 0.399 (0.355--0.441) & 0.717 & 0.457\\
1940s & 567 & 193 & 0.340 (0.299--0.386) & 0.643 & 0.363\\
1950s & 1{,}930 & 594 & 0.308 (0.283--0.334) & 0.569 & 0.330\\
1960s & 5{,}508 & 1324 & 0.240 (0.225--0.255) & 0.463 & 0.304\\
1970s & 7{,}099 & 2361 & 0.333 (0.317--0.349) & 0.377 & 0.362\\
1980s & 8{,}272 & 2695 & 0.326 (0.309--0.341) & 0.321 & 0.331\\
1990s & 9{,}078 & 3271 & 0.360 (0.347--0.373) & 0.282 & 0.339\\
2000s & 9{,}886 & 3698 & 0.374 (0.362--0.385) & 0.252 & 0.341\\
2010--16 & 5{,}656 & 2090 & 0.370 (0.354--0.386) & 0.234 & 0.324\\
\addlinespace
\multicolumn{6}{l}{\emph{Frameworks}}\\
1920s & 477 & 135 & 0.283 (0.238--0.341) & 0.779 & 0.440\\
1930s & 751 & 273 & 0.364 (0.324--0.409) & 0.566 & 0.398\\
1940s & 567 & 164 & 0.289 (0.251--0.329) & 0.473 & 0.298\\
1950s & 1{,}930 & 458 & 0.237 (0.215--0.261) & 0.389 & 0.258\\
1960s & 5{,}508 & 921 & 0.167 (0.155--0.180) & 0.282 & 0.215\\
1970s & 7{,}099 & 1368 & 0.193 (0.181--0.206) & 0.208 & 0.221\\
1980s & 8{,}272 & 1479 & 0.179 (0.168--0.190) & 0.166 & 0.182\\
1990s & 9{,}078 & 1727 & 0.190 (0.181--0.199) & 0.138 & 0.168\\
2000s & 9{,}886 & 1809 & 0.183 (0.175--0.192) & 0.119 & 0.154\\
2010--16 & 5{,}656 & 923 & 0.163 (0.153--0.174) & 0.107 & 0.137\\
\addlinespace
\multicolumn{6}{l}{\emph{Stoichiometry and space group}}\\
1920s & 477 & 110 & 0.231 (0.188--0.278) & 0.810 & 0.392\\
1930s & 751 & 264 & 0.352 (0.307--0.394) & 0.623 & 0.374\\
1940s & 567 & 148 & 0.261 (0.226--0.299) & 0.537 & 0.272\\
1950s & 1{,}930 & 418 & 0.217 (0.196--0.242) & 0.454 & 0.237\\
1960s & 5{,}508 & 900 & 0.163 (0.151--0.176) & 0.344 & 0.205\\
1970s & 7{,}099 & 1660 & 0.234 (0.221--0.248) & 0.264 & 0.254\\
1980s & 8{,}272 & 1876 & 0.227 (0.215--0.240) & 0.216 & 0.225\\
1990s & 9{,}078 & 2285 & 0.252 (0.242--0.263) & 0.184 & 0.236\\
2000s & 9{,}886 & 2547 & 0.258 (0.248--0.268) & 0.161 & 0.240\\
2010--16 & 5{,}656 & 1458 & 0.258 (0.243--0.273) & 0.146 & 0.226\\
\bottomrule\end{tabular}
\end{table}

\begin{table}[p]\centering\scriptsize
\caption{A ladder of labels from coarse to fine on the same dated record (Supplementary Note~\ref{note:resolution}). $S$, distinct labels in the record; novelty rates of the 1930s, the 1960s, the 1970s and 2010--2016 and their changes from the 1930s and from the 1970s to 2010--2016; stationary, the exact expectation for the same record in uniformly random order and its change from the 1970s. Framework and prototype with orbits named by site symmetry: each orbit described by its multiplicity and the type of its site-symmetry group in place of its Wyckoff letter. Prototype refined by coordination: every orbit refined by its coordination number ($\delta=0.1$; Supplementary Table~\ref{tab:geom}).}\label{tab:ladder}
\resizebox{\textwidth}{!}{\begin{tabular}{lrrrrrrrrrr}\toprule
Label & $S$ & 1930s & 1960s & 1970s & 2010--16 & \shortstack{Change from\\the 1930s} & \shortstack{Change from\\the 1970s} & \shortstack{Stationary,\\1970s} & \shortstack{Stationary,\\2010--16} & \shortstack{Stationary\\change}\\\midrule
Space group & 213 & 0.092 & 0.005 & 0.002 & 0.0002 & $-$100\% & $-$93\% & 0.001 & 0.0002 & $-$88\%\\
Crystal system and number of orbits & 414 & 0.043 & 0.014 & 0.008 & 0.0041 & $-$90\% & $-$52\% & 0.006 & 0.0015 & $-$74\%\\
Space group and number of orbits & 2{,}947 & 0.253 & 0.075 & 0.068 & 0.0338 & $-$87\% & $-$51\% & 0.059 & 0.0200 & $-$66\%\\
Space group and set of Wyckoff letters & 3{,}240 & 0.290 & 0.071 & 0.066 & 0.0382 & $-$87\% & $-$42\% & 0.068 & 0.0297 & $-$56\%\\
Framework, orbits named by site symmetry & 7{,}494 & 0.342 & 0.147 & 0.162 & 0.1186 & $-$65\% & $-$27\% & 0.167 & 0.0788 & $-$53\%\\
Framework & 9{,}257 & 0.364 & 0.167 & 0.193 & 0.1632 & $-$55\% & $-$15\% & 0.208 & 0.1071 & $-$49\%\\
Stoichiometry and space group & 11{,}666 & 0.352 & 0.163 & 0.234 & 0.2578 & $-$27\% & $+$10\% & 0.264 & 0.1464 & $-$44\%\\
Prototype, orbits named by site symmetry & 15{,}223 & 0.379 & 0.218 & 0.306 & 0.3343 & $-$12\% & $+$9\% & 0.345 & 0.2071 & $-$40\%\\
Prototype & 16{,}666 & 0.399 & 0.240 & 0.333 & 0.3695 & $-$7\% & $+$11\% & 0.377 & 0.2336 & $-$38\%\\
Prototype refined by coordination & 27{,}038 & 0.509 & 0.378 & 0.518 & 0.6354 & $+$25\% & $+$23\% & 0.590 & 0.4527 & $-$23\%\\
\bottomrule\end{tabular}}
\end{table}

\begin{table}[p]\centering\footnotesize
\caption{Structural novelty and chemical novelty. A material has a new set of elements when no earlier material of the record contains exactly the same elements; the record holds 23{,}902 sets. Novelty rates for prototypes and frameworks are given separately for materials with a new and with a known set of elements (95\% intervals from a bootstrap over publications). In a logistic regression on the 45{,}499 materials of 1960--2016 with indicators of the cell of the grid and of the decade (standard errors clustered by publication), the odds that a material with a new set of elements founds a new prototype, relative to one whose set is known, are 0.83 (0.78--0.87), and a new framework 0.86 (0.81--0.92); for compounds of three or more elements 0.81 (0.77--0.86) and 0.86 (0.81--0.92). Over 1960--2016, 47\% of the materials have a new set of elements, and their novelty rates are 0.328 for prototypes and 0.171 for frameworks, against 0.350 and 0.190.}\label{tab:chemsys}
\resizebox{\textwidth}{!}{\begin{tabular}{lrlllll}\toprule
Decade & Materials & Share with a new set & Prototypes, new set & Prototypes, known set & Frameworks, new set & Frameworks, known set\\\midrule
1920s & 477 & 0.83 (0.79--0.86) & 0.28 (0.22--0.34) & 0.38 (0.28--0.48) & 0.26 (0.21--0.32) & 0.38 (0.27--0.49)\\
1930s & 751 & 0.70 (0.67--0.74) & 0.34 (0.30--0.39) & 0.53 (0.46--0.60) & 0.31 (0.26--0.35) & 0.50 (0.43--0.57)\\
1940s & 567 & 0.61 (0.57--0.65) & 0.29 (0.24--0.35) & 0.41 (0.35--0.48) & 0.25 (0.21--0.30) & 0.34 (0.28--0.41)\\
1950s & 1{,}930 & 0.54 (0.50--0.58) & 0.25 (0.22--0.29) & 0.37 (0.34--0.41) & 0.19 (0.16--0.22) & 0.30 (0.26--0.33)\\
1960s & 5{,}508 & 0.48 (0.45--0.50) & 0.23 (0.21--0.25) & 0.25 (0.23--0.27) & 0.15 (0.14--0.17) & 0.18 (0.17--0.20)\\
1970s & 7{,}099 & 0.50 (0.48--0.52) & 0.30 (0.27--0.32) & 0.37 (0.35--0.39) & 0.17 (0.16--0.19) & 0.21 (0.20--0.23)\\
1980s & 8{,}272 & 0.45 (0.43--0.46) & 0.34 (0.32--0.36) & 0.31 (0.30--0.33) & 0.18 (0.16--0.20) & 0.18 (0.16--0.19)\\
1990s & 9{,}078 & 0.48 (0.47--0.50) & 0.35 (0.34--0.37) & 0.37 (0.35--0.38) & 0.18 (0.17--0.19) & 0.20 (0.19--0.21)\\
2000s & 9{,}886 & 0.47 (0.45--0.48) & 0.36 (0.34--0.37) & 0.39 (0.37--0.40) & 0.17 (0.16--0.18) & 0.19 (0.18--0.21)\\
2010--16 & 5{,}656 & 0.48 (0.46--0.50) & 0.35 (0.33--0.37) & 0.39 (0.37--0.41) & 0.16 (0.14--0.17) & 0.17 (0.15--0.18)\\
\bottomrule\end{tabular}}
\end{table}

\begin{table}[p]\centering\footnotesize
\caption{Expected novelty rate when the record is in random order within classes, for different definitions of the classes. Level share: the share of the excess of the observed rate over the stationary reference in 2010--2016 that each reproduces; trend share: the share of the difference between the observed and the stationary change from the 1970s to 2010--2016 (Methods). Values are means over 200 random orders except for the stationary reference and the last row of each block, which are the exact expectations used in the main text; exact and simulated rates agree within 0.002 in every decade from the 1960s.}\label{tab:null}
\begin{tabular}{lrrrrrrr}\toprule
Classes within which the order is random & 1970s & 1980s & 1990s & 2000s & 2010--16 & \shortstack{Level\\share (\%)} & \shortstack{Trend\\share (\%)}\\\midrule
\multicolumn{8}{l}{\emph{Prototypes}}\\
observed rate & 0.333 & 0.326 & 0.360 & 0.374 & 0.370 & & \\
stationary reference (exact) & 0.377 & 0.321 & 0.282 & 0.252 & 0.234 & & \\
orbit count, 4 classes & 0.367 & 0.336 & 0.339 & 0.331 & 0.314 & 59 & 48\\
orbit count, 10 classes & 0.365 & 0.339 & 0.338 & 0.335 & 0.319 & 63 & 52\\
element count, 4 classes & 0.359 & 0.317 & 0.321 & 0.313 & 0.300 & 49 & 44\\
chemical family, 6 classes & 0.369 & 0.304 & 0.308 & 0.292 & 0.268 & 26 & 22\\
orbit count (4) $\times$ element count & 0.364 & 0.329 & 0.339 & 0.337 & 0.321 & 64 & 53\\
orbit count (10) $\times$ element count & 0.363 & 0.330 & 0.340 & 0.341 & 0.322 & 65 & 55\\
orbit count (10) $\times$ element count $\times$ family & 0.354 & 0.327 & 0.344 & 0.343 & 0.325 & 67 & 61\\
orbit count (10) $\times$ element count, exact & 0.362 & 0.331 & 0.339 & 0.341 & 0.324 & 66 & 56\\
\addlinespace
\multicolumn{8}{l}{\emph{Frameworks}}\\
observed rate & 0.193 & 0.179 & 0.190 & 0.183 & 0.163 & & \\
stationary reference (exact) & 0.208 & 0.166 & 0.138 & 0.119 & 0.107 & & \\
orbit count, 4 classes & 0.222 & 0.183 & 0.167 & 0.150 & 0.135 & 51 & 29\\
orbit count, 10 classes & 0.221 & 0.184 & 0.167 & 0.152 & 0.137 & 54 & 32\\
element count, 4 classes & 0.212 & 0.171 & 0.157 & 0.141 & 0.129 & 39 & 29\\
chemical family, 6 classes & 0.208 & 0.161 & 0.152 & 0.136 & 0.120 & 24 & 19\\
orbit count (4) $\times$ element count & 0.222 & 0.181 & 0.168 & 0.151 & 0.136 & 51 & 29\\
orbit count (10) $\times$ element count & 0.222 & 0.182 & 0.168 & 0.153 & 0.137 & 53 & 31\\
orbit count (10) $\times$ element count $\times$ family & 0.214 & 0.181 & 0.171 & 0.154 & 0.138 & 55 & 39\\
orbit count (10) $\times$ element count, exact & 0.221 & 0.182 & 0.168 & 0.154 & 0.137 & 54 & 32\\
\bottomrule\end{tabular}
\end{table}

\begin{table}[p]\centering\footnotesize
\caption{Novelty rate within classes of complexity, with 95\% intervals from a bootstrap over publications, and the composition of the record.}\label{tab:class}
\resizebox{\textwidth}{!}{\begin{tabular}{lllllll}\toprule
Class & 1960s & 1970s & 1980s & 1990s & 2000s & 2010--16\\\midrule
\multicolumn{7}{l}{\emph{Prototypes, by number of occupied orbits}}\\
1--3 & 0.07 (0.06--0.08) & 0.07 (0.06--0.08) & 0.05 (0.04--0.07) & 0.08 (0.06--0.09) & 0.06 (0.05--0.08) & 0.09 (0.06--0.11)\\
4--6 & 0.25 (0.22--0.28) & 0.24 (0.22--0.27) & 0.23 (0.21--0.24) & 0.22 (0.20--0.23) & 0.21 (0.19--0.23) & 0.20 (0.18--0.23)\\
7--11 & 0.59 (0.53--0.64) & 0.55 (0.52--0.58) & 0.42 (0.39--0.45) & 0.39 (0.37--0.42) & 0.38 (0.36--0.40) & 0.34 (0.31--0.37)\\
$\geq$12 & 0.82 (0.79--0.86) & 0.72 (0.69--0.75) & 0.70 (0.68--0.73) & 0.65 (0.63--0.67) & 0.59 (0.57--0.61) & 0.57 (0.55--0.60)\\
\multicolumn{7}{l}{\emph{Prototypes, by number of elements}}\\
1--2 & 0.16 (0.14--0.17) & 0.24 (0.21--0.27) & 0.28 (0.25--0.32) & 0.35 (0.31--0.39) & 0.38 (0.34--0.43) & 0.38 (0.32--0.43)\\
3 & 0.24 (0.22--0.27) & 0.26 (0.24--0.28) & 0.21 (0.19--0.22) & 0.24 (0.22--0.26) & 0.27 (0.25--0.28) & 0.25 (0.23--0.27)\\
4 & 0.61 (0.53--0.68) & 0.53 (0.47--0.60) & 0.57 (0.55--0.60) & 0.42 (0.40--0.44) & 0.35 (0.33--0.37) & 0.35 (0.32--0.37)\\
$\geq$5 & 0.86 (0.78--0.94) & 0.81 (0.77--0.86) & 0.78 (0.74--0.81) & 0.74 (0.71--0.77) & 0.67 (0.65--0.70) & 0.63 (0.59--0.67)\\
\addlinespace
\multicolumn{7}{l}{\emph{Frameworks, by number of occupied orbits}}\\
1--3 & 0.05 (0.04--0.06) & 0.05 (0.04--0.07) & 0.04 (0.03--0.05) & 0.06 (0.05--0.08) & 0.06 (0.04--0.07) & 0.07 (0.04--0.09)\\
4--6 & 0.17 (0.15--0.19) & 0.16 (0.14--0.18) & 0.14 (0.13--0.16) & 0.13 (0.12--0.15) & 0.13 (0.11--0.14) & 0.12 (0.10--0.13)\\
7--11 & 0.41 (0.36--0.46) & 0.31 (0.28--0.34) & 0.24 (0.22--0.26) & 0.23 (0.21--0.25) & 0.20 (0.19--0.22) & 0.17 (0.15--0.19)\\
$\geq$12 & 0.58 (0.53--0.64) & 0.37 (0.34--0.40) & 0.33 (0.31--0.35) & 0.29 (0.27--0.31) & 0.25 (0.24--0.27) & 0.21 (0.19--0.23)\\
\multicolumn{7}{l}{\emph{Frameworks, by number of elements}}\\
1--2 & 0.12 (0.11--0.14) & 0.13 (0.11--0.15) & 0.17 (0.14--0.20) & 0.23 (0.20--0.26) & 0.24 (0.20--0.27) & 0.21 (0.16--0.27)\\
3 & 0.16 (0.14--0.18) & 0.17 (0.15--0.18) & 0.12 (0.11--0.14) & 0.15 (0.13--0.16) & 0.15 (0.14--0.16) & 0.12 (0.11--0.14)\\
4 & 0.37 (0.32--0.44) & 0.28 (0.24--0.32) & 0.28 (0.26--0.31) & 0.21 (0.19--0.22) & 0.16 (0.15--0.17) & 0.15 (0.13--0.16)\\
$\geq$5 & 0.67 (0.58--0.77) & 0.46 (0.40--0.51) & 0.38 (0.34--0.42) & 0.32 (0.29--0.35) & 0.29 (0.27--0.31) & 0.25 (0.22--0.28)\\
\addlinespace\multicolumn{7}{l}{\emph{Share of the decade's materials (\%), by number of occupied orbits}}\\
1--3 & 50.3 & 28.9 & 23.9 & 15.1 & 9.7 & 8.3\\
4--6 & 30.3 & 35.6 & 33.0 & 31.4 & 29.7 & 27.2\\
7--11 & 12.3 & 17.6 & 22.9 & 25.9 & 25.4 & 26.6\\
$\geq$12 & 7.1 & 17.9 & 20.3 & 27.6 & 35.2 & 37.9\\
\multicolumn{7}{l}{\emph{Share of the decade's materials (\%), by number of elements}}\\
1--2 & 51.0 & 22.2 & 12.8 & 7.2 & 5.8 & 5.2\\
3 & 38.9 & 55.1 & 61.2 & 51.0 & 41.2 & 35.7\\
4 & 8.4 & 17.7 & 19.0 & 30.3 & 36.1 & 39.2\\
$\geq$5 & 1.7 & 5.0 & 7.1 & 11.4 & 16.9 & 19.9\\
\bottomrule\end{tabular}}
\end{table}

\begin{table}[p]\centering\footnotesize
\caption{Odds that a material first reported in 2010--2016 has a new label, relative to one first reported in the 1960s, within subsets of the two records. Logistic regressions of novelty on indicators of decade (materials of 1960--2016) and $\ln n_{\mathrm{orb}}$, with indicators of the class of element count where the subset spans more than one class (the lowest class present is the reference); 95\% intervals from standard errors clustered by publication; $n$, materials of 1960--2016 in the subset. The first row is the pooled model of the main text. Odds for the intermediate decades are in the result files.}\label{tab:hetero}
\resizebox{\textwidth}{!}{\begin{tabular}{lrllrll}\toprule
 & \multicolumn{3}{c}{Materials Project} & \multicolumn{3}{c}{Crystallography Open Database}\\
Subset & $n$ & Prototypes & Frameworks & $n$ & Prototypes & Frameworks\\\midrule
All materials & 45{,}499 & 0.49 (0.44--0.56) & 0.45 (0.40--0.51) & 22{,}999 & 0.46 (0.38--0.56) & 0.41 (0.34--0.50)\\
\addlinespace
1--2 elements & 6{,}961 & 2.21 (1.63--3.00) & 1.35 (0.93--1.95) & 3{,}963 & 1.33 (0.83--2.13) & 0.49 (0.28--0.86)\\
3 elements & 21{,}844 & 0.49 (0.41--0.60) & 0.44 (0.36--0.55) & 9{,}619 & 0.41 (0.31--0.53) & 0.38 (0.29--0.50)\\
4 elements & 11{,}817 & 0.21 (0.16--0.27) & 0.24 (0.19--0.31) & 6{,}941 & 0.22 (0.13--0.36) & 0.24 (0.16--0.36)\\
$\geq$5 elements & 4{,}877 & 0.20 (0.09--0.42) & 0.16 (0.10--0.25) & 2{,}476 & 0.47 (0.19--1.16) & 0.22 (0.11--0.45)\\
\addlinespace
1--3 orbits & 9{,}588 & 1.73 (1.16--2.59) & 1.86 (1.19--2.92) & 4{,}815 & 1.19 (0.68--2.10) & 0.90 (0.45--1.83)\\
4--6 orbits & 14{,}246 & 0.63 (0.51--0.79) & 0.53 (0.42--0.69) & 6{,}178 & 0.44 (0.32--0.59) & 0.40 (0.29--0.54)\\
7--11 orbits & 10{,}199 & 0.29 (0.22--0.38) & 0.27 (0.21--0.35) & 5{,}180 & 0.17 (0.11--0.25) & 0.17 (0.12--0.24)\\
$\geq$12 orbits & 11{,}466 & 0.23 (0.16--0.32) & 0.20 (0.15--0.25) & 6{,}826 & 0.20 (0.12--0.34) & 0.18 (0.13--0.26)\\
\addlinespace
$\geq$3 elements & 38{,}538 & 0.34 (0.30--0.40) & 0.35 (0.31--0.41) & 19{,}036 & 0.32 (0.26--0.40) & 0.32 (0.27--0.39)\\
$\geq$4 orbits & 35{,}911 & 0.41 (0.36--0.47) & 0.35 (0.31--0.41) & 18{,}184 & 0.32 (0.26--0.38) & 0.27 (0.23--0.33)\\
$\geq$4 orbits and $\geq$3 elements & 32{,}674 & 0.32 (0.27--0.37) & 0.32 (0.27--0.37) & 16{,}615 & 0.28 (0.22--0.35) & 0.27 (0.22--0.33)\\
\bottomrule\end{tabular}}
\end{table}

\begin{table}[p]\centering\footnotesize
\caption{Materials with one or two elements against materials with three or more, by decade: share of the decade's materials with one or two elements, novelty rates of prototypes and of frameworks in the two groups (95\% intervals from a bootstrap over publications), and the number of new prototypes the two groups contributed.}\label{tab:fewel}
\resizebox{\textwidth}{!}{\begin{tabular}{lrllllrr}\toprule
Decade & \shortstack{1--2 elements\\(\%)} & \shortstack{Prototypes,\\1--2 elements} & \shortstack{Prototypes,\\$\geq$3 elements} & \shortstack{Frameworks,\\1--2 elements} & \shortstack{Frameworks,\\$\geq$3 elements} & \shortstack{New prototypes,\\1--2 elements} & \shortstack{New prototypes,\\$\geq$3 elements}\\\midrule
\multicolumn{8}{l}{\emph{Materials Project}}\\
1960s & 51.0 & 0.156 (0.140--0.174) & 0.328 (0.299--0.354) & 0.120 (0.106--0.137) & 0.216 (0.196--0.238) & 438 & 886\\
1970s & 22.2 & 0.239 (0.211--0.267) & 0.359 (0.339--0.379) & 0.130 (0.112--0.149) & 0.211 (0.196--0.225) & 377 & 1984\\
1980s & 12.8 & 0.282 (0.246--0.323) & 0.332 (0.315--0.349) & 0.172 (0.141--0.201) & 0.180 (0.169--0.192) & 298 & 2397\\
1990s & 7.2 & 0.349 (0.311--0.389) & 0.361 (0.348--0.375) & 0.230 (0.201--0.264) & 0.187 (0.177--0.196) & 229 & 3042\\
2000s & 5.8 & 0.385 (0.342--0.426) & 0.373 (0.361--0.386) & 0.236 (0.200--0.274) & 0.180 (0.171--0.188) & 219 & 3479\\
2010--16 & 5.2 & 0.376 (0.324--0.438) & 0.369 (0.352--0.385) & 0.214 (0.161--0.265) & 0.160 (0.150--0.171) & 111 & 1979\\
\addlinespace
\multicolumn{8}{l}{\emph{Crystallography Open Database}}\\
1960s & 60.5 & 0.206 (0.157--0.266) & 0.465 (0.420--0.516) & 0.174 (0.134--0.223) & 0.348 (0.309--0.388) & 305 & 451\\
1970s & 25.5 & 0.336 (0.299--0.375) & 0.528 (0.503--0.554) & 0.235 (0.204--0.269) & 0.343 (0.322--0.365) & 282 & 1294\\
1980s & 16.0 & 0.329 (0.278--0.382) & 0.476 (0.453--0.500) & 0.229 (0.188--0.274) & 0.290 (0.272--0.308) & 174 & 1319\\
1990s & 9.9 & 0.349 (0.286--0.415) & 0.480 (0.461--0.500) & 0.221 (0.170--0.268) & 0.284 (0.269--0.299) & 136 & 1706\\
2000s & 8.2 & 0.444 (0.395--0.493) & 0.427 (0.412--0.443) & 0.296 (0.250--0.344) & 0.232 (0.220--0.245) & 243 & 2617\\
2010--16 & 5.2 & 0.583 (0.503--0.661) & 0.494 (0.471--0.521) & 0.320 (0.250--0.396) & 0.257 (0.240--0.275) & 102 & 1564\\
\bottomrule\end{tabular}}
\end{table}

\begin{table}[p]\centering\footnotesize
\caption{Novelty rates of the 1960s and of 2010--2016 within classes of orbit count, separately for materials with one or two elements and with three or more (95\% intervals from a bootstrap over publications; $n$, materials).}\label{tab:fewelclass}
\resizebox{\textwidth}{!}{\begin{tabular}{lrrllll}\toprule
Orbits & $n$, 1960s & $n$, 2010--16 & Prototypes, 1960s & Prototypes, 2010--16 & Frameworks, 1960s & Frameworks, 2010--16\\\midrule
\multicolumn{7}{l}{\emph{Materials Project, 1--2 elements}}\\
1--3 & 1{,}868 & 124 & 0.064 (0.052--0.077) & 0.218 (0.148--0.302) & 0.048 (0.038--0.059) & 0.161 (0.092--0.234)\\
4--6 & 666 & 93 & 0.216 (0.182--0.255) & 0.344 (0.252--0.438) & 0.141 (0.113--0.169) & 0.172 (0.099--0.250)\\
7--11 & 166 & 43 & 0.560 (0.471--0.660) & 0.488 (0.348--0.634) & 0.458 (0.370--0.545) & 0.186 (0.073--0.310)\\
$\geq$12 & 108 & 35 & 0.759 (0.675--0.844) & 0.886 (0.771--0.971) & 0.722 (0.637--0.810) & 0.543 (0.382--0.706)\\
\addlinespace
\multicolumn{7}{l}{\emph{Materials Project, $\geq$3 elements}}\\
1--3 & 901 & 344 & 0.077 (0.058--0.098) & 0.038 (0.019--0.059) & 0.052 (0.038--0.070) & 0.032 (0.015--0.053)\\
4--6 & 1{,}002 & 1{,}446 & 0.270 (0.235--0.311) & 0.193 (0.171--0.217) & 0.183 (0.154--0.215) & 0.113 (0.095--0.131)\\
7--11 & 513 & 1{,}464 & 0.595 (0.518--0.664) & 0.334 (0.306--0.363) & 0.394 (0.335--0.451) & 0.173 (0.153--0.195)\\
$\geq$12 & 284 & 2{,}107 & 0.849 (0.806--0.889) & 0.569 (0.541--0.596) & 0.532 (0.468--0.596) & 0.205 (0.188--0.224)\\
\addlinespace
\multicolumn{7}{l}{\emph{Crystallography Open Database, 1--2 elements}}\\
1--3 & 1{,}168 & 52 & 0.087 (0.065--0.122) & 0.192 (0.091--0.314) & 0.074 (0.056--0.102) & 0.077 (0.019--0.160)\\
4--6 & 197 & 42 & 0.497 (0.418--0.575) & 0.476 (0.326--0.632) & 0.376 (0.305--0.448) & 0.262 (0.136--0.405)\\
7--11 & 68 & 25 & 0.824 (0.731--0.913) & 0.800 (0.630--0.923) & 0.750 (0.632--0.851) & 0.360 (0.167--0.542)\\
$\geq$12 & 50 & 56 & 0.980 (0.932--1.000) & 0.929 (0.852--0.983) & 0.940 (0.875--1.000) & 0.571 (0.444--0.704)\\
\addlinespace
\multicolumn{7}{l}{\emph{Crystallography Open Database, $\geq$3 elements}}\\
1--3 & 320 & 128 & 0.156 (0.111--0.208) & 0.086 (0.040--0.145) & 0.106 (0.070--0.149) & 0.062 (0.022--0.118)\\
4--6 & 331 & 650 & 0.417 (0.354--0.487) & 0.268 (0.228--0.308) & 0.320 (0.266--0.381) & 0.180 (0.146--0.216)\\
7--11 & 175 & 880 & 0.783 (0.710--0.846) & 0.378 (0.341--0.418) & 0.606 (0.531--0.682) & 0.223 (0.195--0.255)\\
$\geq$12 & 143 & 1{,}508 & 0.881 (0.823--0.930) & 0.694 (0.663--0.725) & 0.636 (0.559--0.709) & 0.328 (0.301--0.357)\\
\bottomrule\end{tabular}}
\end{table}

\begin{table}[p]\centering\footnotesize
\caption{Odds that a material is new, relative to the 1960s, from logistic regressions on the 45{,}499 materials of 1960--2016 (95\% intervals from standard errors clustered by publication). The model of the main text is the third of each block.}\label{tab:logit}
\resizebox{\textwidth}{!}{\begin{tabular}{llllll}\toprule
Covariates & 1970s & 1980s & 1990s & 2000s & 2010--16\\\midrule
\multicolumn{6}{l}{\emph{Prototypes}}\\
decades only & 1.57 (1.40--1.77) & 1.53 (1.37--1.70) & 1.78 (1.61--1.97) & 1.89 (1.71--2.08) & 1.85 (1.66--2.07)\\
+ $\ln n_{\mathrm{orb}}$ & 0.94 (0.84--1.05) & 0.75 (0.67--0.83) & 0.69 (0.62--0.77) & 0.57 (0.51--0.64) & 0.51 (0.45--0.57)\\
+ $\ln n_{\mathrm{orb}}$ + element class & 1.00 (0.89--1.13) & 0.81 (0.73--0.91) & 0.72 (0.65--0.81) & 0.57 (0.51--0.64) & 0.49 (0.44--0.56)\\
+ $\ln n_{\mathrm{orb}}$ + element class + $\ln$ atoms & 1.00 (0.89--1.12) & 0.81 (0.72--0.91) & 0.72 (0.64--0.80) & 0.57 (0.51--0.63) & 0.49 (0.43--0.56)\\
\addlinespace
\multicolumn{6}{l}{\emph{Frameworks}}\\
decades only & 1.19 (1.06--1.34) & 1.08 (0.97--1.22) & 1.17 (1.05--1.30) & 1.12 (1.00--1.24) & 0.97 (0.86--1.09)\\
+ $\ln n_{\mathrm{orb}}$ & 0.86 (0.77--0.97) & 0.70 (0.63--0.79) & 0.66 (0.60--0.74) & 0.55 (0.49--0.61) & 0.45 (0.40--0.51)\\
+ $\ln n_{\mathrm{orb}}$ + element class & 0.90 (0.80--1.00) & 0.74 (0.66--0.83) & 0.69 (0.61--0.77) & 0.55 (0.49--0.62) & 0.45 (0.40--0.51)\\
+ $\ln n_{\mathrm{orb}}$ + element class + $\ln$ atoms & 0.88 (0.79--0.99) & 0.73 (0.65--0.82) & 0.67 (0.59--0.75) & 0.54 (0.48--0.60) & 0.44 (0.39--0.50)\\
\bottomrule\end{tabular}}
\end{table}

\begin{table}[p]\centering\footnotesize
\caption{The two counterfactuals of the main text on four grids of classes. Column 2: the within-class rates of 2010--2016 weighted by the class mix of the 1960s; column 3: its ratio to the observed rate of the 1960s (below 1: lower novelty at the same composition of the record). Column 4: the within-class rates of the 1960s weighted by the class mix of 2010--2016; column 5: the ratio of the observed rate of 2010--2016 to it. Cells empty in either decade are left out and the weights renormalised; the four grids cover all materials of both decades except at most 0.1\%. 95\% intervals from 1,000 bootstrap replicates over publications. The last grid of each block is the full grid of the main text.}\label{tab:cf2}
\resizebox{\textwidth}{!}{\begin{tabular}{lllll}\toprule
Classes & \shortstack{1960s mix,\\2010--16 rates} & \shortstack{Ratio to\\the 1960s} & \shortstack{2010--16 mix,\\1960s rates} & \shortstack{Observed 2010--16\\over column 4}\\\midrule
\multicolumn{5}{l}{\emph{Materials Project, prototypes} (observed rate: 1960s 0.240; 2010--16 0.370)}\\
orbit count, 4 classes & 0.187 (0.170--0.204) & 0.78 (0.70--0.86) & 0.542 (0.518--0.568) & 0.68 (0.64--0.72)\\
element count, 4 classes & 0.328 (0.298--0.357) & 1.36 (1.22--1.52) & 0.504 (0.470--0.540) & 0.73 (0.68--0.79)\\
orbit count (4) $\times$ element count (4) & 0.244 (0.218--0.276) & 1.01 (0.89--1.16) & 0.596 (0.566--0.627) & 0.62 (0.58--0.66)\\
orbit count (10) $\times$ element count (4) & 0.230 (0.202--0.259) & 0.95 (0.84--1.09) & 0.618 (0.593--0.650) & 0.60 (0.56--0.63)\\
\addlinespace
\multicolumn{5}{l}{\emph{Materials Project, frameworks} (observed rate: 1960s 0.167; 2010--16 0.163)}\\
orbit count, 4 classes & 0.105 (0.091--0.118) & 0.63 (0.54--0.73) & 0.380 (0.352--0.406) & 0.43 (0.39--0.47)\\
element count, 4 classes & 0.174 (0.148--0.202) & 1.04 (0.87--1.23) & 0.344 (0.313--0.376) & 0.47 (0.43--0.53)\\
orbit count (4) $\times$ element count (4) & 0.141 (0.114--0.170) & 0.85 (0.68--1.02) & 0.398 (0.368--0.431) & 0.41 (0.37--0.45)\\
orbit count (10) $\times$ element count (4) & 0.138 (0.112--0.164) & 0.82 (0.66--0.99) & 0.425 (0.396--0.457) & 0.38 (0.35--0.42)\\
\addlinespace
\multicolumn{5}{l}{\emph{Crystallography Open Database, prototypes} (observed rate: 1960s 0.308; 2010--16 0.499)}\\
orbit count, 4 classes & 0.225 (0.188--0.266) & 0.73 (0.61--0.89) & 0.738 (0.706--0.765) & 0.68 (0.64--0.72)\\
element count, 4 classes & 0.514 (0.465--0.567) & 1.67 (1.38--2.10) & 0.587 (0.524--0.654) & 0.85 (0.76--0.96)\\
orbit count (4) $\times$ element count (4) & 0.283 (0.230--0.344) & 0.92 (0.73--1.16) & 0.728 (0.685--0.772) & 0.69 (0.64--0.73)\\
orbit count (10) $\times$ element count (4) & 0.235 (0.184--0.291) & 0.76 (0.65--0.91) & 0.731 (0.684--0.774) & 0.68 (0.64--0.74)\\
\addlinespace
\multicolumn{5}{l}{\emph{Crystallography Open Database, frameworks} (observed rate: 1960s 0.243; 2010--16 0.261)}\\
orbit count, 4 classes & 0.129 (0.104--0.164) & 0.53 (0.43--0.68) & 0.585 (0.542--0.621) & 0.45 (0.41--0.49)\\
element count, 4 classes & 0.284 (0.238--0.334) & 1.17 (0.91--1.53) & 0.447 (0.388--0.507) & 0.58 (0.51--0.68)\\
orbit count (4) $\times$ element count (4) & 0.145 (0.111--0.191) & 0.60 (0.46--0.81) & 0.543 (0.490--0.593) & 0.48 (0.43--0.54)\\
orbit count (10) $\times$ element count (4) & 0.132 (0.096--0.175) & 0.54 (0.41--0.73) & 0.580 (0.530--0.628) & 0.45 (0.40--0.50)\\
\bottomrule\end{tabular}}
\end{table}

\begin{table}[p]\centering\footnotesize
\caption{Counterfactual novelty rates in 2010--2016. Fixed mix: the within-class rates of 2010--2016 weighted by the class mix of the base decade. Fixed rates: the within-class rates of the base decade weighted by the class mix of 2010--2016. Classes that are empty in either of the two decades are left out and the weights renormalised. The last column gives the fixed-mix rate of the 2000s with the 1960s as base. Information content is the number of atoms in the conventional cell times the Shannon entropy of the orbit sizes.}\label{tab:shift}
\resizebox{\textwidth}{!}{\begin{tabular}{lrrrrrrr}\toprule
 & \multicolumn{2}{c}{Base 1950s} & \multicolumn{2}{c}{Base 1960s} & \multicolumn{2}{c}{Base 1970s} & 2000s\\
Classes & mix & rates & mix & rates & mix & rates & mix\\\midrule
\multicolumn{8}{l}{\emph{Prototypes} (observed rate in 2010--16: 0.370)}\\
orbit count, 4 classes & 0.158 & 0.675 & 0.187 & 0.542 & 0.259 & 0.492 & 0.185\\
orbit count, 10 classes & 0.179 & 0.698 & 0.193 & 0.559 & 0.251 & 0.506 & 0.187\\
element count, 4 classes & 0.337 & 0.543 & 0.328 & 0.504 & 0.313 & 0.477 & 0.342\\
orbit count (4) $\times$ element count & 0.230 & 0.697 & 0.244 & 0.596 & 0.271 & 0.523 & 0.230\\
orbit count (10) $\times$ element count & 0.218 & 0.715 & 0.230 & 0.618 & 0.265 & 0.535 & 0.221\\
atoms in the primitive cell, quartiles & 0.191 & 0.562 & 0.222 & 0.463 & 0.280 & 0.454 & 0.225\\
information content, quartiles & 0.188 & 0.556 & 0.223 & 0.414 & 0.272 & 0.468 & 0.221\\
\quad 95\% CI, 4 orbit classes, base 1960s & & & 0.170--0.204 & 0.518--0.568 & & & \\
\addlinespace
\multicolumn{8}{l}{\emph{Frameworks} (observed rate in 2010--16: 0.163)}\\
orbit count, 4 classes & 0.095 & 0.499 & 0.105 & 0.380 & 0.129 & 0.270 & 0.109\\
orbit count, 10 classes & 0.123 & 0.537 & 0.118 & 0.395 & 0.128 & 0.280 & 0.114\\
element count, 4 classes & 0.182 & 0.390 & 0.174 & 0.344 & 0.154 & 0.266 & 0.198\\
orbit count (4) $\times$ element count & 0.142 & 0.497 & 0.141 & 0.398 & 0.138 & 0.288 & 0.140\\
orbit count (10) $\times$ element count & 0.146 & 0.522 & 0.138 & 0.425 & 0.138 & 0.298 & 0.134\\
atoms in the primitive cell, quartiles & 0.104 & 0.424 & 0.114 & 0.321 & 0.133 & 0.256 & 0.121\\
information content, quartiles & 0.106 & 0.420 & 0.117 & 0.292 & 0.132 & 0.266 & 0.121\\
\quad 95\% CI, 4 orbit classes, base 1960s & & & 0.091--0.118 & 0.352--0.406 & & & \\
\bottomrule\end{tabular}}
\end{table}

\begin{table}[p]\centering\scriptsize
\caption{New frameworks and new decorations of known frameworks per material, within classes of orbit count (95\% intervals from a bootstrap over publications), directly standardised to the class mix of the 1960s, and for the record as observed.}\label{tab:decorclass}
\resizebox{\textwidth}{!}{\begin{tabular}{llllllll}\toprule
Orbits & Kind & 1960s & 1970s & 1980s & 1990s & 2000s & 2010--16\\\midrule
\multicolumn{8}{l}{\emph{Materials Project}}\\
1--3 & new framework & 0.049 (0.041--0.058) & 0.054 (0.045--0.065) & 0.043 (0.033--0.054) & 0.061 (0.048--0.076) & 0.055 (0.042--0.071) & 0.066 (0.043--0.090)\\
 & new decoration & 0.018 (0.014--0.024) & 0.015 (0.010--0.020) & 0.010 (0.005--0.015) & 0.015 (0.008--0.021) & 0.009 (0.004--0.016) & 0.019 (0.007--0.033)\\
4--6 & new framework & 0.166 (0.145--0.189) & 0.158 (0.140--0.179) & 0.141 (0.126--0.157) & 0.133 (0.120--0.148) & 0.126 (0.112--0.139) & 0.116 (0.101--0.134)\\
 & new decoration & 0.083 (0.068--0.097) & 0.086 (0.074--0.100) & 0.085 (0.073--0.097) & 0.082 (0.072--0.092) & 0.084 (0.075--0.094) & 0.086 (0.072--0.102)\\
7--11 & new framework & 0.409 (0.359--0.454) & 0.311 (0.284--0.342) & 0.240 (0.220--0.261) & 0.231 (0.213--0.249) & 0.204 (0.188--0.222) & 0.174 (0.153--0.196)\\
 & new decoration & 0.177 (0.148--0.211) & 0.235 (0.210--0.260) & 0.179 (0.161--0.199) & 0.163 (0.145--0.179) & 0.176 (0.160--0.190) & 0.165 (0.146--0.185)\\
$\geq$12 & new framework & 0.584 (0.533--0.639) & 0.369 (0.342--0.397) & 0.331 (0.308--0.354) & 0.287 (0.269--0.305) & 0.251 (0.235--0.265) & 0.211 (0.193--0.231)\\
 & new decoration & 0.240 (0.196--0.286) & 0.355 (0.328--0.384) & 0.374 (0.347--0.401) & 0.363 (0.343--0.382) & 0.342 (0.325--0.359) & 0.363 (0.340--0.389)\\
At the mix of the 1960s & new framework & 0.167 & 0.140 & 0.118 & 0.120 & 0.109 & 0.105\\
 & new decoration & 0.073 & 0.088 & 0.079 & 0.078 & 0.076 & 0.082\\
Record as observed & new framework & 0.167 & 0.193 & 0.179 & 0.190 & 0.183 & 0.163\\
 & new decoration & 0.073 & 0.140 & 0.147 & 0.170 & 0.191 & 0.206\\
 & decorations (\% of new prototypes) & 30 & 42 & 45 & 47 & 51 & 56\\
\addlinespace
\multicolumn{8}{l}{\emph{Crystallography Open Database}}\\
1--3 & new framework & 0.081 (0.063--0.103) & 0.106 (0.086--0.128) & 0.052 (0.037--0.072) & 0.101 (0.076--0.128) & 0.095 (0.075--0.119) & 0.067 (0.031--0.114)\\
 & new decoration & 0.022 (0.014--0.031) & 0.028 (0.018--0.039) & 0.018 (0.009--0.028) & 0.025 (0.013--0.039) & 0.017 (0.008--0.027) & 0.050 (0.021--0.084)\\
4--6 & new framework & 0.341 (0.296--0.393) & 0.300 (0.266--0.330) & 0.256 (0.224--0.285) & 0.238 (0.214--0.263) & 0.158 (0.143--0.177) & 0.185 (0.150--0.222)\\
 & new decoration & 0.106 (0.078--0.135) & 0.130 (0.110--0.152) & 0.119 (0.098--0.139) & 0.115 (0.095--0.135) & 0.092 (0.080--0.106) & 0.095 (0.073--0.120)\\
7--11 & new framework & 0.646 (0.583--0.707) & 0.463 (0.423--0.504) & 0.366 (0.332--0.402) & 0.302 (0.271--0.331) & 0.250 (0.229--0.273) & 0.227 (0.197--0.260)\\
 & new decoration & 0.148 (0.106--0.192) & 0.237 (0.208--0.266) & 0.224 (0.197--0.252) & 0.200 (0.175--0.225) & 0.188 (0.168--0.208) & 0.164 (0.138--0.193)\\
$\geq$12 & new framework & 0.715 (0.648--0.777) & 0.489 (0.452--0.525) & 0.471 (0.432--0.508) & 0.383 (0.354--0.409) & 0.338 (0.317--0.360) & 0.336 (0.308--0.364)\\
 & new decoration & 0.192 (0.137--0.250) & 0.329 (0.294--0.364) & 0.351 (0.316--0.389) & 0.333 (0.307--0.362) & 0.328 (0.309--0.350) & 0.366 (0.338--0.395)\\
At the mix of the 1960s & new framework & 0.243 & 0.213 & 0.160 & 0.173 & 0.143 & 0.129\\
 & new decoration & 0.066 & 0.094 & 0.086 & 0.086 & 0.074 & 0.096\\
Record as observed & new framework & 0.243 & 0.316 & 0.280 & 0.278 & 0.238 & 0.261\\
 & new decoration & 0.066 & 0.164 & 0.172 & 0.190 & 0.191 & 0.238\\
 & decorations (\% of new prototypes) & 21 & 34 & 38 & 41 & 45 & 48\\
\bottomrule\end{tabular}}
\end{table}

\begin{table}[p]\centering\scriptsize
\caption{Structures with at least one orbit on a special position, whose frameworks record which positions of non-trivial site symmetry are occupied, and structures with all orbits on the general position, whose framework is the space group and the number of orbits, in the two records (COD to 2016). Columns 2--3: novelty rate of the 1970s and of 2010--2016; columns 4--5: the stationary reference for the subset (mean of 200 random orders of the subset); columns 6--10: odds of novelty in 2010--2016 relative to the 1960s within subsets of the subset (logistic regressions as in Supplementary Table~\ref{tab:hetero}; 95\% intervals from standard errors clustered by publication; -- where the model did not converge). A framework with a special position never equals one without, so novelty within each subset is novelty in the whole record.}\label{tab:special}
\resizebox{\textwidth}{!}{\begin{tabular}{lllllccccc}\toprule
 & 1970s & 2010--16 & \multicolumn{2}{c}{Stationary} & \multicolumn{5}{c}{Odds ratio, 2010--16 against 1960s}\\
Labels & & & 1970s & 2010--16 & $\geq$3 elements & \shortstack{$\geq$4 orbits,\\$\geq$3 elements} & 4--6 orbits & 7--11 orbits & $\geq$12 orbits\\\midrule
\multicolumn{10}{l}{\emph{Materials Project: at least one orbit on a special position (39{,}435 materials; 83\% of the 1970s and 73\% of 2010--2016)}}\\
Prototypes & 0.296 & 0.359 & 0.336 & 0.214 & 0.40 (0.34--0.48) & 0.39 (0.32--0.47) & 0.66 (0.53--0.83) & 0.33 (0.24--0.46) & 0.34 (0.21--0.56)\\
Frameworks & 0.207 & 0.206 & 0.227 & 0.125 & 0.31 (0.26--0.37) & 0.29 (0.24--0.35) & 0.54 (0.41--0.69) & 0.25 (0.19--0.34) & 0.15 (0.10--0.22)\\
New decorations & 0.089 & 0.153 & -- & -- & 1.27 (1.03--1.55) & 1.29 (1.04--1.59) & 1.08 (0.80--1.45) & 1.30 (0.93--1.82) & 6.61 (3.50--12.47)\\
\addlinespace
\multicolumn{10}{l}{\emph{Materials Project: all orbits on general positions (9{,}789 materials; 17\% of the 1970s and 27\% of 2010--2016)}}\\
Prototypes & 0.512 & 0.398 & 0.596 & 0.314 & 0.08 (0.06--0.11) & 0.08 (0.06--0.10) & -- & 0.05 (0.03--0.09) & 0.10 (0.07--0.16)\\
Frameworks & 0.124 & 0.050 & 0.138 & 0.033 & 0.05 (0.03--0.08) & 0.05 (0.03--0.08) & 0.40 (0.10--1.70) & 0.04 (0.01--0.14) & 0.05 (0.03--0.07)\\
New decorations & 0.388 & 0.348 & -- & -- & 0.33 (0.25--0.45) & 0.33 (0.25--0.44) & 0.14 (0.03--0.70) & 0.11 (0.06--0.19) & 0.60 (0.41--0.86)\\
\addlinespace
\multicolumn{10}{l}{\emph{Materials Project: all structures (49{,}224 materials; 100\% of the 1970s and 100\% of 2010--2016)}}\\
Prototypes & 0.333 & 0.370 & 0.377 & 0.233 & 0.34 (0.30--0.40) & 0.32 (0.27--0.37) & 0.63 (0.51--0.79) & 0.29 (0.22--0.38) & 0.23 (0.16--0.32)\\
Frameworks & 0.193 & 0.163 & 0.208 & 0.107 & 0.35 (0.31--0.41) & 0.32 (0.27--0.37) & 0.53 (0.42--0.69) & 0.27 (0.21--0.35) & 0.20 (0.15--0.25)\\
New decorations & 0.140 & 0.206 & -- & -- & 0.77 (0.66--0.91) & 0.77 (0.65--0.91) & 0.96 (0.72--1.28) & 0.75 (0.57--0.98) & 1.43 (1.07--1.92)\\
\addlinespace
\multicolumn{10}{l}{\emph{Crystallography Open Database: at least one orbit on a special position (19{,}291 materials; 79\% of the 1970s and 67\% of 2010--2016)}}\\
Prototypes & 0.439 & 0.472 & 0.441 & 0.297 & 0.35 (0.28--0.45) & 0.32 (0.24--0.42) & 0.46 (0.34--0.63) & 0.18 (0.11--0.28) & 0.28 (0.12--0.65)\\
Frameworks & 0.341 & 0.328 & 0.333 & 0.199 & 0.31 (0.24--0.39) & 0.26 (0.20--0.34) & 0.41 (0.29--0.57) & 0.15 (0.10--0.23) & 0.17 (0.09--0.33)\\
New decorations & 0.098 & 0.144 & -- & -- & 1.32 (0.96--1.81) & 1.49 (1.04--2.11) & 0.94 (0.62--1.44) & 1.79 (1.00--3.18) & 5.52 (1.97--15.53)\\
\addlinespace
\multicolumn{10}{l}{\emph{Crystallography Open Database: all orbits on general positions (5{,}671 materials; 21\% of the 1970s and 33\% of 2010--2016)}}\\
Prototypes & 0.631 & 0.553 & 0.717 & 0.421 & 0.09 (0.06--0.15) & 0.10 (0.06--0.16) & -- & 0.08 (0.04--0.16) & 0.11 (0.06--0.23)\\
Frameworks & 0.222 & 0.122 & 0.268 & 0.077 & 0.04 (0.02--0.06) & 0.04 (0.02--0.06) & -- & 0.04 (0.01--0.12) & 0.03 (0.02--0.06)\\
New decorations & 0.409 & 0.431 & -- & -- & 0.90 (0.61--1.31) & 0.89 (0.61--1.31) & -- & 0.31 (0.15--0.63) & 1.78 (1.12--2.84)\\
\addlinespace
\multicolumn{10}{l}{\emph{Crystallography Open Database: all structures (24{,}962 materials; 100\% of the 1970s and 100\% of 2010--2016)}}\\
Prototypes & 0.479 & 0.499 & 0.493 & 0.324 & 0.32 (0.26--0.40) & 0.28 (0.22--0.35) & 0.44 (0.32--0.59) & 0.17 (0.11--0.25) & 0.20 (0.12--0.34)\\
Frameworks & 0.316 & 0.261 & 0.310 & 0.171 & 0.32 (0.27--0.39) & 0.27 (0.22--0.33) & 0.40 (0.29--0.54) & 0.17 (0.12--0.24) & 0.18 (0.13--0.26)\\
New decorations & 0.164 & 0.238 & -- & -- & 1.06 (0.84--1.35) & 1.11 (0.87--1.43) & 0.88 (0.59--1.32) & 1.08 (0.70--1.66) & 2.14 (1.45--3.16)\\
\bottomrule\end{tabular}}
\end{table}

\begin{table}[p]\centering\scriptsize
\caption{New prototypes split into new frameworks and new decorations of known frameworks. Rates are per material of the decade and subset. Of the 9{,}257 frameworks of the record, 74.6\% carry a single prototype and 497 carry five or more; 58.6\% of the prototypes share their framework with at least one other. The most decorated frameworks are those of space group $P2_1/c$ with all atoms on the general position (up to 64 prototypes); the most decorated framework with every orbit on a special position has 15 prototypes.}\label{tab:decor}
\begin{tabular}{lrrrrrr}\toprule
Decade & Materials & New prototypes & Rate & New framework & New decoration & Decorations (\%)\\\midrule
\multicolumn{7}{l}{\emph{All structures}}\\
1920s & 477 & 140 & 0.294 & 0.283 & 0.010 & 4\\
1930s & 751 & 300 & 0.399 & 0.364 & 0.036 & 9\\
1940s & 567 & 193 & 0.340 & 0.289 & 0.051 & 15\\
1950s & 1{,}930 & 594 & 0.308 & 0.237 & 0.070 & 23\\
1960s & 5{,}508 & 1{,}324 & 0.240 & 0.167 & 0.073 & 30\\
1970s & 7{,}099 & 2{,}361 & 0.333 & 0.193 & 0.140 & 42\\
1980s & 8{,}272 & 2{,}695 & 0.326 & 0.179 & 0.147 & 45\\
1990s & 9{,}078 & 3{,}271 & 0.360 & 0.190 & 0.170 & 47\\
2000s & 9{,}886 & 3{,}698 & 0.374 & 0.183 & 0.191 & 51\\
2010--16 & 5{,}656 & 2{,}090 & 0.370 & 0.163 & 0.206 & 56\\
\addlinespace
\multicolumn{7}{l}{\emph{At least one orbit on a special position}}\\
1920s & 473 & 137 & 0.290 & 0.279 & 0.011 & 4\\
1930s & 718 & 272 & 0.379 & 0.345 & 0.033 & 9\\
1940s & 536 & 178 & 0.332 & 0.282 & 0.050 & 15\\
1950s & 1{,}788 & 505 & 0.282 & 0.232 & 0.051 & 18\\
1960s & 4{,}991 & 1{,}054 & 0.211 & 0.162 & 0.049 & 23\\
1970s & 5{,}893 & 1{,}744 & 0.296 & 0.207 & 0.089 & 30\\
1980s & 6{,}786 & 1{,}966 & 0.290 & 0.196 & 0.093 & 32\\
1990s & 6{,}911 & 2{,}387 & 0.345 & 0.232 & 0.114 & 33\\
2000s & 7{,}228 & 2{,}641 & 0.365 & 0.231 & 0.134 & 37\\
2010--16 & 4{,}111 & 1{,}475 & 0.359 & 0.206 & 0.153 & 43\\
\addlinespace
\multicolumn{7}{l}{\emph{All orbits on special positions}}\\
1920s & 413 & 110 & 0.266 & 0.257 & 0.010 & 4\\
1930s & 541 & 167 & 0.309 & 0.274 & 0.035 & 11\\
1940s & 437 & 113 & 0.259 & 0.215 & 0.043 & 17\\
1950s & 1{,}442 & 288 & 0.200 & 0.167 & 0.033 & 16\\
1960s & 3{,}942 & 487 & 0.124 & 0.091 & 0.033 & 27\\
1970s & 3{,}614 & 622 & 0.172 & 0.119 & 0.053 & 31\\
1980s & 4{,}219 & 699 & 0.166 & 0.116 & 0.050 & 30\\
1990s & 3{,}532 & 700 & 0.198 & 0.133 & 0.065 & 33\\
2000s & 3{,}122 & 652 & 0.209 & 0.137 & 0.072 & 35\\
2010--16 & 1{,}587 & 332 & 0.209 & 0.132 & 0.078 & 37\\
\addlinespace
\multicolumn{7}{l}{\emph{All orbits on general positions}}\\
1920s & 4 & 3 & 0.750 & 0.750 & 0.000 & 0\\
1930s & 33 & 28 & 0.848 & 0.758 & 0.091 & 11\\
1940s & 31 & 15 & 0.484 & 0.419 & 0.065 & 13\\
1950s & 142 & 89 & 0.627 & 0.310 & 0.317 & 51\\
1960s & 517 & 270 & 0.522 & 0.219 & 0.304 & 58\\
1970s & 1{,}206 & 617 & 0.512 & 0.124 & 0.388 & 76\\
1980s & 1{,}486 & 729 & 0.491 & 0.099 & 0.392 & 80\\
1990s & 2{,}167 & 884 & 0.408 & 0.058 & 0.350 & 86\\
2000s & 2{,}658 & 1{,}057 & 0.398 & 0.051 & 0.347 & 87\\
2010--16 & 1{,}545 & 615 & 0.398 & 0.050 & 0.348 & 87\\
\addlinespace
\multicolumn{7}{l}{\emph{All structures, orbits named by site symmetry}}\\
1920s & 477 & 122 & 0.256 & 0.247 & 0.008 & 3\\
1930s & 751 & 285 & 0.379 & 0.342 & 0.037 & 10\\
1940s & 567 & 175 & 0.309 & 0.259 & 0.049 & 16\\
1950s & 1{,}930 & 539 & 0.279 & 0.206 & 0.073 & 26\\
1960s & 5{,}508 & 1{,}200 & 0.218 & 0.147 & 0.071 & 32\\
1970s & 7{,}099 & 2{,}170 & 0.306 & 0.162 & 0.144 & 47\\
1980s & 8{,}272 & 2{,}467 & 0.298 & 0.145 & 0.153 & 51\\
1990s & 9{,}078 & 2{,}992 & 0.330 & 0.149 & 0.180 & 55\\
2000s & 9{,}886 & 3{,}382 & 0.342 & 0.140 & 0.202 & 59\\
2010--16 & 5{,}656 & 1{,}891 & 0.334 & 0.119 & 0.216 & 65\\
\bottomrule\end{tabular}
\end{table}

\begin{table}[p]\centering\footnotesize
\caption{Novelty by the chemistry of the material. The set of elements of a material is known when an earlier year has a material with the same set; a new set is an analogue when it differs in one element from a set of the same size reported in an earlier year, as substitution produces, and exploratory when it differs in two or more elements from every earlier set of its size. Novelty is judged against the whole record; the groups select whose outcomes are counted. Columns 2--3: share of the materials of the 1960s and of 2010--2016 in the group, among all materials and among compounds of three or more elements (\%). Columns 4--5: novelty rates of the 1960s and of 2010--2016. Columns 6--7: odds that a compound of three or more elements first reported in 2010--2016 is new, relative to one of the 1960s, from logistic regressions on decade, $\ln n_{\mathrm{orb}}$ and element-count class within the group (95\% intervals from standard errors clustered by publication). Columns 8--9: the same for the COD materials of 2017--2024, from the COD record to 2024 with 2017--2024 as a period of its own.}\label{tab:mech}
\resizebox{\textwidth}{!}{\begin{tabular}{lcccccccc}\toprule
 & \multicolumn{2}{c}{Share (\%), 1960s / 2010--16} & \multicolumn{2}{c}{Novelty rate, 1960s / 2010--16} & \multicolumn{2}{c}{Odds, 2010--16 vs 1960s, $\geq$3 elements} & \multicolumn{2}{c}{Odds, 2017--24 vs 1960s, $\geq$3 elements}\\
Group & all & $\geq$3 elements & prototypes & frameworks & prototypes & frameworks & prototypes & frameworks\\\midrule
\multicolumn{9}{l}{\emph{Materials Project}}\\
Known set of elements & 48 / 48 & 25 / 46 & 0.26 / 0.39 & 0.19 / 0.17 & 0.34 (0.28--0.42) & 0.31 (0.25--0.39) & -- & --\\
Analogue (one element changed) & 49 / 49 & 69 / 51 & 0.22 / 0.34 & 0.14 / 0.15 & 0.27 (0.23--0.33) & 0.33 (0.27--0.40) & -- & --\\
Exploratory (two or more changed) & 3 / 3 & 5 / 3 & 0.37 / 0.58 & 0.31 / 0.28 & 0.38 (0.19--0.78) & 0.25 (0.13--0.49) & -- & --\\
\addlinespace
\multicolumn{9}{l}{\emph{Crystallography Open Database}}\\
Known set of elements & 37 / 38 & 19 / 35 & 0.36 / 0.55 & 0.29 / 0.28 & 0.37 (0.26--0.53) & 0.35 (0.25--0.49) & 0.36 (0.25--0.52) & 0.26 (0.18--0.38)\\
Analogue (one element changed) & 59 / 56 & 72 / 59 & 0.27 / 0.45 & 0.21 / 0.23 & 0.28 (0.22--0.35) & 0.29 (0.23--0.36) & 0.27 (0.20--0.36) & 0.28 (0.22--0.37)\\
Exploratory (two or more changed) & 5 / 6 & 10 / 6 & 0.41 / 0.57 & 0.30 / 0.39 & 0.22 (0.08--0.59) & 0.31 (0.14--0.71) & 0.21 (0.07--0.61) & 0.22 (0.09--0.54)\\
\bottomrule\end{tabular}}
\end{table}

\begin{table}[p]\centering\scriptsize
\caption{The use law. Logistic regressions of novelty on indicators of the cell of the grid of orbit count (ten classes) and element count (four classes) for the materials of 1960--2016 in cells with at least 30 of them, with indicators of decade (column 4: odds for 2010--2016 relative to the 1960s), with $\ln(1+E)$ in their place, where the experience $E$ is the number of materials of earlier years in the cell (column 5: coefficient; column 6: factor by which the odds change for each tenfold increase of $1+E$; column 7: AIC of this model minus that of the model with decades), and with both (column 8: odds for 2010--2016 given experience). Column 9: the same with experience counted in distinct labels of the cell; column 10: on a grid of four orbit classes by four element classes; column 11: coefficient of $\ln(1+\mathrm{age})$, with age the years since the first material of the cell, in a model with experience and age. Column 12: coefficient of experience when the labels of each cell are put in random order over the cell's dates (mean and 95\% range of 20 orders); experience is the same in these records. 95\% intervals from standard errors clustered by publication.}\label{tab:exper}
\resizebox{\textwidth}{!}{\begin{tabular}{llrlllrlllll}\toprule
 & Labels & $n$ & \shortstack{Decades:\\OR 2010--16} & \shortstack{Experience:\\coefficient} & \shortstack{per\\tenfold} & $\Delta$AIC & \shortstack{Both:\\OR 2010--16} & \shortstack{Both, label\\experience} & \shortstack{Both,\\grid 4$\times$4} & \shortstack{Age beside\\experience} & \shortstack{Experience, random\\order within cells}\\\midrule
\multicolumn{12}{l}{\emph{Materials Project}}\\
$\geq$3 elements & Prototypes & 38{,}538 & 0.31 (0.27--0.37) & $-$0.406 ($-$0.449 to $-$0.363) & 0.39 & $-$91 & 1.32 (0.84--2.07) & 1.13 (0.80--1.59) & 1.60 (1.06--2.42) & 0.826 (0.045 to 1.607) & $-$0.682 ($-$0.705 to $-$0.662)\\
 & Frameworks & 38{,}538 & 0.31 (0.27--0.36) & $-$0.355 ($-$0.390 to $-$0.319) & 0.44 & $-$49 & 0.89 (0.61--1.30) & 0.83 (0.61--1.13) & 1.03 (0.71--1.51) & 0.134 ($-$0.387 to 0.655) & $-$0.583 ($-$0.611 to $-$0.560)\\
$\geq$4 orbits, $\geq$3 elements & Prototypes & 32{,}674 & 0.31 (0.26--0.36) & $-$0.406 ($-$0.450 to $-$0.362) & 0.39 & $-$83 & 1.34 (0.82--2.18) & 1.26 (0.86--1.85) & 1.70 (1.09--2.65) & -- & --\\
 & Frameworks & 32{,}674 & 0.30 (0.26--0.35) & $-$0.356 ($-$0.392 to $-$0.320) & 0.44 & $-$40 & 0.81 (0.54--1.22) & 0.80 (0.57--1.13) & 0.97 (0.64--1.46) & -- & --\\
All materials & Prototypes & 45{,}499 & 0.45 (0.40--0.51) & $-$0.372 ($-$0.412 to $-$0.332) & 0.42 & $-$229 & 3.16 (2.32--4.31) & 2.48 (1.91--3.22) & 3.55 (2.69--4.70) & 2.059 (1.635 to 2.483) & $-$0.680 ($-$0.700 to $-$0.658)\\
 & Frameworks & 45{,}499 & 0.39 (0.34--0.45) & $-$0.344 ($-$0.378 to $-$0.309) & 0.45 & $-$164 & 1.90 (1.43--2.53) & 1.57 (1.23--2.01) & 2.15 (1.63--2.84) & 1.152 (0.760 to 1.543) & $-$0.590 ($-$0.617 to $-$0.566)\\
1--2 elements & Prototypes & 6{,}961 & 2.10 (1.53--2.87) & 0.148 (0.016 to 0.281) & 1.41 & $+$43 & 5.89 (3.58--9.68) & 6.04 (3.77--9.69) & 5.88 (3.62--9.54) & -- & --\\
 & Frameworks & 6{,}961 & 1.22 (0.83--1.78) & $-$0.167 ($-$0.304 to $-$0.029) & 0.68 & $+$17 & 5.68 (3.29--9.82) & 5.92 (3.55--9.87) & 5.67 (3.30--9.74) & -- & --\\
\addlinespace
\multicolumn{12}{l}{\emph{Crystallography Open Database}}\\
$\geq$3 elements & Prototypes & 19{,}036 & 0.29 (0.23--0.35) & $-$0.510 ($-$0.560 to $-$0.460) & 0.31 & $-$26 & 0.98 (0.60--1.59) & 0.78 (0.51--1.21) & 0.91 (0.55--1.50) & 0.749 ($-$0.060 to 1.557) & $-$0.706 ($-$0.742 to $-$0.674)\\
 & Frameworks & 19{,}036 & 0.29 (0.24--0.35) & $-$0.414 ($-$0.457 to $-$0.372) & 0.39 & $-$14 & 0.71 (0.45--1.11) & 0.60 (0.40--0.89) & 0.70 (0.44--1.11) & 0.603 (0.077 to 1.128) & $-$0.583 ($-$0.624 to $-$0.545)\\
$\geq$4 orbits, $\geq$3 elements & Prototypes & 16{,}615 & 0.28 (0.22--0.35) & $-$0.512 ($-$0.563 to $-$0.461) & 0.31 & $-$15 & 0.98 (0.57--1.66) & 0.80 (0.49--1.31) & 0.93 (0.53--1.62) & -- & --\\
 & Frameworks & 16{,}615 & 0.27 (0.22--0.33) & $-$0.417 ($-$0.460 to $-$0.374) & 0.38 & $-$4 & 0.62 (0.38--1.01) & 0.52 (0.34--0.81) & 0.62 (0.37--1.03) & -- & --\\
All materials & Prototypes & 22{,}999 & 0.38 (0.32--0.45) & $-$0.491 ($-$0.539 to $-$0.442) & 0.32 & $-$82 & 1.64 (1.14--2.36) & 1.36 (0.97--1.91) & 1.75 (1.20--2.56) & 1.069 (0.518 to 1.620) & $-$0.703 ($-$0.742 to $-$0.671)\\
 & Frameworks & 22{,}999 & 0.34 (0.29--0.40) & $-$0.420 ($-$0.461 to $-$0.379) & 0.38 & $-$60 & 1.00 (0.71--1.42) & 0.88 (0.64--1.22) & 1.07 (0.74--1.53) & 0.433 (0.001 to 0.865) & $-$0.592 ($-$0.638 to $-$0.550)\\
1--2 elements & Prototypes & 3{,}963 & 1.24 (0.80--1.94) & $-$0.186 ($-$0.394 to 0.023) & 0.65 & $-$6 & 3.28 (1.60--6.72) & 4.36 (2.25--8.47) & 3.76 (1.87--7.57) & -- & --\\
 & Frameworks & 3{,}963 & 0.50 (0.31--0.80) & $-$0.508 ($-$0.696 to $-$0.320) & 0.31 & $-$29 & 2.65 (1.23--5.69) & 3.71 (1.81--7.59) & 2.83 (1.35--5.95) & -- & --\\
\bottomrule\end{tabular}}
\end{table}

\begin{table}[p]\centering\scriptsize
\caption{The use law for compounds of three or more elements with finer and continuous controls for complexity (Supplementary Note~\ref{note:mech}). Main grid: the 40 cells of the main text (ten classes of orbit count by four of element count); covariates: $\ln\norb$, the logarithm of the number of atoms in the primitive cell, $\ln(1+I_G)$, with $I_G$ the structural information content in bits per cell, and the number of elements, inside the cells; exact counts: cells of exact orbit counts up to 24 (then 25--30, 31--40, 41--60 and more) by exact element counts up to six or more, with experience counted in these cells, and with $\ln n_\mathrm{atoms}$ and $\ln(1+I_G)$ as covariates in the second variant; information content: cells formed by the deciles of $I_G$ by the four element classes. Cells with at least 30 materials from 1960; standard errors clustered by publication. Column 4: factor by which a tenfold increase of the count multiplies the odds of a new label (model with cells and $\ln(1+E)$, no term in time); columns 5--6: odds of novelty in 2010--2016 relative to the 1960s and to the 1970s in the model with cells and decades instead of experience; columns 7--8: the same odds with both experience and decades; column 9: the factor fitted to records in which the labels of each cell are in random order over the cell's dates (mean of 20 orders); column 10: the observed slope of $\ln(1+E)$ as a percentage of that random one. 95\% intervals in parentheses. $^\S$, one cell in which every material or none founds a prototype makes its own indicator diverge, so that the fit is flagged as not converged; refitted with a quasi-Newton method, the coefficients reported are unchanged.}\label{tab:complexity}
\resizebox{\textwidth}{!}{\begin{tabular}{lrrllllllr}\toprule
Cells & $n$ cells & Materials & \shortstack{Factor per\\tenfold count} & \shortstack{OR 2010--16/1960s,\\decades} & \shortstack{OR 2010--16/1970s,\\decades} & \shortstack{OR 2010--16/1960s,\\both} & \shortstack{OR 2010--16/1970s,\\both} & \shortstack{Factor,\\random} & \shortstack{Observed/\\random (\%)}\\\midrule
\multicolumn{10}{l}{\emph{Materials Project record, prototypes}}\\
Main grid & 21 & 38{,}538 & 0.39 (0.36--0.43) & 0.31 (0.27--0.37) & 0.42 (0.37--0.47) & 1.32 (0.84--2.07) & 1.13 (0.84--1.52) & 0.21 & 60\\
Main grid, covariates & 21 & 38{,}538 & 0.39 (0.35--0.43) & 0.32 (0.27--0.37) & 0.41 (0.36--0.46) & 1.40 (0.89--2.20) & 1.14 (0.84--1.54) & 0.21 & 60\\
Exact counts & 92 & 38{,}435 & 0.38 (0.35--0.42) & 0.31 (0.26--0.36) & 0.41 (0.37--0.47) & 1.36 (0.86--2.13) & 1.17 (0.87--1.58) & 0.20 & 60\\
Exact counts, covariates & 92 & 38{,}435 & 0.38 (0.35--0.42) & 0.31 (0.27--0.37) & 0.41 (0.36--0.46) & 1.44 (0.92--2.25) & 1.18 (0.88--1.58) & 0.20 & 60\\
Information content & 26 & 38{,}500 & 0.44 (0.40--0.48) & 0.40 (0.34--0.47) & 0.44 (0.39--0.49) & 1.59 (1.03--2.48) & 1.12 (0.84--1.51) & 0.21 & 53\\
\addlinespace
\multicolumn{10}{l}{\emph{Materials Project record, frameworks}}\\
Main grid & 21 & 38{,}538 & 0.44 (0.41--0.48) & 0.31 (0.27--0.36) & 0.43 (0.38--0.49) & 0.89 (0.61--1.30) & 0.89 (0.68--1.16) & 0.26 & 61\\
Main grid, covariates & 21 & 38{,}538 & 0.43 (0.40--0.47) & 0.32 (0.27--0.37) & 0.41 (0.36--0.46) & 1.02 (0.69--1.50) & 0.92 (0.70--1.21) & 0.26 & 62\\
Exact counts & 92 & 38{,}435 & 0.43 (0.40--0.47) & 0.31 (0.26--0.35) & 0.42 (0.37--0.48) & 0.86 (0.59--1.25) & 0.88 (0.67--1.14) & 0.25 & 61\\
Exact counts, covariates & 92 & 38{,}435 & 0.43 (0.40--0.47) & 0.32 (0.27--0.37) & 0.41 (0.36--0.46) & 0.94 (0.64--1.37) & 0.88 (0.67--1.14) & 0.26 & 62\\
Information content & 26 & 38{,}500 & 0.44 (0.40--0.48) & 0.34 (0.29--0.40) & 0.42 (0.37--0.47) & 1.18 (0.80--1.73) & 0.99 (0.75--1.29) & 0.26 & 61\\
\addlinespace
\multicolumn{10}{l}{\emph{COD record to 2016, prototypes}}\\
Main grid & 21 & 19{,}036 & 0.31 (0.28--0.35) & 0.29 (0.23--0.35) & 0.35 (0.30--0.40) & 0.98 (0.60--1.59) & 0.85 (0.60--1.21) & 0.20 & 72\\
Main grid, covariates & 21 & 19{,}036 & 0.30 (0.27--0.34) & 0.28 (0.23--0.34) & 0.34 (0.29--0.39) & 1.08 (0.66--1.78) & 0.90 (0.63--1.28) & 0.20 & 74\\
Exact counts$^\S$ & 79 & 18{,}801 & 0.30 (0.26--0.33) & 0.28 (0.23--0.34) & 0.34 (0.29--0.40) & 1.10 (0.69--1.77) & 0.93 (0.67--1.31) & 0.19 & 74\\
Exact counts, covariates$^\S$ & 79 & 18{,}801 & 0.29 (0.26--0.33) & 0.28 (0.23--0.34) & 0.33 (0.29--0.39) & 1.17 (0.72--1.90) & 0.96 (0.68--1.35) & 0.19 & 73\\
Information content & 27 & 19{,}020 & 0.35 (0.31--0.40) & 0.36 (0.29--0.44) & 0.37 (0.32--0.44) & 1.04 (0.61--1.78) & 0.80 (0.56--1.15) & 0.20 & 66\\
\addlinespace
\multicolumn{10}{l}{\emph{COD record to 2016, frameworks}}\\
Main grid & 21 & 19{,}036 & 0.39 (0.35--0.42) & 0.29 (0.24--0.35) & 0.41 (0.36--0.48) & 0.71 (0.45--1.11) & 0.79 (0.57--1.09) & 0.26 & 71\\
Main grid, covariates & 21 & 19{,}036 & 0.35 (0.32--0.39) & 0.27 (0.22--0.33) & 0.37 (0.32--0.43) & 0.89 (0.56--1.41) & 0.88 (0.63--1.22) & 0.26 & 78\\
Exact counts & 79 & 18{,}801 & 0.35 (0.32--0.39) & 0.27 (0.22--0.33) & 0.38 (0.33--0.44) & 0.85 (0.54--1.31) & 0.88 (0.64--1.21) & 0.25 & 75\\
Exact counts, covariates & 79 & 18{,}801 & 0.34 (0.31--0.38) & 0.27 (0.22--0.32) & 0.36 (0.31--0.42) & 0.92 (0.58--1.45) & 0.89 (0.64--1.24) & 0.25 & 76\\
Information content & 27 & 19{,}020 & 0.37 (0.34--0.42) & 0.30 (0.25--0.37) & 0.39 (0.34--0.45) & 0.71 (0.44--1.15) & 0.72 (0.52--1.01) & 0.25 & 72\\
\bottomrule\end{tabular}}
\end{table}

\begin{table}[p]\centering\scriptsize
\caption{A placebo count. The experience of each material, the number of materials reported before its year in its own cell, is replaced by the number reported before its year in the cell that a random permutation of the cells with at least 30 materials from 1960 assigns to its own (50 permutations; a permutation leaves on average one cell with its own count, which can only favour the placebo). Models with cell indicators and $\ln(1+E)$, fitted to the materials from 1960. Column 3: coefficient of $\ln(1+E)$ with the true count; column 4: coefficient with the placebo count (mean and 95\% range over the permutations); column 5: AIC of the placebo model minus that of the true model (mean and 95\% range); column 6: percentage of permutations in which the placebo fits better.}\label{tab:placebo}
\begin{tabular}{llrlrr}\toprule
Materials & Labels & True coefficient & Placebo coefficient & $\Delta$AIC & Placebo better (\%)\\\midrule
\multicolumn{6}{l}{\emph{Materials Project record to 2016}}\\
$\geq$3 elements & Prototypes & $-$0.406 & $-$0.329 ($-$0.371 to $-$0.270) & 140 (50--223) & 0\\
$\geq$3 elements & Frameworks & $-$0.355 & $-$0.309 ($-$0.341 to $-$0.268) & 82 (36--149) & 0\\
All materials & Prototypes & $-$0.372 & $-$0.250 ($-$0.294 to $-$0.199) & 340 (241--437) & 0\\
All materials & Frameworks & $-$0.344 & $-$0.251 ($-$0.282 to $-$0.211) & 254 (183--327) & 0\\
\addlinespace
\multicolumn{6}{l}{\emph{COD record to 2016}}\\
$\geq$3 elements & Prototypes & $-$0.510 & $-$0.416 ($-$0.466 to $-$0.368) & 86 (33--130) & 0\\
$\geq$3 elements & Frameworks & $-$0.414 & $-$0.372 ($-$0.405 to $-$0.344) & 46 (15--79) & 0\\
All materials & Prototypes & $-$0.491 & $-$0.358 ($-$0.403 to $-$0.314) & 217 (115--296) & 0\\
All materials & Frameworks & $-$0.420 & $-$0.344 ($-$0.384 to $-$0.306) & 148 (51--220) & 0\\
\addlinespace
\multicolumn{6}{l}{\emph{COD record to 2024}}\\
$\geq$3 elements & Prototypes & $-$0.490 & $-$0.401 ($-$0.446 to $-$0.357) & 99 (52--148) & 0\\
$\geq$3 elements & Frameworks & $-$0.414 & $-$0.369 ($-$0.404 to $-$0.344) & 64 (29--102) & 0\\
All materials & Prototypes & $-$0.471 & $-$0.344 ($-$0.388 to $-$0.301) & 239 (126--320) & 0\\
All materials & Frameworks & $-$0.419 & $-$0.341 ($-$0.383 to $-$0.302) & 182 (80--263) & 0\\
\addlinespace
\multicolumn{6}{l}{\emph{Both records merged, to 2024}}\\
$\geq$3 elements & Prototypes & $-$0.410 & $-$0.325 ($-$0.369 to $-$0.269) & 190 (90--284) & 0\\
$\geq$3 elements & Frameworks & $-$0.350 & $-$0.305 ($-$0.336 to $-$0.268) & 104 (51--178) & 0\\
All materials & Prototypes & $-$0.377 & $-$0.245 ($-$0.293 to $-$0.196) & 425 (314--541) & 0\\
All materials & Frameworks & $-$0.340 & $-$0.246 ($-$0.281 to $-$0.203) & 308 (223--389) & 0\\
\bottomrule\end{tabular}
\end{table}

\begin{table}[p]\centering\scriptsize
\caption{Models of the same cells out of sample. Each model is fitted to the materials from 1960 to the cut-off and applied to the materials of the window, given the cell of each material: cells, cell indicators only; decades, cell and decade indicators, the materials of the window taking the indicator of the last decade of the training record (a decade with fewer than five years up to the cut-off being joined to the one before, so that at the cut-off 1970 this model equals the cells alone); use, cell indicators and $\ln(1+E)$ (the use law); use and decades, both; persistence, each cell's novelty rate over the ten years before the cut-off, pooled with the cell's whole earlier record with the weight of ten materials. Columns 7--11: number of new labels observed divided by the number forecast. Column 12: mean log-loss per material of the use law; columns 13--16: log-loss of the other models relative to it (\%; positive, worse than the law). COD: the COD record (to 2024 for the cut-off 2016); merged: the two records merged to 2024.}\label{tab:oos}
\resizebox{\textwidth}{!}{\begin{tabular}{lrllrrrrrrrrrrrr}\toprule
Record & Cut-off & Window & Labels & $m$ & Observed & Cells & Decades & Use & \shortstack{Use and\\decades} & Persistence & \shortstack{Log-loss,\\use} & \shortstack{Cells\\(\%)} & \shortstack{Decades\\(\%)} & \shortstack{Use and\\decades (\%)} & \shortstack{Persistence\\(\%)}\\\midrule
MP & 1970 & 1971--1980 & Prototypes & 7{,}225 & 2{,}423 & 0.88 & 0.88 & 1.07 & 1.07 & 0.88 & 0.5040 & $+$1.7 & $+$1.7 & 0.0 & $+$1.7\\
MP & 1970 & 1971--1980 & Frameworks & 7{,}225 & 1{,}365 & 0.73 & 0.73 & 0.95 & 0.95 & 0.73 & 0.4490 & $+$4.9 & $+$4.9 & 0.0 & $+$5.1\\
MP & 1980 & 1981--1990 & Prototypes & 8{,}276 & 2{,}678 & 0.83 & 0.85 & 0.94 & 0.95 & 0.85 & 0.4879 & $+$2.8 & $+$2.1 & $-$0.1 & $+$1.2\\
MP & 1980 & 1981--1990 & Frameworks & 8{,}276 & 1{,}469 & 0.75 & 0.82 & 1.03 & 1.02 & 0.83 & 0.4238 & $+$2.9 & $+$1.7 & 0.0 & $+$1.2\\
MP & 1990 & 1991--2000 & Prototypes & 9{,}155 & 3{,}377 & 0.84 & 0.90 & 0.98 & 1.01 & 0.90 & 0.5485 & $+$2.9 & $+$1.5 & $-$0.2 & $+$1.7\\
MP & 1990 & 1991--2000 & Frameworks & 9{,}155 & 1{,}780 & 0.79 & 0.90 & 1.08 & 1.08 & 0.90 & 0.4678 & $+$1.9 & $+$0.9 & 0.0 & $+$0.8\\
MP & 2000 & 2001--2010 & Prototypes & 9{,}800 & 3{,}690 & 0.82 & 0.89 & 0.97 & 1.01 & 0.90 & 0.5608 & $+$3.5 & $+$1.8 & $-$0.6 & $+$0.1\\
MP & 2000 & 2001--2010 & Frameworks & 9{,}800 & 1{,}777 & 0.75 & 0.84 & 0.99 & 1.02 & 0.86 & 0.4538 & $+$2.8 & $+$1.5 & $-$0.2 & $+$0.2\\
\addlinespace
COD & 1970 & 1971--1980 & Prototypes & 3{,}359 & 1{,}633 & 0.91 & 0.91 & 0.98 & 0.98 & 0.92 & 0.7291 & $+$0.9 & $+$0.9 & 0.0 & $+$1.0\\
COD & 1970 & 1971--1980 & Frameworks & 3{,}359 & 1{,}047 & 0.78 & 0.78 & 0.92 & 0.92 & 0.78 & 0.7560 & $+$3.1 & $+$3.1 & 0.0 & $+$3.0\\
COD & 1980 & 1981--1990 & Prototypes & 3{,}372 & 1{,}511 & 0.85 & 0.86 & 0.93 & 0.95 & 0.86 & 0.5230 & $+$2.9 & $+$2.3 & $-$0.3 & $+$3.3\\
COD & 1980 & 1981--1990 & Frameworks & 3{,}372 & 933 & 0.78 & 0.82 & 1.02 & 1.03 & 0.83 & 0.5275 & $+$3.0 & $+$1.7 & $+$0.1 & $+$1.8\\
COD & 1990 & 1991--2000 & Prototypes & 4{,}245 & 1{,}937 & 0.81 & 0.88 & 0.94 & 0.94 & 0.87 & 0.5917 & $+$5.3 & $+$2.5 & 0.0 & $+$3.0\\
COD & 1990 & 1991--2000 & Frameworks & 4{,}245 & 1{,}161 & 0.77 & 0.88 & 1.01 & 1.00 & 0.86 & 0.5598 & $+$3.4 & $+$1.2 & 0.0 & $+$2.1\\
COD & 2000 & 2001--2010 & Prototypes & 6{,}381 & 2{,}812 & 0.79 & 0.88 & 0.96 & 0.99 & 0.89 & 0.5760 & $+$6.0 & $+$2.0 & $-$0.2 & $+$0.9\\
COD & 2000 & 2001--2010 & Frameworks & 6{,}381 & 1{,}515 & 0.69 & 0.80 & 0.93 & 0.93 & 0.80 & 0.5193 & $+$5.6 & $+$1.9 & 0.0 & $+$1.2\\
\addlinespace
COD & 2016 & 2017--2024 & Prototypes & 1{,}957 & 1{,}013 & 0.89 & 0.98 & 1.06 & 1.03 & 0.96 & 0.6270 & $+$1.6 & $+$0.8 & $-$0.4 & $+$0.3\\
COD & 2016 & 2017--2024 & Frameworks & 1{,}957 & 477 & 0.74 & 0.90 & 1.00 & 0.95 & 0.88 & 0.5493 & $+$3.4 & $+$1.4 & $+$0.1 & $+$1.1\\
\addlinespace
Merged & 2016 & 2017--2024 & Prototypes & 1{,}875 & 886 & 0.88 & 0.99 & 1.02 & 1.06 & 0.99 & 0.6265 & $+$1.6 & $+$0.9 & $-$0.6 & $+$0.1\\
Merged & 2016 & 2017--2024 & Frameworks & 1{,}875 & 368 & 0.76 & 0.96 & 1.00 & 1.06 & 0.94 & 0.4929 & $+$2.3 & $+$0.8 & $-$0.3 & $+$0.2\\
\bottomrule\end{tabular}}
\end{table}

\begin{table}[p]\centering\scriptsize
\caption{Forecasts that allow an open-ended reservoir or a growing one, and forecasts within cells: number of new labels among the materials of the ten years after the cut-off (for the rows marked to 2024, among the materials of 2017--2024) divided by the number forecast. PY, the posterior expectation under the two-parameter Poisson--Dirichlet (Pitman--Yor) process with discount $\sigma$ and concentration $\theta$ fitted by maximum likelihood to the record up to the cut-off; Heaps, extrapolation of a power law $S\propto n^{b}$ fitted to the number of labels $S$ against the number of materials $n$ at the ends of the twenty years before the cut-off; P10, persistence of the novelty rate of the preceding ten years; cells, Chao1 and PY applied within each of the 40 cells of the grid with the number of materials that the cell receives and summed. The last two columns repeat the PY and P10 forecasts on 20 random orders of the record (mean and 95\% range).}\label{tab:open}
\resizebox{\textwidth}{!}{\begin{tabular}{lrrrrrrrrrrrrrcr}\toprule
Record & Cut-off & $n$ & $m$ & Observed & Chao1 & PY & $\sigma$ & $\theta$ & Heaps & $b$ & P10 & \shortstack{Chao1,\\cells} & \shortstack{PY,\\cells} & \shortstack{PY, random\\order} & \shortstack{P10, random\\order}\\\midrule
\multicolumn{16}{l}{\emph{Prototypes}}\\
MP & 1960 & 4{,}054 & 5{,}939 & 1{,}475 & 1.60 & 1.39 & 0.63 & 63 & 0.87 & 0.92 & 0.84 & 1.30 & 1.14 & 0.98 (0.95--1.00) & 0.81\\
MP & 1965 & 6{,}592 & 6{,}744 & 2{,}028 & 1.97 & 1.85 & 0.64 & 61 & 1.36 & 0.84 & 1.28 & 1.32 & 1.23 & 0.98 (0.96--1.00) & 0.81\\
MP & 1970 & 9{,}993 & 7{,}225 & 2{,}423 & 2.06 & 1.96 & 0.66 & 79 & 1.56 & 0.82 & 1.35 & 1.31 & 1.23 & 0.98 (0.93--1.02) & 0.82\\
MP & 1975 & 13{,}336 & 8{,}032 & 2{,}679 & 1.91 & 1.82 & 0.66 & 109 & 1.37 & 0.87 & 1.11 & 1.28 & 1.21 & 0.98 (0.94--1.01) & 0.83\\
MP & 1980 & 17{,}218 & 8{,}276 & 2{,}678 & 1.75 & 1.67 & 0.66 & 162 & 1.10 & 0.98 & 0.96 & 1.22 & 1.17 & 0.99 (0.96--1.04) & 0.87\\
MP & 1985 & 21{,}368 & 8{,}819 & 2{,}949 & 1.74 & 1.67 & 0.67 & 200 & 0.97 & 1.10 & 1.00 & 1.21 & 1.17 & 0.98 (0.94--1.02) & 0.87\\
MP & 1990 & 25{,}494 & 9{,}155 & 3{,}377 & 1.89 & 1.82 & 0.67 & 253 & 1.05 & 1.11 & 1.14 & 1.22 & 1.18 & 0.97 (0.93--1.01) & 0.87\\
MP & 1995 & 30{,}187 & 9{,}475 & 3{,}648 & 1.92 & 1.86 & 0.66 & 328 & 1.12 & 1.08 & 1.15 & 1.21 & 1.18 & 0.97 (0.95--1.00) & 0.88\\
MP & 2000 & 34{,}649 & 9{,}800 & 3{,}690 & 1.81 & 1.75 & 0.66 & 425 & 1.05 & 1.09 & 1.02 & 1.19 & 1.16 & 0.98 (0.93--1.00) & 0.90\\
\addlinespace
COD & 1960 & 2{,}073 & 2{,}666 & 864 & 1.50 & 1.44 & 0.67 & 35 & 1.08 & 0.86 & 0.98 & 1.48 & 1.53 & 0.98 (0.94--1.03) & 0.86\\
COD & 1965 & 3{,}414 & 2{,}854 & 1{,}246 & 2.23 & 2.14 & 0.69 & 30 & 1.82 & 0.80 & 1.63 & 1.48 & 1.48 & 0.98 (0.92--1.02) & 0.85\\
COD & 1970 & 4{,}739 & 3{,}359 & 1{,}633 & 2.21 & 2.12 & 0.71 & 43 & 1.78 & 0.83 & 1.50 & 1.36 & 1.39 & 0.98 (0.95--1.04) & 0.85\\
COD & 1975 & 6{,}268 & 3{,}428 & 1{,}619 & 1.90 & 1.83 & 0.72 & 66 & 1.35 & 0.95 & 1.08 & 1.23 & 1.27 & 0.98 (0.94--1.02) & 0.88\\
COD & 1980 & 8{,}098 & 3{,}372 & 1{,}511 & 1.62 & 1.57 & 0.72 & 107 & 0.99 & 1.11 & 0.92 & 1.13 & 1.13 & 0.98 (0.94--1.01) & 0.88\\
COD & 1985 & 9{,}696 & 3{,}756 & 1{,}741 & 1.63 & 1.59 & 0.73 & 130 & 0.86 & 1.26 & 0.98 & 1.13 & 1.12 & 0.98 (0.94--1.02) & 0.89\\
COD & 1990 & 11{,}470 & 4{,}245 & 1{,}937 & 1.58 & 1.53 & 0.72 & 172 & 0.87 & 1.21 & 1.02 & 1.09 & 1.08 & 0.99 (0.95--1.02) & 0.91\\
COD & 1995 & 13{,}452 & 6{,}489 & 2{,}741 & 1.46 & 1.41 & 0.72 & 223 & 0.85 & 1.14 & 0.91 & 1.04 & 1.02 & 0.99 (0.96--1.02) & 0.90\\
COD & 2000 & 15{,}715 & 6{,}381 & 2{,}812 & 1.52 & 1.47 & 0.71 & 315 & 0.93 & 1.09 & 0.97 & 1.08 & 1.06 & 0.98 (0.95--1.02) & 0.90\\
\addlinespace
COD (to 2024) & 2016 & 24{,}962 & 1{,}957 & 1{,}013 & 1.66 & 1.63 & 0.69 & 624 & 1.14 & 1.04 & 1.04 & 1.15 & 1.14 & 0.98 (0.92--1.05) & 0.94\\
Merged (to 2024) & 2016 & 53{,}767 & 1{,}875 & 886 & 1.91 & 1.88 & 0.68 & 747 & 1.14 & 1.16 & 1.18 & 1.16 & 1.15 & 0.97 (0.89--1.03) & 0.94\\
\addlinespace
\multicolumn{16}{l}{\emph{Frameworks}}\\
MP & 1960 & 4{,}054 & 5{,}939 & 1{,}027 & 1.61 & 1.36 & 0.54 & 75 & 0.85 & 0.83 & 0.78 & 1.08 & 0.93 & 0.97 (0.91--1.02) & 0.72\\
MP & 1965 & 6{,}592 & 6{,}744 & 1{,}264 & 1.86 & 1.68 & 0.55 & 73 & 1.24 & 0.75 & 1.11 & 1.12 & 0.95 & 0.97 (0.90--1.04) & 0.73\\
MP & 1970 & 9{,}993 & 7{,}225 & 1{,}365 & 1.84 & 1.71 & 0.56 & 93 & 1.37 & 0.71 & 1.09 & 1.02 & 0.93 & 0.97 (0.92--1.03) & 0.74\\
MP & 1975 & 13{,}336 & 8{,}032 & 1{,}465 & 1.84 & 1.71 & 0.54 & 131 & 1.28 & 0.74 & 0.97 & 1.02 & 0.96 & 0.98 (0.93--1.01) & 0.77\\
MP & 1980 & 17{,}218 & 8{,}276 & 1{,}469 & 1.82 & 1.69 & 0.53 & 177 & 1.10 & 0.83 & 0.94 & 1.00 & 0.95 & 0.97 (0.91--1.01) & 0.80\\
MP & 1985 & 21{,}368 & 8{,}819 & 1{,}625 & 1.88 & 1.77 & 0.53 & 203 & 1.05 & 0.91 & 1.01 & 1.02 & 0.98 & 0.97 (0.94--1.02) & 0.82\\
MP & 1990 & 25{,}494 & 9{,}155 & 1{,}780 & 2.00 & 1.88 & 0.53 & 238 & 1.12 & 0.91 & 1.10 & 1.02 & 0.98 & 0.97 (0.92--1.00) & 0.84\\
MP & 1995 & 30{,}187 & 9{,}475 & 1{,}814 & 1.90 & 1.83 & 0.54 & 263 & 1.10 & 0.91 & 1.04 & 1.02 & 0.97 & 0.97 (0.91--1.02) & 0.86\\
MP & 2000 & 34{,}649 & 9{,}800 & 1{,}777 & 1.77 & 1.71 & 0.54 & 301 & 1.00 & 0.94 & 0.93 & 0.99 & 0.95 & 0.96 (0.91--1.00) & 0.86\\
\addlinespace
COD & 1960 & 2{,}073 & 2{,}666 & 675 & 1.56 & 1.43 & 0.59 & 49 & 1.07 & 0.79 & 0.93 & 1.22 & 1.30 & 0.99 (0.93--1.04) & 0.77\\
COD & 1965 & 3{,}414 & 2{,}854 & 874 & 2.04 & 1.91 & 0.62 & 39 & 1.64 & 0.73 & 1.39 & 1.13 & 1.07 & 0.98 (0.92--1.04) & 0.78\\
COD & 1970 & 4{,}739 & 3{,}359 & 1{,}047 & 1.98 & 1.85 & 0.62 & 59 & 1.53 & 0.76 & 1.23 & 1.08 & 1.12 & 0.97 (0.91--1.03) & 0.78\\
COD & 1975 & 6{,}268 & 3{,}428 & 1{,}006 & 1.83 & 1.70 & 0.61 & 91 & 1.22 & 0.85 & 0.96 & 1.00 & 1.00 & 0.98 (0.90--1.04) & 0.82\\
COD & 1980 & 8{,}098 & 3{,}372 & 933 & 1.64 & 1.55 & 0.60 & 133 & 0.97 & 0.96 & 0.89 & 0.94 & 0.91 & 0.99 (0.92--1.04) & 0.85\\
COD & 1985 & 9{,}696 & 3{,}756 & 1{,}079 & 1.72 & 1.64 & 0.60 & 153 & 0.92 & 1.06 & 0.98 & 0.97 & 0.95 & 0.99 (0.94--1.04) & 0.87\\
COD & 1990 & 11{,}470 & 4{,}245 & 1{,}161 & 1.64 & 1.57 & 0.59 & 188 & 0.93 & 1.01 & 0.99 & 0.92 & 0.91 & 0.98 (0.93--1.03) & 0.86\\
COD & 1995 & 13{,}452 & 6{,}489 & 1{,}549 & 1.46 & 1.40 & 0.59 & 216 & 0.84 & 0.98 & 0.83 & 0.85 & 0.82 & 0.98 (0.94--1.01) & 0.85\\
COD & 2000 & 15{,}715 & 6{,}381 & 1{,}515 & 1.47 & 1.41 & 0.58 & 264 & 0.87 & 0.96 & 0.87 & 0.86 & 0.84 & 0.99 (0.93--1.04) & 0.87\\
\addlinespace
COD (to 2024) & 2016 & 24{,}962 & 1{,}957 & 477 & 1.49 & 1.46 & 0.58 & 375 & 1.04 & 0.87 & 0.94 & 0.86 & 0.85 & 0.96 (0.89--1.03) & 0.92\\
Merged (to 2024) & 2016 & 53{,}767 & 1{,}875 & 368 & 1.76 & 1.71 & 0.55 & 461 & 1.03 & 0.97 & 1.07 & 0.90 & 0.89 & 0.98 (0.89--1.08) & 0.95\\
\bottomrule\end{tabular}}
\end{table}

\begin{table}[p]\centering\scriptsize
\caption{Forecasts of the number of new labels among the materials of the ten years after the cut-off: number observed divided by number forecast. $n$, materials up to the cut-off; $m$, materials forecast. iChao1, improved Chao1; sGT, smoothed Good--Toulmin; GT, Good--Turing; P5, P10, P20, persistence of the novelty rate of the preceding 5, 10 and 20 years. Controls: 95\% range of the same ratio over 100 random orders of the record (random) and 100 orders that are random within the cells of the grid (within cells). Ten-year forecasts are made at cut-offs up to 2000, the last whose window ends by 2014, before the two incomplete years of the record.}\label{tab:backtest}
\resizebox{\textwidth}{!}{\begin{tabular}{rrrrrrrrrrrcccc}\toprule
Cut-off & $n$ & $m$ & Observed & Chao1 & iChao1 & sGT & GT & P5 & P10 & P20 & \shortstack{Chao1,\\random} & \shortstack{Chao1,\\within cells} & \shortstack{P10,\\random} & \shortstack{P10,\\within cells}\\\midrule
\multicolumn{15}{l}{\emph{Prototypes}}\\
1960 & 4{,}054 & 5{,}939 & 1{,}475 & 1.60 & 1.54 & 1.52 & 1.17 & 0.89 & 0.84 & 0.82 & 0.98--1.10 & 1.40--1.59 & 0.77--0.84 & 0.93--1.05\\
1965 & 6{,}592 & 6{,}744 & 2{,}028 & 1.97 & 1.93 & 1.90 & 1.62 & 1.42 & 1.28 & 1.18 & 0.98--1.06 & 1.71--1.87 & 0.78--0.84 & 1.18--1.28\\
1970 & 9{,}993 & 7{,}225 & 2{,}423 & 2.06 & 2.03 & 2.03 & 1.80 & 1.21 & 1.35 & 1.28 & 0.97--1.05 & 1.62--1.78 & 0.78--0.85 & 1.08--1.17\\
1975 & 13{,}336 & 8{,}032 & 2{,}679 & 1.91 & 1.88 & 1.89 & 1.70 & 1.02 & 1.11 & 1.21 & 0.96--1.05 & 1.50--1.63 & 0.79--0.87 & 0.94--1.00\\
1980 & 17{,}218 & 8{,}276 & 2{,}678 & 1.75 & 1.73 & 1.74 & 1.58 & 0.94 & 0.96 & 1.09 & 0.97--1.05 & 1.42--1.51 & 0.82--0.89 & 0.90--0.95\\
1985 & 21{,}368 & 8{,}819 & 2{,}949 & 1.74 & 1.72 & 1.73 & 1.60 & 1.03 & 1.00 & 1.05 & 0.97--1.04 & 1.42--1.50 & 0.84--0.91 & 0.93--0.98\\
1990 & 25{,}494 & 9{,}155 & 3{,}377 & 1.89 & 1.87 & 1.88 & 1.76 & 1.14 & 1.14 & 1.12 & 0.97--1.04 & 1.51--1.61 & 0.84--0.92 & 1.01--1.09\\
1995 & 30{,}187 & 9{,}475 & 3{,}648 & 1.92 & 1.91 & 1.91 & 1.81 & 1.12 & 1.15 & 1.15 & 0.97--1.04 & 1.54--1.65 & 0.85--0.92 & 1.04--1.11\\
2000 & 34{,}649 & 9{,}800 & 3{,}690 & 1.81 & 1.80 & 1.80 & 1.71 & 0.95 & 1.02 & 1.08 & 0.97--1.05 & 1.49--1.57 & 0.86--0.94 & 0.95--1.02\\
\addlinespace
\multicolumn{15}{l}{\emph{Frameworks}}\\
1960 & 4{,}054 & 5{,}939 & 1{,}027 & 1.61 & 1.53 & 1.51 & 1.11 & 0.86 & 0.78 & 0.74 & 0.96--1.15 & 1.35--1.59 & 0.68--0.76 & 0.82--0.94\\
1965 & 6{,}592 & 6{,}744 & 1{,}264 & 1.86 & 1.80 & 1.78 & 1.45 & 1.23 & 1.11 & 0.98 & 0.98--1.14 & 1.58--1.84 & 0.68--0.78 & 1.02--1.14\\
1970 & 9{,}993 & 7{,}225 & 1{,}365 & 1.84 & 1.80 & 1.79 & 1.54 & 1.00 & 1.09 & 1.02 & 0.96--1.09 & 1.48--1.69 & 0.70--0.79 & 0.92--1.04\\
1975 & 13{,}336 & 8{,}032 & 1{,}465 & 1.84 & 1.80 & 1.81 & 1.57 & 0.98 & 0.97 & 1.01 & 0.97--1.07 & 1.40--1.55 & 0.73--0.82 & 0.80--0.89\\
1980 & 17{,}218 & 8{,}276 & 1{,}469 & 1.82 & 1.78 & 1.80 & 1.58 & 0.93 & 0.94 & 0.98 & 0.96--1.09 & 1.32--1.46 & 0.75--0.87 & 0.79--0.88\\
1985 & 21{,}368 & 8{,}819 & 1{,}625 & 1.88 & 1.85 & 1.87 & 1.68 & 1.06 & 1.01 & 1.00 & 0.94--1.08 & 1.29--1.45 & 0.76--0.88 & 0.81--0.92\\
1990 & 25{,}494 & 9{,}155 & 1{,}780 & 2.00 & 1.96 & 1.98 & 1.80 & 1.08 & 1.10 & 1.06 & 0.93--1.07 & 1.37--1.50 & 0.76--0.90 & 0.89--0.99\\
1995 & 30{,}187 & 9{,}475 & 1{,}814 & 1.90 & 1.88 & 1.89 & 1.75 & 1.02 & 1.04 & 1.04 & 0.94--1.06 & 1.38--1.53 & 0.79--0.91 & 0.90--1.02\\
2000 & 34{,}649 & 9{,}800 & 1{,}777 & 1.77 & 1.75 & 1.76 & 1.65 & 0.90 & 0.93 & 0.97 & 0.94--1.05 & 1.31--1.45 & 0.80--0.94 & 0.85--0.95\\
\bottomrule\end{tabular}}
\end{table}

\begin{table}[p]\centering\scriptsize
\caption{Forecasts of the number of new labels among all materials after the cut-off, to 2016: number observed divided by number forecast. $n$, materials up to the cut-off; $m$, materials forecast. iChao1, improved Chao1; sGT, smoothed Good--Toulmin; GT, Good--Turing; P5, P10, P20, persistence of the novelty rate of the preceding 5, 10 and 20 years. Controls: 95\% range of the same ratio over 100 random orders of the record (random) and 100 orders that are random within the cells of the grid (within cells).}\label{tab:backtestall}
\resizebox{\textwidth}{!}{\begin{tabular}{rrrrrrrrrrrcccc}\toprule
Cut-off & $n$ & $m$ & Observed & Chao1 & iChao1 & sGT & GT & P5 & P10 & P20 & \shortstack{Chao1,\\random} & \shortstack{Chao1,\\within cells} & \shortstack{P10,\\random} & \shortstack{P10,\\within cells}\\\midrule
\multicolumn{15}{l}{\emph{Prototypes}}\\
1960 & 4{,}054 & 45{,}170 & 15{,}364 & 8.13 & 7.06 & 5.16 & 1.61 & 1.21 & 1.15 & 1.12 & 1.55--1.97 & 4.11--5.31 & 0.54--0.58 & 1.01--1.10\\
1965 & 6{,}592 & 42{,}632 & 14{,}828 & 5.17 & 4.68 & 3.74 & 1.88 & 1.65 & 1.48 & 1.36 & 1.28--1.51 & 3.24--4.06 & 0.58--0.61 & 1.13--1.22\\
1970 & 9{,}993 & 39{,}231 & 13{,}889 & 3.71 & 3.46 & 3.15 & 1.89 & 1.28 & 1.43 & 1.36 & 1.16--1.29 & 2.44--2.85 & 0.62--0.66 & 1.04--1.12\\
1975 & 13{,}336 & 35{,}888 & 12{,}800 & 2.96 & 2.80 & 2.68 & 1.81 & 1.09 & 1.19 & 1.29 & 1.08--1.20 & 2.03--2.26 & 0.67--0.71 & 0.93--0.97\\
1980 & 17{,}218 & 32{,}006 & 11{,}466 & 2.52 & 2.42 & 2.38 & 1.75 & 1.04 & 1.07 & 1.21 & 1.04--1.13 & 1.82--1.94 & 0.71--0.76 & 0.92--0.96\\
1985 & 21{,}368 & 27{,}856 & 10{,}121 & 2.24 & 2.17 & 2.15 & 1.74 & 1.12 & 1.09 & 1.14 & 1.01--1.08 & 1.70--1.80 & 0.75--0.80 & 0.96--1.00\\
1990 & 25{,}494 & 23{,}730 & 8{,}788 & 2.12 & 2.07 & 2.07 & 1.76 & 1.15 & 1.14 & 1.13 & 1.00--1.06 & 1.66--1.74 & 0.79--0.85 & 1.00--1.06\\
1995 & 30{,}187 & 19{,}037 & 7{,}172 & 2.00 & 1.97 & 1.97 & 1.77 & 1.09 & 1.13 & 1.13 & 0.99--1.05 & 1.59--1.68 & 0.81--0.88 & 1.00--1.06\\
2000 & 34{,}649 & 14{,}575 & 5{,}411 & 1.83 & 1.81 & 1.82 & 1.69 & 0.94 & 1.01 & 1.07 & 0.98--1.05 & 1.50--1.59 & 0.84--0.92 & 0.93--0.99\\
2005 & 39{,}662 & 9{,}562 & 3{,}524 & 1.73 & 1.72 & 1.72 & 1.64 & 0.98 & 0.96 & 1.02 & 0.97--1.04 & 1.42--1.50 & 0.86--0.94 & 0.90--0.95\\
2010 & 44{,}449 & 4{,}775 & 1{,}721 & 1.62 & 1.62 & 1.62 & 1.59 & 0.96 & 0.96 & 0.97 & 0.95--1.05 & 1.37--1.46 & 0.87--0.98 & 0.91--0.97\\
\addlinespace
\multicolumn{15}{l}{\emph{Frameworks}}\\
1960 & 4{,}054 & 45{,}170 & 8{,}179 & 7.06 & 6.09 & 4.68 & 1.16 & 0.90 & 0.82 & 0.77 & 1.81--2.51 & 3.59--4.92 & 0.41--0.45 & 0.67--0.74\\
1965 & 6{,}592 & 42{,}632 & 7{,}792 & 4.84 & 4.25 & 3.28 & 1.41 & 1.20 & 1.08 & 0.95 & 1.47--1.83 & 2.84--3.63 & 0.46--0.51 & 0.78--0.87\\
1970 & 9{,}993 & 39{,}231 & 7{,}152 & 3.47 & 3.11 & 2.60 & 1.49 & 0.97 & 1.05 & 0.98 & 1.25--1.43 & 2.15--2.56 & 0.51--0.56 & 0.75--0.81\\
1975 & 13{,}336 & 35{,}888 & 6{,}528 & 2.98 & 2.75 & 2.59 & 1.56 & 0.97 & 0.97 & 1.01 & 1.13--1.27 & 1.80--2.03 & 0.57--0.62 & 0.70--0.75\\
1980 & 17{,}218 & 32{,}006 & 5{,}787 & 2.64 & 2.47 & 2.45 & 1.61 & 0.95 & 0.96 & 1.00 & 1.05--1.19 & 1.60--1.82 & 0.62--0.70 & 0.71--0.79\\
1985 & 21{,}368 & 27{,}856 & 5{,}063 & 2.34 & 2.23 & 2.20 & 1.66 & 1.04 & 1.00 & 0.98 & 1.00--1.12 & 1.49--1.65 & 0.67--0.74 & 0.77--0.84\\
1990 & 25{,}494 & 23{,}730 & 4{,}318 & 2.18 & 2.10 & 2.10 & 1.69 & 1.01 & 1.03 & 1.00 & 0.98--1.10 & 1.44--1.59 & 0.71--0.81 & 0.82--0.90\\
1995 & 30{,}187 & 19{,}037 & 3{,}438 & 1.94 & 1.90 & 1.91 & 1.66 & 0.96 & 0.98 & 0.98 & 0.97--1.06 & 1.39--1.52 & 0.75--0.85 & 0.84--0.94\\
2000 & 34{,}649 & 14{,}575 & 2{,}538 & 1.76 & 1.74 & 1.74 & 1.58 & 0.86 & 0.90 & 0.93 & 0.96--1.06 & 1.31--1.45 & 0.78--0.90 & 0.82--0.92\\
2005 & 39{,}662 & 9{,}562 & 1{,}624 & 1.67 & 1.65 & 1.66 & 1.57 & 0.93 & 0.89 & 0.90 & 0.94--1.08 & 1.25--1.39 & 0.82--0.94 & 0.81--0.91\\
2010 & 44{,}449 & 4{,}775 & 761 & 1.54 & 1.53 & 1.54 & 1.49 & 0.88 & 0.88 & 0.85 & 0.93--1.07 & 1.17--1.38 & 0.84--1.00 & 0.81--0.96\\
\bottomrule\end{tabular}}
\end{table}

\begin{table}[p]\centering\footnotesize
\caption{Forecasts within classes of orbit count (prototypes, materials of the ten years after the cut-off): number observed divided by number forecast, for Chao1 on the record as dated, for Chao1 on the materials of the class in random order (mean of 25 orders) and for the persistence rule. Cut-offs with fewer than 200 materials of the class are omitted. The last rows give the forecasts made within the four classes and summed, against the same forecasts made for the record as a whole; sums are given for the cut-offs at which all four classes are forecast.}\label{tab:byclass}
\begin{tabular}{llrrrrrrrrr}\toprule
Orbits & Forecast & 1960 & 1965 & 1970 & 1975 & 1980 & 1985 & 1990 & 1995 & 2000\\\midrule
1--3 & Chao1 & 1.15 & 1.33 & 1.39 & 1.31 & 1.28 & 1.47 & 2.19 & 2.37 & 1.87\\
 & Chao1, random order & 1.06 & 1.02 & 1.01 & 1.04 & 1.04 & 1.00 & 0.96 & 0.94 & 0.93\\
 & P10 & 0.59 & 0.92 & 0.95 & 0.84 & 0.81 & 0.98 & 1.57 & 1.53 & 0.86\\
\addlinespace
4--6 & Chao1 & 0.88 & 1.07 & 1.41 & 1.56 & 1.38 & 1.34 & 1.47 & 1.59 & 1.55\\
 & Chao1, random order & 1.09 & 1.08 & 1.04 & 1.05 & 1.03 & 1.02 & 1.02 & 1.01 & 1.00\\
 & P10 & 0.47 & 0.70 & 1.09 & 1.11 & 0.86 & 0.82 & 0.99 & 1.08 & 0.98\\
\addlinespace
7--11 & Chao1 & 1.58 & 1.33 & 1.30 & 1.17 & 1.11 & 1.20 & 1.24 & 1.30 & 1.31\\
 & Chao1, random order & 1.08 & 1.06 & 1.03 & 1.02 & 1.02 & 1.01 & 1.02 & 1.02 & 1.02\\
 & P10 & 0.82 & 0.83 & 0.90 & 0.82 & 0.77 & 0.87 & 0.95 & 0.97 & 0.96\\
\addlinespace
$\geq$12 & Chao1 & -- & 1.53 & 1.27 & 1.28 & 1.30 & 1.20 & 1.20 & 1.18 & 1.15\\
 & Chao1, random order & -- & 1.02 & 1.01 & 1.01 & 1.01 & 1.01 & 1.01 & 1.01 & 1.01\\
 & P10 & -- & 0.89 & 0.86 & 0.94 & 0.99 & 0.93 & 0.92 & 0.93 & 0.92\\
\addlinespace
All classes, summed & Chao1 & -- & 1.30 & 1.32 & 1.30 & 1.25 & 1.24 & 1.27 & 1.28 & 1.25\\
 & P10 & -- & 0.81 & 0.93 & 0.93 & 0.88 & 0.89 & 0.95 & 0.97 & 0.94\\
Record, not stratified & Chao1 & 1.60 & 1.97 & 2.06 & 1.91 & 1.75 & 1.74 & 1.89 & 1.92 & 1.81\\
 & P10 & 0.84 & 1.28 & 1.35 & 1.11 & 0.96 & 1.00 & 1.14 & 1.15 & 1.02\\
\bottomrule\end{tabular}
\end{table}

\begin{table}[p]\centering\scriptsize
\caption{Forecasts by the use law. The law (cell indicators and $\ln(1+E)$, as in Supplementary Table~\ref{tab:exper}) is fitted to all materials from 1960 to the cut-off and applied to the materials first reported in the window, each with the experience it has in the record; the forecast is the sum of the predicted probabilities. $n$, materials used in the fit; $m$, materials of the window (all of them in cells that occur before the cut-off); coefficient, of $\ln(1+E)$; ratios are numbers observed divided by numbers forecast. Column 11: the same model with decade indicators, the materials of the window taking the indicator of the last decade of the training record (a decade with fewer than five years up to the cut-off being joined to the one before, so that at the cut-off 1970 the column repeats the law). Column 12: the materials of the window allotted to the cells in the proportions of the ten years before the cut-off, the experience of each cell growing by one with each material allotted to it, so that only the drift of the window is unknown to the forecast. Columns 13--14: the ratio for compounds of three or more elements and for elements and binaries. COD: the COD record to 2024; merged: the two records merged to 2024, in which a label is new only if neither record has it before the material's date; $^\ast$, the COD record to 2026, whose materials of 2025--2026 were read only after the law, its code and the comparisons to be reported had been fixed in a dated plan. The law was specified after the COD materials of 2017--2024 had been examined, so its tests on them are not blind (Supplementary Note~\ref{note:cod}).}\label{tab:depl}
\resizebox{\textwidth}{!}{\begin{tabular}{llrlrrrrrrrrrr}\toprule
Record & Labels & Cut-off & Window & $n$ & $m$ & Coefficient & Observed & Forecast & Ratio & \shortstack{With\\decades} & \shortstack{At preceding\\mix} & \shortstack{$\geq$3\\elements} & \shortstack{1--2\\elements}\\\midrule
MP & Prototypes & 1970 & 1971--1980 & 6{,}268 & 7{,}225 & $-$0.485 & 2{,}423 & 2{,}255 & 1.07 & 1.07 & 1.68 & 1.06 & 1.15\\
MP & Prototypes & 1980 & 1981--1990 & 13{,}493 & 8{,}276 & $-$0.266 & 2{,}678 & 2{,}862 & 0.94 & 0.95 & 1.06 & 0.92 & 1.15\\
MP & Prototypes & 1990 & 1991--2000 & 21{,}769 & 9{,}155 & $-$0.336 & 3{,}377 & 3{,}433 & 0.98 & 1.01 & 1.23 & 0.96 & 1.47\\
MP & Prototypes & 2000 & 2001--2010 & 30{,}924 & 9{,}800 & $-$0.341 & 3{,}690 & 3{,}814 & 0.97 & 1.01 & 1.10 & 0.95 & 1.52\\
\addlinespace
MP & Frameworks & 1970 & 1971--1980 & 6{,}268 & 7{,}225 & $-$0.422 & 1{,}365 & 1{,}432 & 0.95 & 0.95 & 1.40 & 0.99 & 0.76\\
MP & Frameworks & 1980 & 1981--1990 & 13{,}493 & 8{,}276 & $-$0.392 & 1{,}469 & 1{,}432 & 1.03 & 1.02 & 1.15 & 1.01 & 1.21\\
MP & Frameworks & 1990 & 1991--2000 & 21{,}769 & 9{,}155 & $-$0.364 & 1{,}780 & 1{,}655 & 1.08 & 1.08 & 1.27 & 1.04 & 1.64\\
MP & Frameworks & 2000 & 2001--2010 & 30{,}924 & 9{,}800 & $-$0.325 & 1{,}777 & 1{,}799 & 0.99 & 1.02 & 1.08 & 0.96 & 1.50\\
\addlinespace
COD & Prototypes & 1970 & 1971--1980 & 2{,}776 & 3{,}359 & $-$0.244 & 1{,}633 & 1{,}669 & 0.98 & 0.98 & 1.61 & 0.97 & 1.00\\
COD & Prototypes & 1980 & 1981--1990 & 6{,}135 & 3{,}372 & $-$0.280 & 1{,}511 & 1{,}631 & 0.93 & 0.95 & 0.99 & 0.92 & 0.97\\
COD & Prototypes & 1990 & 1991--2000 & 9{,}507 & 4{,}245 & $-$0.393 & 1{,}937 & 2{,}069 & 0.94 & 0.94 & 1.07 & 0.92 & 1.12\\
COD & Prototypes & 2000 & 2001--2010 & 13{,}752 & 6{,}381 & $-$0.477 & 2{,}812 & 2{,}924 & 0.96 & 0.99 & 1.05 & 0.95 & 1.07\\
COD & Prototypes & 2016 & 2017--2024 & 22{,}999 & 1{,}957 & $-$0.491 & 1{,}013 & 958 & 1.06 & 1.03 & 1.13 & 1.05 & 1.32\\
\addlinespace
COD & Frameworks & 1970 & 1971--1980 & 2{,}776 & 3{,}359 & $-$0.362 & 1{,}047 & 1{,}133 & 0.92 & 0.92 & 1.43 & 0.95 & 0.83\\
COD & Frameworks & 1980 & 1981--1990 & 6{,}135 & 3{,}372 & $-$0.451 & 933 & 918 & 1.02 & 1.03 & 1.07 & 1.02 & 1.00\\
COD & Frameworks & 1990 & 1991--2000 & 9{,}507 & 4{,}245 & $-$0.412 & 1{,}161 & 1{,}144 & 1.01 & 1.00 & 1.12 & 1.01 & 1.04\\
COD & Frameworks & 2000 & 2001--2010 & 13{,}752 & 6{,}381 & $-$0.409 & 1{,}515 & 1{,}623 & 0.93 & 0.93 & 1.00 & 0.93 & 0.99\\
COD & Frameworks & 2016 & 2017--2024 & 22{,}999 & 1{,}957 & $-$0.420 & 477 & 475 & 1.00 & 0.95 & 1.05 & 1.00 & 1.02\\
\addlinespace
Merged & Prototypes & 2016 & 2017--2024 & 49{,}711 & 1{,}875 & $-$0.381 & 886 & 866 & 1.02 & 1.06 & 1.22 & 1.01 & 1.33\\
\addlinespace
Merged & Frameworks & 2016 & 2017--2024 & 49{,}711 & 1{,}875 & $-$0.339 & 368 & 369 & 1.00 & 1.06 & 1.12 & 0.99 & 1.09\\
\addlinespace
COD$^\ast$ & Prototypes & 2024 & 2025--2026 & 24{,}956 & 269 & $-$0.471 & 128 & 118 & 1.09 & 0.99 & 1.00 & 1.04 & 2.45\\
\addlinespace
COD$^\ast$ & Frameworks & 2024 & 2025--2026 & 24{,}956 & 269 & $-$0.419 & 61 & 59 & 1.03 & 0.99 & 0.97 & 0.94 & 3.19\\
\bottomrule\end{tabular}}
\end{table}

\begin{table}[p]\centering\footnotesize
\caption{The COD record: outcome of the labelling step for the inorganic entries (no carbon and hydrogen together), and the share of entries with partial or mixed occupancy by decade. Of the entries with partial or mixed occupancy, 71\% have a non-integer declared formula (substitutional disorder or non-stoichiometry), against 1.4\% of the labelled entries. Labelled entries dated 1900--2016 make the record to 2016 after merging entries with the same reduced composition and label into one material, dated by the earliest.}\label{tab:codrecord}
\begin{tabular}{p{0.72\textwidth}r}\toprule
Outcome & Entries\\\midrule
Labelled; site composition equal to the declared formula & 37{,}260\\
Labelled; no declared formula to compare with & 165\\
Labelled; site composition differs from the declared formula (left out) & 3{,}593\\
Partial or mixed occupancy (left out) & 32{,}174\\
CIF could not be read (left out) & 1{,}097\\
Symmetry analysis failed (left out) & 171\\
Unknown species (left out) & 4\\
Not parsed: no coordinates, flagged as disordered, more than 3,000 atoms in the cell, file over 3~MB or not retrieved (left out) & 2{,}104\\
All inorganic entries & 76{,}568\\
\addlinespace\multicolumn{2}{l}{\emph{Share of entries with partial or mixed occupancy, by decade of publication}}\\
1920s & 5.3\% of 437\\
1930s & 8.9\% of 1{,}321\\
1940s & 25.1\% of 509\\
1950s & 25.5\% of 2{,}029\\
1960s & 26.1\% of 5{,}054\\
1970s & 33.8\% of 7{,}530\\
1980s & 41.8\% of 8{,}701\\
1990s & 45.2\% of 12{,}399\\
2000s & 50.6\% of 21{,}513\\
2010s & 45.8\% of 13{,}080\\
2020s & 35.4\% of 3{,}995\\
\bottomrule\end{tabular}
\end{table}

\begin{table}[p]\centering\scriptsize
\caption{Composition of the two records by decade. $n$, materials; median number of occupied orbits and of atoms in the primitive cell; mean number of elements; share of the materials with four or more elements and with all atoms on general positions (\%). The 34 MP materials dated before 1920 are counted with the 1920s, as are the COD materials dated before 1920.}\label{tab:profile}
\resizebox{\textwidth}{!}{\begin{tabular}{lrrrrrrrrrrrr}\toprule
 & \multicolumn{6}{c}{Materials Project record} & \multicolumn{6}{c}{COD record to 2016}\\
Decade & $n$ & Orbits & Atoms & Elements & $\geq$4 el. (\%) & General (\%) & $n$ & Orbits & Atoms & Elements & $\geq$4 el. (\%) & General (\%)\\\midrule
1920s & 477 & 2 & 4 & 2.18 & 4 & 1 & 258 & 2 & 5 & 2.17 & 5 & 1\\
1930s & 751 & 3 & 9 & 2.58 & 13 & 4 & 534 & 3 & 9 & 2.58 & 13 & 4\\
1940s & 567 & 3 & 8 & 2.43 & 7 & 5 & 227 & 3 & 8 & 2.38 & 7 & 3\\
1950s & 1{,}930 & 3 & 8 & 2.45 & 7 & 7 & 944 & 3 & 8 & 2.46 & 6 & 6\\
1960s & 5{,}508 & 3 & 12 & 2.60 & 10 & 9 & 2{,}452 & 3 & 8 & 2.48 & 10 & 9\\
1970s & 7{,}099 & 5 & 20 & 3.06 & 23 & 17 & 3{,}288 & 5 & 20 & 3.06 & 26 & 21\\
1980s & 8{,}272 & 6 & 21 & 3.22 & 26 & 18 & 3{,}302 & 6 & 24 & 3.23 & 32 & 22\\
1990s & 9{,}078 & 7 & 28 & 3.49 & 42 & 24 & 3{,}942 & 7 & 28 & 3.47 & 45 & 26\\
2000s & 9{,}886 & 8 & 32 & 3.69 & 53 & 27 & 6{,}674 & 8 & 32 & 3.57 & 50 & 27\\
2010--16 & 5{,}656 & 9 & 34 & 3.79 & 59 & 27 & 3{,}341 & 11 & 40 & 3.87 & 66 & 33\\
\bottomrule\end{tabular}}
\end{table}

\begin{table}[p]\centering\footnotesize
\caption{Novelty rate by decade in the COD record to 2016 (24{,}962 materials) and in the two records merged (53{,}767 materials; a material in both is dated by the earlier of its two dates). Columns as in Supplementary Table~\ref{tab:rates}; for the merged record the stationary reference is the mean over 50 random orders and the reference within cells was not computed.}\label{tab:codrates}
\begin{tabular}{lrrlrr}\toprule
Decade & Materials & New & Observed (95\% CI) & Stationary & Within cells\\\midrule
\multicolumn{6}{l}{\emph{Crystallography Open Database, prototypes}}\\
1920s & 258 & 92 & 0.357 (0.284--0.444) & 0.912 & 0.546\\
1930s & 534 & 235 & 0.440 (0.387--0.497) & 0.788 & 0.508\\
1940s & 227 & 92 & 0.405 (0.335--0.472) & 0.726 & 0.423\\
1950s & 944 & 313 & 0.332 (0.293--0.374) & 0.669 & 0.403\\
1960s & 2{,}452 & 756 & 0.308 (0.255--0.361) & 0.577 & 0.349\\
1970s & 3{,}288 & 1576 & 0.479 (0.457--0.499) & 0.493 & 0.486\\
1980s & 3{,}302 & 1493 & 0.452 (0.430--0.475) & 0.436 & 0.449\\
1990s & 3{,}942 & 1842 & 0.467 (0.449--0.485) & 0.395 & 0.452\\
2000s & 6{,}674 & 2860 & 0.429 (0.414--0.443) & 0.353 & 0.422\\
2010--16 & 3{,}341 & 1666 & 0.499 (0.473--0.522) & 0.324 & 0.450\\
\addlinespace
\multicolumn{6}{l}{\emph{Crystallography Open Database, frameworks}}\\
1920s & 258 & 89 & 0.345 (0.278--0.427) & 0.859 & 0.530\\
1930s & 534 & 221 & 0.414 (0.366--0.468) & 0.663 & 0.456\\
1940s & 227 & 85 & 0.374 (0.310--0.447) & 0.574 & 0.366\\
1950s & 944 & 261 & 0.276 (0.241--0.314) & 0.502 & 0.335\\
1960s & 2{,}452 & 595 & 0.243 (0.202--0.285) & 0.395 & 0.272\\
1970s & 3{,}288 & 1038 & 0.316 (0.298--0.335) & 0.310 & 0.335\\
1980s & 3{,}302 & 925 & 0.280 (0.263--0.298) & 0.258 & 0.282\\
1990s & 3{,}942 & 1094 & 0.278 (0.264--0.293) & 0.224 & 0.260\\
2000s & 6{,}674 & 1586 & 0.238 (0.226--0.249) & 0.193 & 0.227\\
2010--16 & 3{,}341 & 871 & 0.261 (0.243--0.280) & 0.172 & 0.222\\
\addlinespace
\multicolumn{6}{l}{\emph{Both records merged, prototypes}}\\
1920s & 527 & 155 & 0.294 (0.241--0.342) & 0.864 & --\\
1930s & 847 & 344 & 0.406 (0.364--0.449) & 0.722 & --\\
1940s & 587 & 207 & 0.353 (0.313--0.393) & 0.658 & --\\
1950s & 2{,}095 & 645 & 0.308 (0.278--0.335) & 0.583 & --\\
1960s & 5{,}770 & 1419 & 0.246 (0.230--0.263) & 0.480 & --\\
1970s & 7{,}402 & 2552 & 0.345 (0.327--0.362) & 0.398 & --\\
1980s & 8{,}587 & 2910 & 0.339 (0.324--0.355) & 0.344 & --\\
1990s & 9{,}667 & 3625 & 0.375 (0.362--0.386) & 0.305 & --\\
2000s & 11{,}226 & 4453 & 0.397 (0.385--0.407) & 0.274 & --\\
2010--16 & 7{,}059 & 2875 & 0.407 (0.391--0.422) & 0.256 & --\\
\addlinespace
\multicolumn{6}{l}{\emph{Both records merged, frameworks}}\\
1920s & 527 & 150 & 0.285 (0.236--0.334) & 0.781 & --\\
1930s & 847 & 313 & 0.370 (0.334--0.412) & 0.572 & --\\
1940s & 587 & 175 & 0.298 (0.264--0.337) & 0.485 & --\\
1950s & 2{,}095 & 496 & 0.237 (0.215--0.259) & 0.400 & --\\
1960s & 5{,}770 & 994 & 0.172 (0.160--0.185) & 0.294 & --\\
1970s & 7{,}402 & 1495 & 0.202 (0.189--0.213) & 0.221 & --\\
1980s & 8{,}587 & 1593 & 0.186 (0.176--0.195) & 0.179 & --\\
1990s & 9{,}667 & 1921 & 0.199 (0.191--0.208) & 0.150 & --\\
2000s & 11{,}226 & 2208 & 0.197 (0.187--0.206) & 0.130 & --\\
2010--16 & 7{,}059 & 1276 & 0.181 (0.170--0.191) & 0.116 & --\\
\bottomrule\end{tabular}
\end{table}

\begin{table}[p]\centering\footnotesize
\caption{Novelty rate within classes of complexity in the COD record to 2016, with 95\% intervals from a bootstrap over publications.}\label{tab:codclass}
\resizebox{\textwidth}{!}{\begin{tabular}{lllllll}\toprule
Class & 1960s & 1970s & 1980s & 1990s & 2000s & 2010--16\\\midrule
\multicolumn{7}{l}{\emph{Prototypes, by number of occupied orbits}}\\
1--3 & 0.10 (0.08--0.13) & 0.13 (0.11--0.16) & 0.07 (0.05--0.09) & 0.13 (0.10--0.16) & 0.11 (0.09--0.14) & 0.12 (0.07--0.17)\\
4--6 & 0.45 (0.39--0.50) & 0.43 (0.39--0.47) & 0.37 (0.34--0.41) & 0.35 (0.32--0.38) & 0.25 (0.23--0.27) & 0.28 (0.24--0.32)\\
7--11 & 0.79 (0.73--0.85) & 0.70 (0.66--0.74) & 0.59 (0.56--0.62) & 0.50 (0.47--0.54) & 0.44 (0.41--0.47) & 0.39 (0.35--0.43)\\
$\geq$12 & 0.91 (0.86--0.94) & 0.82 (0.79--0.85) & 0.82 (0.80--0.85) & 0.72 (0.69--0.74) & 0.67 (0.64--0.69) & 0.70 (0.67--0.73)\\
\multicolumn{7}{l}{\emph{Prototypes, by number of elements}}\\
1--2 & 0.21 (0.15--0.26) & 0.34 (0.30--0.38) & 0.33 (0.28--0.38) & 0.35 (0.29--0.41) & 0.44 (0.40--0.49) & 0.58 (0.50--0.66)\\
3 & 0.40 (0.35--0.45) & 0.44 (0.41--0.47) & 0.36 (0.33--0.39) & 0.37 (0.34--0.40) & 0.34 (0.32--0.36) & 0.38 (0.34--0.42)\\
4 & 0.64 (0.52--0.76) & 0.66 (0.61--0.72) & 0.62 (0.58--0.66) & 0.52 (0.49--0.54) & 0.44 (0.42--0.46) & 0.46 (0.43--0.50)\\
$\geq$5 & 0.83 (0.70--0.93) & 0.82 (0.75--0.88) & 0.82 (0.75--0.88) & 0.82 (0.78--0.87) & 0.69 (0.65--0.72) & 0.72 (0.68--0.77)\\
\addlinespace
\multicolumn{7}{l}{\emph{Frameworks, by number of occupied orbits}}\\
1--3 & 0.08 (0.06--0.11) & 0.11 (0.09--0.13) & 0.05 (0.04--0.07) & 0.10 (0.08--0.13) & 0.10 (0.07--0.12) & 0.07 (0.03--0.11)\\
4--6 & 0.34 (0.29--0.39) & 0.30 (0.27--0.33) & 0.26 (0.23--0.29) & 0.24 (0.21--0.26) & 0.16 (0.14--0.18) & 0.18 (0.15--0.22)\\
7--11 & 0.65 (0.58--0.71) & 0.46 (0.43--0.50) & 0.37 (0.33--0.40) & 0.30 (0.27--0.33) & 0.25 (0.23--0.27) & 0.23 (0.19--0.26)\\
$\geq$12 & 0.72 (0.65--0.77) & 0.49 (0.45--0.53) & 0.47 (0.44--0.51) & 0.38 (0.35--0.41) & 0.34 (0.32--0.36) & 0.34 (0.31--0.37)\\
\multicolumn{7}{l}{\emph{Frameworks, by number of elements}}\\
1--2 & 0.17 (0.13--0.23) & 0.23 (0.20--0.27) & 0.23 (0.19--0.27) & 0.22 (0.18--0.27) & 0.30 (0.25--0.34) & 0.32 (0.25--0.39)\\
3 & 0.30 (0.26--0.34) & 0.30 (0.28--0.33) & 0.24 (0.22--0.27) & 0.24 (0.22--0.26) & 0.20 (0.19--0.22) & 0.22 (0.19--0.26)\\
4 & 0.45 (0.36--0.55) & 0.38 (0.34--0.42) & 0.35 (0.31--0.38) & 0.28 (0.26--0.31) & 0.22 (0.20--0.24) & 0.23 (0.20--0.25)\\
$\geq$5 & 0.71 (0.55--0.84) & 0.54 (0.47--0.61) & 0.45 (0.39--0.52) & 0.46 (0.41--0.51) & 0.35 (0.32--0.39) & 0.37 (0.33--0.42)\\
\bottomrule\end{tabular}}
\end{table}

\begin{table}[p]\centering\scriptsize
\caption{Back-tests on the COD record to 2016: forecasts made at each cut-off for the materials of the following ten years, as number observed divided by number forecast; columns as in Supplementary Table~\ref{tab:backtest}. Ten-year forecasts are made at cut-offs from 1960 to 2000, as for the main record. Chao1 made within the four classes of orbit count and summed: 1970: 1.24; 1975: 1.24; 1980: 1.15; 1985: 1.13; 1990: 1.09; 1995: 1.04; 2000: 1.10.}\label{tab:codbacktest}
\resizebox{\textwidth}{!}{\begin{tabular}{rrrrrrrrrrccc}\toprule
Cut-off & $n$ & $m$ & Observed & Chao1 & iChao1 & sGT & P5 & P10 & P20 & \shortstack{Chao1,\\random} & \shortstack{Chao1,\\within cells} & \shortstack{P10,\\random}\\\midrule
\multicolumn{13}{l}{\emph{Prototypes}}\\
1960 & 2{,}073 & 2{,}666 & 864 & 1.50 & 1.47 & 1.45 & 0.98 & 0.98 & 0.95 & 0.98--1.11 & 1.17--1.43 & 0.82--0.90\\
1965 & 3{,}414 & 2{,}854 & 1{,}246 & 2.23 & 2.20 & 2.20 & 1.80 & 1.63 & 1.54 & 0.96--1.07 & 1.77--1.97 & 0.82--0.90\\
1970 & 4{,}739 & 3{,}359 & 1{,}633 & 2.21 & 2.19 & 2.19 & 1.20 & 1.50 & 1.49 & 0.95--1.06 & 1.72--1.90 & 0.80--0.89\\
1975 & 6{,}268 & 3{,}428 & 1{,}619 & 1.90 & 1.89 & 1.89 & 1.02 & 1.08 & 1.28 & 0.97--1.07 & 1.51--1.66 & 0.83--0.91\\
1980 & 8{,}098 & 3{,}372 & 1{,}511 & 1.62 & 1.60 & 1.61 & 0.89 & 0.92 & 1.08 & 0.96--1.06 & 1.37--1.49 & 0.84--0.94\\
1985 & 9{,}696 & 3{,}756 & 1{,}741 & 1.63 & 1.62 & 1.62 & 1.07 & 0.98 & 1.02 & 0.95--1.06 & 1.40--1.51 & 0.85--0.96\\
1990 & 11{,}470 & 4{,}245 & 1{,}937 & 1.58 & 1.57 & 1.57 & 0.99 & 1.02 & 0.98 & 0.97--1.06 & 1.39--1.51 & 0.86--0.95\\
1995 & 13{,}452 & 6{,}489 & 2{,}741 & 1.46 & 1.44 & 1.44 & 0.91 & 0.91 & 0.90 & 0.97--1.05 & 1.35--1.45 & 0.85--0.94\\
2000 & 15{,}715 & 6{,}381 & 2{,}812 & 1.52 & 1.50 & 1.50 & 0.98 & 0.97 & 0.97 & 0.96--1.05 & 1.36--1.46 & 0.86--0.94\\
\addlinespace
\multicolumn{13}{l}{\emph{Frameworks}}\\
1960 & 2{,}073 & 2{,}666 & 675 & 1.56 & 1.51 & 1.49 & 0.92 & 0.93 & 0.87 & 0.95--1.14 & 1.17--1.45 & 0.72--0.85\\
1965 & 3{,}414 & 2{,}854 & 874 & 2.04 & 1.99 & 1.99 & 1.54 & 1.39 & 1.30 & 0.94--1.11 & 1.65--1.94 & 0.72--0.84\\
1970 & 4{,}739 & 3{,}359 & 1{,}047 & 1.98 & 1.94 & 1.96 & 1.01 & 1.23 & 1.21 & 0.96--1.09 & 1.61--1.84 & 0.73--0.84\\
1975 & 6{,}268 & 3{,}428 & 1{,}006 & 1.83 & 1.80 & 1.82 & 0.96 & 0.96 & 1.08 & 0.95--1.09 & 1.40--1.62 & 0.76--0.89\\
1980 & 8{,}098 & 3{,}372 & 933 & 1.64 & 1.62 & 1.63 & 0.87 & 0.89 & 0.97 & 0.94--1.09 & 1.27--1.45 & 0.77--0.91\\
1985 & 9{,}696 & 3{,}756 & 1{,}079 & 1.72 & 1.69 & 1.70 & 1.08 & 0.98 & 0.96 & 0.93--1.09 & 1.28--1.49 & 0.78--0.92\\
1990 & 11{,}470 & 4{,}245 & 1{,}161 & 1.64 & 1.62 & 1.62 & 0.95 & 0.99 & 0.93 & 0.93--1.07 & 1.30--1.47 & 0.79--0.94\\
1995 & 13{,}452 & 6{,}489 & 1{,}549 & 1.46 & 1.44 & 1.44 & 0.83 & 0.83 & 0.82 & 0.96--1.06 & 1.27--1.42 & 0.78--0.91\\
2000 & 15{,}715 & 6{,}381 & 1{,}515 & 1.47 & 1.45 & 1.45 & 0.91 & 0.87 & 0.86 & 0.94--1.08 & 1.27--1.39 & 0.80--0.94\\
\bottomrule\end{tabular}}
\end{table}

\begin{table}[p]\centering\scriptsize
\caption{The trends of the main text in the materials of each record that the other record lacks, and in the materials the two records share (a material is a reduced composition with a prototype label). Novelty is judged against the earlier materials of the material's own record. Column 3: share of the materials with four or more elements in the 1970s and in 2010--2016 (\%); columns 4 and 6: novelty rates of the 1970s and of 2010--2016; columns 5 and 7: their change (\%) and, in parentheses, the change of the stationary reference of the subset, in which the whole record is put in random order (the materials assigned at random to the observed sequence of dates, 100 orders), novelty is judged against the earlier materials of the whole shuffled record and the rates of the subset are averaged over the orders (for all materials the 100 orders reproduce the exact stationary changes of the main text within one percentage point); columns 8--11: odds of novelty in 2010--2016 relative to the 1960s for compounds of three or more elements and for elements and binaries (models as in Supplementary Table~\ref{tab:hetero}; 95\% intervals from standard errors clustered by publication).}\label{tab:disjoint}
\resizebox{\textwidth}{!}{\begin{tabular}{lrcclcllllll}\toprule
Materials & $n$ & \shortstack{$\geq$4 elements\\(\%)} & Prototypes & \shortstack{Change\\(stationary)} & Frameworks & \shortstack{Change\\(stationary)} & \shortstack{OR prototypes,\\$\geq$3 elements} & \shortstack{OR frameworks,\\$\geq$3 elements} & \shortstack{OR prototypes,\\1--2 elements} & \shortstack{OR frameworks,\\1--2 elements}\\\midrule
\multicolumn{11}{l}{\emph{Materials Project record}}\\
All materials & 49{,}224 & 23 $\to$ 59 & 0.333 $\to$ 0.370 & $+$11 ($-$38) & 0.193 $\to$ 0.163 & $-$15 ($-$49) & 0.34 (0.30--0.40) & 0.35 (0.31--0.41) & 2.21 (1.63--3.00) & 1.35 (0.93--1.95)\\
Not in the other record & 29{,}146 & 20 $\to$ 56 & 0.287 $\to$ 0.364 & $+$27 ($-$36) & 0.167 $\to$ 0.162 & $-$3 ($-$48) & 0.36 (0.30--0.43) & 0.37 (0.31--0.45) & 2.59 (1.82--3.69) & 1.77 (1.17--2.67)\\
In both records & 20{,}078 & 26 $\to$ 66 & 0.391 $\to$ 0.382 & $-$2 ($-$41) & 0.226 $\to$ 0.166 & $-$26 ($-$50) & 0.33 (0.27--0.40) & 0.34 (0.27--0.42) & 1.62 (0.92--2.86) & 0.65 (0.27--1.57)\\
\addlinespace
\multicolumn{11}{l}{\emph{COD record to 2016}}\\
All materials & 24{,}962 & 26 $\to$ 66 & 0.479 $\to$ 0.499 & $+$4 ($-$35) & 0.316 $\to$ 0.261 & $-$17 ($-$45) & 0.32 (0.26--0.40) & 0.32 (0.27--0.39) & 1.33 (0.83--2.13) & 0.49 (0.28--0.86)\\
Not in the other record & 5{,}258 & 26 $\to$ 70 & 0.557 $\to$ 0.609 & $+$9 ($-$23) & 0.475 $\to$ 0.335 & $-$30 ($-$34) & 0.38 (0.25--0.58) & 0.33 (0.22--0.49) & 1.49 (0.72--3.09) & 0.58 (0.29--1.17)\\
In both records & 19{,}704 & 26 $\to$ 62 & 0.468 $\to$ 0.410 & $-$12 ($-$39) & 0.292 $\to$ 0.201 & $-$31 ($-$49) & 0.28 (0.22--0.35) & 0.29 (0.23--0.36) & 1.07 (0.60--1.91) & 0.50 (0.24--1.07)\\
\bottomrule\end{tabular}}
\end{table}

\begin{table}[p]\centering\scriptsize
\caption{The COD record to 2016 by source. Minerals: entries of the American Mineralogist Crystal Structure Database (COD numbers 9000000--9999999); journals of the IUCr: Acta Crystallographica, Journal of Applied Crystallography, IUCrData and Journal of Synchrotron Radiation; other journals: the rest. Novelty is judged against the earlier materials of the whole record, whatever their source. Columns 3--4: materials of 2010--2016 and their share (\%); columns 5--10: novelty rates of the 1970s and of 2010--2016 with 95\% intervals from a bootstrap over publications, and their change; columns 11--12: odds of novelty in 2010--2016 relative to the 1960s for compounds of three or more elements (decades, $\ln\norb$ and element-count classes; standard errors clustered by publication).}\label{tab:sources}
\resizebox{\textwidth}{!}{\begin{tabular}{lrrrllrllrll}\toprule
Source & $n$ & 2010--16 & \% & \shortstack{Prototypes,\\1970s} & \shortstack{Prototypes,\\2010--16} & Change & \shortstack{Frameworks,\\1970s} & \shortstack{Frameworks,\\2010--16} & Change & \shortstack{OR prototypes,\\$\geq$3 elements} & \shortstack{OR frameworks,\\$\geq$3 elements}\\\midrule
Journals of the IUCr & 3{,}554 & 441 & 13 & 0.640 (0.601--0.687) & 0.431 (0.372--0.492) & $-$33\% & 0.395 (0.356--0.437) & 0.213 (0.169--0.256) & $-$46\% & 0.21 (0.13--0.33) & 0.20 (0.13--0.31)\\
Minerals (AMCSD) & 2{,}441 & 120 & 4 & 0.644 (0.592--0.698) & 0.675 (0.575--0.774) & $+$5\% & 0.417 (0.368--0.467) & 0.408 (0.312--0.505) & $-$2\% & 0.48 (0.23--1.00) & 0.47 (0.25--0.89)\\
Other journals & 18{,}967 & 2{,}780 & 83 & 0.411 (0.386--0.437) & 0.502 (0.474--0.529) & $+$22\% & 0.278 (0.259--0.300) & 0.262 (0.242--0.283) & $-$6\% & 0.35 (0.28--0.45) & 0.38 (0.30--0.48)\\
\addlinespace
All & 24{,}962 & 3{,}341 & 100 & 0.479 (0.460--0.500) & 0.499 (0.474--0.525) & $+$4\% & 0.316 (0.298--0.334) & 0.261 (0.243--0.280) & $-$17\% & 0.32 (0.26--0.40) & 0.32 (0.27--0.39)\\
\bottomrule\end{tabular}}
\end{table}

\begin{table}[p]\centering\scriptsize
\caption{Forecasts for materials first reported after the cut-off. COD: the COD record; merged: the two records merged, so that a label counts as new only if it occurs in neither record before the material's date; $^\ast$, the COD record to 2026, whose materials of 2025--2026 were read only after the forecasters, their code and the comparisons to be reported had been fixed in a dated plan (the window 2026 is forecast from the record to 2025 and holds the materials deposited by the retrieval date). The estimators and the persistence rules were fixed before the COD was examined. $m$, materials first reported in the window; ratios are number observed divided by number forecast; P5, P10, P20, persistence of the novelty rate of the preceding 5, 10 and 20 years; P10 at new mix, the rates of the 40 cells of the grid over the ten years before the cut-off applied to the cells of the window's materials (cells with fewer than 20 materials in those years take the overall rate). The window 2021--2024 is forecast from the record to 2020. Forecasts by the use law are in Supplementary Table~\ref{tab:depl}.}\label{tab:codforecast}
\resizebox{\textwidth}{!}{\begin{tabular}{llrlrrlrrrrrrrr}\toprule
Record & Labels & Cut-off & Window & $m$ & Observed & Rate (95\% CI) & Chao1 & iChao1 & sGT & GT & P5 & P10 & P20 & \shortstack{P10 at\\new mix}\\\midrule
COD & Prototypes & 2016 & 2017--2024 & 1{,}957 & 1{,}013 & 0.518 (0.486--0.546) & 1.66 & 1.66 & 1.66 & 1.64 & 1.08 & 1.04 & 1.14 & 0.97\\
COD & Prototypes & 2016 & 2017--2020 & 1{,}228 & 610 & 0.497 (0.461--0.538) & 1.58 & 1.58 & 1.58 & 1.57 & 1.03 & 1.00 & 1.10 & 0.94\\
COD & Prototypes & 2020 & 2021--2024 & 729 & 403 & 0.553 (0.503--0.599) & 1.75 & 1.74 & 1.75 & 1.74 & 1.12 & 1.13 & 1.20 & 1.07\\
\addlinespace
COD & Frameworks & 2016 & 2017--2024 & 1{,}957 & 477 & 0.244 (0.220--0.266) & 1.49 & 1.49 & 1.49 & 1.47 & 0.95 & 0.94 & 0.99 & 0.89\\
COD & Frameworks & 2016 & 2017--2020 & 1{,}228 & 299 & 0.243 (0.216--0.272) & 1.48 & 1.48 & 1.48 & 1.46 & 0.95 & 0.94 & 0.98 & 0.90\\
COD & Frameworks & 2020 & 2021--2024 & 729 & 178 & 0.244 (0.210--0.284) & 1.50 & 1.49 & 1.50 & 1.49 & 0.99 & 0.95 & 1.00 & 0.91\\
\addlinespace
Merged & Prototypes & 2016 & 2017--2024 & 1{,}875 & 886 & 0.473 (0.443--0.504) & 1.91 & 1.91 & 1.91 & 1.90 & 1.19 & 1.18 & 1.18 & 1.00\\
Merged & Prototypes & 2016 & 2017--2020 & 1{,}185 & 537 & 0.453 (0.416--0.490) & 1.83 & 1.83 & 1.83 & 1.82 & 1.14 & 1.13 & 1.13 & 0.96\\
Merged & Prototypes & 2020 & 2021--2024 & 690 & 349 & 0.506 (0.457--0.559) & 2.02 & 2.02 & 2.02 & 2.02 & 1.14 & 1.24 & 1.25 & 1.09\\
\addlinespace
Merged & Frameworks & 2016 & 2017--2024 & 1{,}875 & 368 & 0.196 (0.177--0.217) & 1.76 & 1.76 & 1.76 & 1.74 & 1.14 & 1.07 & 1.02 & 0.94\\
Merged & Frameworks & 2016 & 2017--2020 & 1{,}185 & 236 & 0.199 (0.175--0.226) & 1.78 & 1.78 & 1.78 & 1.77 & 1.16 & 1.09 & 1.03 & 0.96\\
Merged & Frameworks & 2020 & 2021--2024 & 690 & 132 & 0.191 (0.159--0.227) & 1.71 & 1.71 & 1.71 & 1.70 & 0.98 & 1.06 & 1.01 & 0.95\\
\addlinespace
COD$^\ast$ & Prototypes & 2024 & 2025--2026 & 269 & 128 & 0.476 (0.406--0.548) & 1.48 & 1.48 & 1.48 & 1.48 & 0.88 & 0.94 & 0.97 & 0.96\\
COD$^\ast$ & Prototypes & 2024 & 2025 & 165 & 86 & 0.521 (0.433--0.596) & 1.62 & 1.62 & 1.62 & 1.62 & 0.96 & 1.03 & 1.06 & 1.08\\
COD$^\ast$ & Prototypes & 2025 & 2026 & 104 & 42 & 0.404 (0.288--0.524) & 1.26 & 1.26 & 1.26 & 1.26 & 0.74 & 0.79 & 0.80 & 0.81\\
\addlinespace
COD$^\ast$ & Frameworks & 2024 & 2025--2026 & 269 & 61 & 0.227 (0.147--0.301) & 1.39 & 1.39 & 1.39 & 1.38 & 0.90 & 0.92 & 0.90 & 0.94\\
COD$^\ast$ & Frameworks & 2024 & 2025 & 165 & 46 & 0.279 (0.176--0.366) & 1.70 & 1.70 & 1.70 & 1.70 & 1.10 & 1.14 & 1.10 & 1.17\\
COD$^\ast$ & Frameworks & 2025 & 2026 & 104 & 15 & 0.144 (0.064--0.239) & 0.88 & 0.88 & 0.88 & 0.88 & 0.58 & 0.58 & 0.56 & 0.60\\
\bottomrule\end{tabular}}
\end{table}

\begin{table}[p]\centering\scriptsize
\caption{Variants of the record, of the labels and of the dates (Supplementary Fig.~\ref{fig:robust}). $n$, materials; $S$, distinct labels; novelty rates of the 1960s and of 2010--2016; fixed mix, the rate of 2010--2016 with the mix of the four orbit classes of the 1960s; OR, odds of novelty in 2010--2016 relative to the 1960s at fixed orbit count and element-count class (decades, $\ln\norb$ and element-count classes), with 95\% intervals from standard errors clustered by publication. For the jittered dates every date was shifted by a uniform random number of years within the range (means of 20 draws, and mean bounds of the intervals). The variant restricted to the convex hull uses energies that were computed after the dates concerned and is given for completeness. $\dagger$, a subgroup selected by later study, its novelty judged against its own earlier materials (Supplementary Note~\ref{note:dating}). $\ddagger$, structures whose framework is fixed by the space group and the number of orbits (Supplementary Note~\ref{note:labels}). Structure matching gives no framework label. The variants are described in Supplementary Notes~\ref{note:labels}, \ref{note:dating}, \ref{note:cod} and \ref{note:resolution}; the last rows give the COD record and the two records merged.}\label{tab:robust}
\resizebox{\textwidth}{!}{\begin{tabular}{lrrrrrlrrrrl}\toprule
 & & \multicolumn{5}{c}{Prototypes} & \multicolumn{5}{c}{Frameworks}\\
Variant & $n$ & $S$ & 1960s & 2010--16 & fixed mix & OR (95\% CI) & $S$ & 1960s & 2010--16 & fixed mix & OR (95\% CI)\\\midrule
\multicolumn{12}{l}{\emph{Record}}\\
\quad Main record & 49{,}224 & 16{,}666 & 0.240 & 0.370 & 0.187 & 0.49 (0.44--0.56) & 9{,}257 & 0.167 & 0.163 & 0.105 & 0.45 (0.40--0.51)\\
\quad Including entries flagged theoretical & 51{,}557 & 17{,}295 & 0.240 & 0.339 & 0.191 & 0.59 (0.52--0.67) & 9{,}689 & 0.167 & 0.157 & 0.108 & 0.54 (0.46--0.62)\\
\quad Record to 2014 & 48{,}074 & 16{,}242 & 0.240 & 0.370 & 0.188 & 0.50 (0.44--0.57) & 9{,}076 & 0.167 & 0.165 & 0.107 & 0.46 (0.40--0.52)\\
\quad One entry per publication and prototype & 38{,}483 & 16{,}666 & 0.341 & 0.465 & 0.262 & 0.51 (0.45--0.57) & 9{,}257 & 0.237 & 0.205 & 0.144 & 0.45 (0.40--0.50)\\
\quad One entry per composition and prototype & 48{,}509 & 16{,}666 & 0.245 & 0.374 & 0.187 & 0.47 (0.42--0.53) & 9{,}257 & 0.170 & 0.165 & 0.106 & 0.44 (0.39--0.50)\\
\quad Compounds without hydrogen & 42{,}877 & 12{,}771 & 0.222 & 0.307 & 0.170 & 0.51 (0.45--0.59) & 7{,}739 & 0.158 & 0.153 & 0.100 & 0.46 (0.40--0.54)\\
\quad Compounds without both C and H & 47{,}119 & 15{,}093 & 0.235 & 0.341 & 0.181 & 0.52 (0.45--0.58) & 8{,}736 & 0.165 & 0.163 & 0.104 & 0.47 (0.41--0.54)\\
\quad Within 50 meV per atom of the convex hull & 36{,}258 & 11{,}086 & 0.201 & 0.342 & 0.164 & 0.59 (0.50--0.68) & 6{,}809 & 0.155 & 0.171 & 0.098 & 0.46 (0.39--0.54)\\
\multicolumn{12}{l}{\emph{Labels}}\\
\quad Canonical labels & 49{,}224 & 15{,}502 & 0.221 & 0.340 & 0.155 & 0.44 (0.39--0.50) & 8{,}067 & 0.152 & 0.133 & 0.077 & 0.37 (0.33--0.43)\\
\quad Merged by structure matching & 49{,}224 & 15{,}762 & 0.227 & 0.346 & 0.165 & 0.45 (0.39--0.51) & -- & -- & -- & -- & --\\
\quad Orbits named by site symmetry & 49{,}224 & 15{,}223 & 0.218 & 0.334 & 0.149 & 0.42 (0.37--0.48) & 7{,}494 & 0.147 & 0.119 & 0.066 & 0.33 (0.29--0.38)\\
\quad Refined by coordination, $\delta=0.10$ & 49{,}224 & 27{,}038 & 0.378 & 0.635 & 0.378 & 0.79 (0.69--0.90) & 25{,}765 & 0.357 & 0.603 & 0.349 & 0.78 (0.68--0.88)\\
\quad Refined by coordination, $\delta=0.25$ & 49{,}224 & 28{,}051 & 0.385 & 0.672 & 0.419 & 0.89 (0.78--1.02) & 27{,}042 & 0.366 & 0.648 & 0.390 & 0.87 (0.76--0.99)\\
\quad At least one orbit on a special position & 39{,}435 & 12{,}359 & 0.211 & 0.359 & 0.182 & 0.59 (0.51--0.68) & 8{,}425 & 0.162 & 0.206 & 0.113 & 0.42 (0.36--0.49)\\
\quad All orbits on general positions$^\ddagger$ & 9{,}789 & 4{,}307 & 0.522 & 0.398 & 0.220 & 0.10 (0.08--0.13) & 832 & 0.219 & 0.050 & 0.035 & 0.06 (0.04--0.09)\\
\multicolumn{12}{l}{\emph{Dates}}\\
\quad Materials with one reference year & 37{,}609 & 15{,}343 & 0.376 & 0.391 & 0.225 & 0.35 (0.30--0.40) & 8{,}625 & 0.281 & 0.175 & 0.124 & 0.32 (0.28--0.36)\\
\quad Materials with two or more reference years$^\dagger$ & 11{,}615 & 3{,}391 & 0.217 & 0.424 & 0.290 & 1.29 (0.89--1.88) & 2{,}465 & 0.164 & 0.308 & 0.235 & 1.25 (0.85--1.84)\\
\quad COD dates where both records hold the material & 49{,}140 & 16{,}655 & 0.243 & 0.365 & 0.179 & 0.46 (0.40--0.52) & 9{,}251 & 0.171 & 0.161 & 0.100 & 0.42 (0.37--0.48)\\
\quad Earlier of the MP and COD dates & 49{,}224 & 16{,}666 & 0.240 & 0.371 & 0.188 & 0.50 (0.44--0.57) & 9{,}257 & 0.167 & 0.164 & 0.106 & 0.46 (0.40--0.52)\\
\quad Dates jittered by $\pm$3 years & 49{,}224 & -- & 0.253 & 0.353 & 0.177 & 0.43 (0.38--0.48) & -- & 0.176 & 0.156 & 0.098 & 0.40 (0.35--0.46)\\
\quad Dates jittered by $\pm$5 years & 49{,}224 & -- & 0.262 & 0.348 & 0.176 & 0.40 (0.35--0.45) & -- & 0.181 & 0.155 & 0.097 & 0.39 (0.34--0.44)\\
\multicolumn{12}{l}{\emph{Second record}}\\
\quad Crystallography Open Database, to 2016 & 24{,}962 & 10{,}925 & 0.308 & 0.499 & 0.225 & 0.46 (0.38--0.56) & 6{,}765 & 0.243 & 0.261 & 0.129 & 0.41 (0.34--0.50)\\
\quad COD, canonical labels & 24{,}962 & 10{,}393 & 0.299 & 0.466 & 0.183 & 0.38 (0.31--0.45) & 6{,}141 & 0.235 & 0.223 & 0.094 & 0.32 (0.26--0.38)\\
\quad COD, carbon-free entries & 23{,}216 & 9{,}714 & 0.296 & 0.457 & 0.211 & 0.44 (0.36--0.54) & 6{,}188 & 0.234 & 0.246 & 0.121 & 0.40 (0.33--0.49)\\
\quad COD, without compilations and theses & 24{,}681 & 10{,}900 & 0.351 & 0.497 & 0.239 & 0.42 (0.36--0.49) & 6{,}751 & 0.276 & 0.260 & 0.138 & 0.37 (0.32--0.44)\\
\quad Both records merged, to 2016 & 53{,}767 & 19{,}185 & 0.246 & 0.407 & 0.189 & 0.50 (0.45--0.56) & 10{,}621 & 0.172 & 0.181 & 0.106 & 0.46 (0.40--0.51)\\
\bottomrule\end{tabular}}
\end{table}

\begin{table}[p]\centering\scriptsize
\caption{The headline quantities under variants of the labels and of the dates (Supplementary Notes~\ref{note:labels}, \ref{note:dating} and \ref{note:resolution}). $S$, distinct labels; novelty rates of the 1970s and of 2010--2016 and their change; the change of the stationary reference and of the reference within cells (mean of the random orders: 200 for the main records, 50 for the variants); share, the share of the difference in trend between observed and stationary that the drift between cells reproduces (\%; with the exact reference within cells, as in the main text, 56\% and 32\% for the main MP labels and 70\% and 41\% for the COD); OR, odds of novelty in 2010--2016 relative to the 1960s at fixed class for compounds of three or more elements (decades, $\ln\norb$ and element-count classes; 95\% interval from standard errors clustered by publication); use law, factor per tenfold increase of the count for compounds of three or more elements, and in parentheses the factor on records in random order within cells. Refined by coordination: every orbit split by the coordination numbers of its atoms, with neighbours counted within $(1+\delta)$ times the shortest distance. COD dates: each MP material that the COD record to 2024 also holds takes the year and publication of the earliest COD entry of that material, and the 84 whose COD year falls after 2016 are left out; earlier dates: the earlier of the two years. --, not computed.}\label{tab:geom}
\resizebox{\textwidth}{!}{\begin{tabular}{llrrrrrrrll}\toprule
Record & Variant & $S$ & 1970s & 2010--16 & Change & Stationary & Within cells & Share (\%) & OR, $\geq$3 elements & Use law\\\midrule
\multicolumn{11}{l}{\emph{Prototypes}}\\
MP & Main labels and dates & 16{,}666 & 0.333 & 0.370 & $+$11\% & $-$38\% & $-$11\% & 55 & 0.34 (0.30--0.40) & 0.39 (0.21)\\
MP & Canonical labels & 15{,}502 & 0.313 & 0.340 & $+$9\% & $-$40\% & $-$11\% & 60 & 0.30 (0.26--0.35) & 0.36 (0.20)\\
MP & Refined by coordination, $\delta=0.10$ & 27{,}038 & 0.518 & 0.635 & $+$23\% & $-$23\% & $+$7\% & 66 & 0.56 (0.48--0.66) & 0.54 (0.23)\\
MP & Refined by coordination, $\delta=0.25$ & 28{,}051 & 0.534 & 0.672 & $+$26\% & $-$22\% & $+$10\% & 66 & 0.60 (0.51--0.71) & 0.56 (0.23)\\
MP & One entry per composition and prototype & 16{,}666 & 0.338 & 0.374 & $+$11\% & $-$37\% & $-$9\% & 59 & 0.33 (0.28--0.38) & --\\
MP & COD dates where both records hold the material & 16{,}655 & 0.340 & 0.365 & $+$7\% & $-$39\% & $-$13\% & 57 & 0.33 (0.28--0.38) & 0.38 (0.21)\\
MP & Earlier of the MP and COD dates & 16{,}666 & 0.333 & 0.371 & $+$11\% & $-$38\% & $-$11\% & 55 & 0.35 (0.31--0.41) & --\\
COD & Main labels and dates & 10{,}925 & 0.479 & 0.499 & $+$4\% & $-$34\% & $-$8\% & 69 & 0.32 (0.26--0.40) & 0.31 (0.20)\\
COD & Canonical labels & 10{,}393 & 0.465 & 0.466 & 0\% & $-$36\% & $-$9\% & 75 & 0.28 (0.23--0.34) & 0.27 (0.19)\\
\addlinespace
\multicolumn{11}{l}{\emph{Frameworks}}\\
MP & Main labels and dates & 9{,}257 & 0.193 & 0.163 & $-$15\% & $-$49\% & $-$38\% & 31 & 0.35 (0.31--0.41) & 0.44 (0.26)\\
MP & Canonical labels & 8{,}067 & 0.173 & 0.133 & $-$23\% & $-$51\% & $-$41\% & 35 & 0.29 (0.25--0.34) & 0.39 (0.25)\\
MP & Refined by coordination, $\delta=0.10$ & 25{,}765 & 0.499 & 0.603 & $+$21\% & $-$26\% & $+$4\% & 65 & 0.57 (0.49--0.67) & 0.54 (0.22)\\
MP & Refined by coordination, $\delta=0.25$ & 27{,}042 & 0.518 & 0.648 & $+$25\% & $-$23\% & $+$9\% & 66 & 0.62 (0.53--0.73) & 0.56 (0.23)\\
MP & One entry per composition and prototype & 9{,}257 & 0.196 & 0.165 & $-$16\% & $-$48\% & $-$37\% & 33 & 0.34 (0.30--0.40) & --\\
MP & COD dates where both records hold the material & 9{,}251 & 0.198 & 0.161 & $-$19\% & $-$50\% & $-$40\% & 33 & 0.33 (0.29--0.39) & 0.43 (0.26)\\
MP & Earlier of the MP and COD dates & 9{,}257 & 0.193 & 0.164 & $-$15\% & $-$49\% & $-$38\% & 32 & 0.36 (0.31--0.42) & --\\
COD & Main labels and dates & 6{,}765 & 0.316 & 0.261 & $-$17\% & $-$45\% & $-$34\% & 40 & 0.32 (0.27--0.39) & 0.39 (0.26)\\
COD & Canonical labels & 6{,}141 & 0.294 & 0.223 & $-$24\% & $-$47\% & $-$37\% & 43 & 0.26 (0.21--0.32) & 0.34 (0.25)\\
\bottomrule\end{tabular}}
\end{table}

\begin{table}[p]\centering\footnotesize
\caption{Scan of the symmetry tolerance. All labels were recomputed at each tolerance; the main text uses 0.1~\AA. $n$, materials labelled at the tolerance; $S$, distinct labels; novelty rates of the 1960s and of 2010--2016; fixed mix and fixed rates, the counterfactual rates of 2010--2016 with the mix, or with the within-class rates, of the four orbit classes of the 1960s; last column, median number of occupied orbits of the materials of 2010--2016.}\label{tab:symprec}
\resizebox{\textwidth}{!}{\begin{tabular}{rrrrrrrrrrrr}\toprule
Tolerance (\AA) & $n$ & \shortstack{Prototypes,\\$S$} & 1960s & 2010--16 & fixed mix & fixed rates & \shortstack{Frameworks,\\$S$} & 1960s & 2010--16 & fixed mix & \shortstack{Median\\orbits}\\\midrule
0.001 & 49{,}224 & 17{,}616 & 0.271 & 0.378 & 0.200 & 0.551 & 9{,}683 & 0.192 & 0.160 & 0.107 & 9\\
0.01 & 49{,}224 & 17{,}036 & 0.251 & 0.375 & 0.189 & 0.550 & 9{,}445 & 0.176 & 0.163 & 0.102 & 9\\
0.03 & 49{,}224 & 16{,}837 & 0.247 & 0.371 & 0.189 & 0.549 & 9{,}341 & 0.172 & 0.162 & 0.104 & 9\\
0.1 & 49{,}224 & 16{,}666 & 0.240 & 0.370 & 0.187 & 0.542 & 9{,}257 & 0.167 & 0.163 & 0.105 & 9\\
0.2 & 49{,}224 & 16{,}549 & 0.239 & 0.368 & 0.185 & 0.540 & 9{,}204 & 0.166 & 0.163 & 0.105 & 9\\
0.3 & 49{,}224 & 16{,}481 & 0.239 & 0.366 & 0.184 & 0.539 & 9{,}167 & 0.166 & 0.162 & 0.104 & 9\\
\bottomrule\end{tabular}}
\end{table}

\begin{table}[p]\centering\footnotesize
\caption{Stability of the labels. Top: compounds of the COD determined in two or more publications; column 2, compounds; column 3, share of compounds whose determinations all carry one prototype label (\%); column 4, entries; column 5, share of entries carrying the modal prototype and the modal framework of their compound (\%); column 6, share carrying the modal prototype among entries published before 1990 and from 1990. Middle: the change of the novelty rate from the 1970s to 2010--2016 if every entry off the modal label of its compound were a split founding a spurious label, with the instability of all entries of each orbit class (bound) or of the entries of the era (before 1990 for the 1970s, from 1990 for 2010--2016), against the observed change and the stationary reference. Bottom: compositions that carry exactly one label in each record; shares with the same prototype, framework and space group, and with the same prototype among those with the same space group (\%); the bottom block's columns are, in order, $n$ and these four shares.}\label{tab:stability}
\resizebox{\textwidth}{!}{\begin{tabular}{lrrrll}\toprule
Class & Compounds & One label (\%) & Entries & Modal prototype / framework (\%) & Modal prototype, before / from 1990 (\%)\\\midrule
\multicolumn{6}{l}{\emph{COD: compounds (reduced composition and space group) determined in two or more publications, one entry per publication}}\\
1--3 orbits & 1{,}590 & 91.8 & 4{,}455 & 96.3 / 96.3 & 98.0 / 90.4\\
4--6 orbits & 813 & 87.0 & 2{,}072 & 94.2 / 94.6 & 96.3 / 91.8\\
7--11 orbits & 449 & 87.5 & 1{,}089 & 94.3 / 94.6 & 95.3 / 93.5\\
$\geq$12 orbits & 425 & 83.5 & 981 & 90.5 / 90.9 & 91.9 / 89.6\\
All & 3{,}277 & & & & \\
\addlinespace\multicolumn{6}{l}{\emph{Worst case: every entry off the modal label a split founding a spurious label (change from the 1970s to 2010--2016)}}\\
MP, prototypes & observed $+$11\% & bound $+$10\% & bound by era $+$1\% & stationary $-$38\% & \\
MP, frameworks & observed $-$15\% & bound $-$29\% & bound by era $-$45\% & stationary $-$49\% & \\
COD, prototypes & observed $+$4\% & bound $+$3\% & bound by era $-$2\% & stationary $-$34\% & \\
COD, frameworks & observed $-$17\% & bound $-$26\% & bound by era $-$33\% & stationary $-$45\% & \\
\addlinespace\multicolumn{6}{l}{\emph{MP (relaxed) against COD (as published): reduced compositions with exactly one label in each record}}\\
1--3 orbits & 3{,}804 & 92.4 & 92.6 & 99.2 & 93.2\\
4--6 orbits & 4{,}498 & 92.9 & 93.5 & 99.0 & 93.8\\
7--11 orbits & 3{,}727 & 95.3 & 95.9 & 99.5 & 95.8\\
$\geq$12 orbits & 4{,}014 & 96.7 & 96.9 & 99.2 & 97.5\\
All & 16{,}043 & 94.3 & 94.7 & 99.2 & 95.0\\
\bottomrule\end{tabular}}
\end{table}

\begin{table}[p]\centering\footnotesize
\caption{The two records against each other. A material is a reduced composition with a prototype label; MP, the Materials Project record. The dates of a shared material are its first-report years in the two records.}\label{tab:overlap}
\begin{tabular}{p{0.5\textwidth}p{0.42\textwidth}}\toprule
Quantity & Value\\\midrule
Materials in the Materials Project record & 49{,}224\\
Materials in the COD record (to 2024) & 26{,}919\\
Materials in both & 19{,}786 (73.5\% of COD, 40.8\% of MP)\\
\addlinespace\multicolumn{2}{l}{\emph{Dates of the shared materials}}\\
Same year & 83.2\%\\
Within 1, 2, 5, 10 years & 85.0, 86.2, 88.4, 91.2\%\\
COD later by more than 5 years & 11.1\%\\
MP later by more than 5 years & 0.5\%\\
Mean absolute difference; correlation of the years & 2.55 years; 0.90\\
Same year, by decade of the MP date & 1920s 50\%, 1930s 72\%, 1940s 53\%, 1950s 60\%, 1960s 65\%, 1970s 79\%, 1980s 86\%, 1990s 89\%, 2000s 97\%, 2010s 95\%\\
\addlinespace\multicolumn{2}{l}{\emph{Compositions and labels}}\\
Reduced compositions in MP, in COD, in both & 43{,}029, 23{,}890, 19{,}213\\
Shared compositions with a common prototype, framework, stoichiometry and space group & 94.1, 94.5, 99.0\%\\
Prototypes in MP, in COD (to 2016), in both, in either & 16{,}666, 11{,}938 (10{,}925), 8{,}533, 20{,}071\\
Frameworks in MP, in COD (to 2016), in both, in either & 9{,}257, 7{,}242 (6{,}765), 5{,}510, 10{,}989\\
Shared prototypes founded in the same decade; COD later by more than 10 years; MP later by more than 10 years & 80.1; 12.2; 1.3\%\\
COD prototypes first reported after 2016, of which already in MP & 1{,}013, 127\\
COD frameworks first reported after 2016, of which already in MP & 477, 109\\
\addlinespace\multicolumn{2}{l}{\emph{The computed catalogue}}\\
Catalogue prototypes absent from the MP record; of these in COD; first dated after 2016 & 33{,}944; 126; 18\\
Catalogue frameworks absent from the MP record; of these in COD & 4{,}560; 137\\
\bottomrule\end{tabular}
\end{table}

\begin{table}[p]\centering\footnotesize
\caption{Novelty by how a material's date was recorded. A material is re-referenced within $F$ years when one of its references carries a year after its first and at most $F$ years later; the outcome is complete for materials dated up to $2016-F$, so these groups compare the 1960s with the 2000s and have equal follow-up in every decade. The last two groups are those of Supplementary Note~\ref{note:dating} (any later reference year, unequal follow-up). Columns: materials; last decade compared; share of the decade's materials in the group in the 1960s and in the last decade (\%); share of the group's materials with one or two elements (\%); prototype novelty rates; odds of novelty in the last decade relative to the 1960s for compounds of three or more elements (prototypes, frameworks) and for elements and binaries (prototypes), with novelty judged against the whole record (logistic regressions as in Supplementary Table~\ref{tab:hetero}; 95\% intervals from standard errors clustered by publication).}\label{tab:datingfu}
\resizebox{\textwidth}{!}{\begin{tabular}{lrlcccccc}\toprule
Group & $n$ & \shortstack{Last\\decade} & \shortstack{Share of decade\\(\%)} & \shortstack{1--2 elements\\(\%)} & \shortstack{Prototype rate,\\1960s / last} & \shortstack{OR prototypes,\\$\geq$3 elements} & \shortstack{OR frameworks,\\$\geq$3 elements} & \shortstack{OR prototypes,\\1--2 elements}\\\midrule
Re-referenced within 5 years & 4{,}436 & 2000s & 19 / 6 & 71 / 12 & 0.18 / 0.25 & 0.23 (0.15--0.33) & 0.27 (0.18--0.42) & 2.47 (1.28--4.75)\\
Not re-referenced within 5 years & 40{,}833 & 2000s & 81 / 94 & 46 / 5 & 0.26 / 0.38 & 0.41 (0.35--0.47) & 0.44 (0.38--0.50) & 1.87 (1.43--2.44)\\
Several reference years (any) & 11{,}615 & 2010--16 & 52 / 3 & 60 / 12 & 0.19 / 0.28 & 0.48 (0.31--0.75) & 0.53 (0.32--0.89) & 4.95 (1.96--12.51)\\
One reference year & 37{,}609 & 2010--16 & 48 / 97 & 41 / 5 & 0.30 / 0.37 & 0.32 (0.27--0.38) & 0.34 (0.29--0.41) & 1.70 (1.22--2.37)\\
Re-referenced within 10 years & 5{,}881 & 2000s & 26 / 6 & 68 / 10 & 0.18 / 0.26 & 0.25 (0.18--0.36) & 0.31 (0.21--0.46) & 2.63 (1.33--5.20)\\
Not re-referenced within 10 years & 34{,}786 & 2000s & 74 / 64 & 45 / 6 & 0.26 / 0.39 & 0.41 (0.36--0.48) & 0.44 (0.38--0.51) & 1.90 (1.41--2.56)\\
\bottomrule\end{tabular}}
\end{table}

\begin{table}[p]\centering\footnotesize
\caption{The COD record with the entries of partial or mixed occupancy, labelled through their average structures (Methods; Supplementary Note~\ref{note:disorder}). Novelty rates of the 1970s and of 2010--2016 and their change, the stationary reference (mean of 100 random orders; 200 for the ordered record) and the odds of novelty in 2010--2016 relative to the 1960s for compounds of three or more elements (logistic regressions as in Supplementary Table~\ref{tab:hetero}; 95\% intervals from standard errors clustered by publication). The last variant leaves out entries in which two sites lie closer than 0.9~\AA. Founders of the ordered record preceded by a disordered entry with the same label, as a percentage of the founders of each decade: prototypes, 1960s 2.6, 1970s 2.0, 1980s 2.2, 1990s 4.2, 2000s 3.5, 2010--16 2.7; frameworks, 1960s 4.0, 1970s 4.9, 1980s 5.8, 1990s 10.0, 2000s 8.9, 2010--16 9.8.}\label{tab:disorder}
\resizebox{\textwidth}{!}{\begin{tabular}{lrrrrrrl}\toprule
Labels & 1970s & 2010--16 & Change & \shortstack{Stationary,\\1970s} & \shortstack{Stationary,\\2010--16} & Change & \shortstack{OR 2010--16,\\$\geq$3 elements}\\\midrule
\multicolumn{8}{l}{\emph{Ordered entries (COD record) (24{,}962 materials)}}\\
Prototypes & 0.479 & 0.499 & $+$4\% & 0.493 & 0.324 & $-$34\% & 0.32 (0.26--0.40)\\
Frameworks & 0.316 & 0.261 & $-$17\% & 0.310 & 0.171 & $-$45\% & 0.32 (0.27--0.39)\\
\addlinespace
\multicolumn{8}{l}{\emph{Ordered and disordered entries (46{,}253 materials, 21{,}291 with disorder, 18{,}679 prototypes)}}\\
Prototypes & 0.439 & 0.474 & $+$8\% & 0.479 & 0.305 & $-$36\% & 0.39 (0.34--0.46)\\
Frameworks & 0.296 & 0.257 & $-$13\% & 0.308 & 0.161 & $-$48\% & 0.37 (0.32--0.43)\\
\addlinespace
\multicolumn{8}{l}{\emph{Without positional disorder (41{,}530 materials, 16{,}568 with disorder, 15{,}516 prototypes)}}\\
Prototypes & 0.416 & 0.437 & $+$5\% & 0.436 & 0.275 & $-$37\% & 0.36 (0.31--0.43)\\
Frameworks & 0.275 & 0.225 & $-$18\% & 0.272 & 0.142 & $-$48\% & 0.33 (0.28--0.39)\\
\bottomrule\end{tabular}}
\end{table}

\begin{table}[p]\centering\scriptsize
\caption{Founders of recurring labels, the counterpart of structure types in the sense of the ICSD, which contain at least two compounds: materials whose label is new and is adopted by at least one further material within ten years. The outcome is complete for founders reported up to 2006 in the records to 2016, whose decades end with the 2000s (2000--2006), and up to 2014 in the merged record to 2024, whose last decade is 2010--2014. References as in Supplementary Table~\ref{tab:rates}, from 200 random orders. Median orbit count and share of materials with four or more elements among all materials of the decade and among the founders of recurring prototypes. Odds of founding a recurring label in the last decade relative to the 1960s within subsets (logistic regressions as in Supplementary Table~\ref{tab:hetero}; 95\% intervals from standard errors clustered by publication).}\label{tab:recur}
\begin{tabular}{lrrrrrr}\toprule
Quantity & 1960s & 1970s & 1980s & 1990s & 2000s & 2010s\\\midrule
\multicolumn{7}{l}{\emph{Materials Project, prototypes}: 13{,}538 founded to 2006, 3{,}323 recurring within 10 years}\\
Founding a recurring label, per material & 0.077 & 0.088 & 0.074 & 0.080 & 0.077 & --\\
\quad stationary reference & 0.093 & 0.058 & 0.041 & 0.031 & 0.023 & --\\
\quad reference within cells & 0.080 & 0.071 & 0.054 & 0.051 & 0.043 & --\\
Founding any new label, per material & 0.240 & 0.333 & 0.326 & 0.360 & 0.381 & --\\
Share of new labels that recur & 0.321 & 0.265 & 0.227 & 0.221 & 0.202 & --\\
Median orbit count, all materials & 3 & 5 & 6 & 7 & 8 & --\\
\quad founders of recurring labels & 6 & 7 & 8 & 9 & 11 & --\\
Four or more elements, all materials (\%) & 10 & 23 & 26 & 42 & 52 & --\\
\quad founders of recurring labels (\%) & 19 & 31 & 43 & 59 & 62 & --\\
\multicolumn{7}{l}{\quad Odds, 2000s against 1960s: all 0.54 (0.47--0.63); 1--2 elements 0.70 (0.43--1.14);}\\
\multicolumn{7}{l}{\quad $\geq$3 elements 0.52 (0.44--0.61); $\geq$4 orbits and $\geq$3 elements 0.50 (0.42--0.60)}\\
\addlinespace
\multicolumn{7}{l}{\emph{Materials Project, frameworks}: 7{,}831 founded to 2006, 2{,}526 recurring within 10 years}\\
Founding a recurring label, per material & 0.070 & 0.071 & 0.054 & 0.052 & 0.047 & --\\
\quad stationary reference & 0.080 & 0.044 & 0.028 & 0.020 & 0.015 & --\\
\quad reference within cells & 0.075 & 0.061 & 0.040 & 0.034 & 0.027 & --\\
Founding any new label, per material & 0.167 & 0.193 & 0.179 & 0.190 & 0.187 & --\\
Share of new labels that recur & 0.417 & 0.368 & 0.300 & 0.276 & 0.249 & --\\
\multicolumn{7}{l}{\quad Odds, 2000s against 1960s: all 0.32 (0.27--0.39); 1--2 elements 0.46 (0.25--0.82);}\\
\multicolumn{7}{l}{\quad $\geq$3 elements 0.31 (0.26--0.38); $\geq$4 orbits and $\geq$3 elements 0.29 (0.24--0.35)}\\
\addlinespace
\multicolumn{7}{l}{\emph{Crystallography Open Database, prototypes}: 8{,}663 founded to 2006, 1{,}759 recurring within 10 years}\\
Founding a recurring label, per material & 0.082 & 0.094 & 0.072 & 0.100 & 0.076 & --\\
\quad stationary reference & 0.090 & 0.060 & 0.044 & 0.047 & 0.034 & --\\
\quad reference within cells & 0.071 & 0.076 & 0.058 & 0.068 & 0.048 & --\\
Founding any new label, per material & 0.308 & 0.479 & 0.452 & 0.467 & 0.413 & --\\
Share of new labels that recur & 0.265 & 0.197 & 0.160 & 0.215 & 0.183 & --\\
\multicolumn{7}{l}{\quad Odds, 2000s against 1960s: all 0.54 (0.44--0.67); 1--2 elements 0.70 (0.39--1.27);}\\
\multicolumn{7}{l}{\quad $\geq$3 elements 0.46 (0.37--0.57); $\geq$4 orbits and $\geq$3 elements 0.45 (0.35--0.57)}\\
\addlinespace
\multicolumn{7}{l}{\emph{Crystallography Open Database, frameworks}: 5{,}591 founded to 2006, 1{,}513 recurring within 10 years}\\
Founding a recurring label, per material & 0.087 & 0.095 & 0.060 & 0.074 & 0.051 & --\\
\quad stationary reference & 0.091 & 0.054 & 0.036 & 0.035 & 0.024 & --\\
\quad reference within cells & 0.076 & 0.076 & 0.052 & 0.053 & 0.036 & --\\
Founding any new label, per material & 0.243 & 0.316 & 0.280 & 0.278 & 0.234 & --\\
Share of new labels that recur & 0.358 & 0.301 & 0.213 & 0.265 & 0.219 & --\\
\multicolumn{7}{l}{\quad Odds, 2000s against 1960s: all 0.29 (0.23--0.36); 1--2 elements 0.47 (0.24--0.90);}\\
\multicolumn{7}{l}{\quad $\geq$3 elements 0.25 (0.20--0.31); $\geq$4 orbits and $\geq$3 elements 0.22 (0.17--0.28)}\\
\addlinespace
\multicolumn{7}{l}{\emph{Merged record to 2024, prototypes}: 18{,}531 founded to 2014, 3{,}985 recurring within 10 years}\\
Founding a recurring label, per material & 0.071 & 0.084 & 0.072 & 0.080 & 0.073 & 0.062\\
\quad stationary reference & 0.090 & 0.057 & 0.041 & 0.032 & 0.023 & 0.011\\
\quad reference within cells & 0.077 & 0.069 & 0.053 & 0.051 & 0.041 & 0.022\\
Founding any new label, per material & 0.246 & 0.345 & 0.339 & 0.375 & 0.397 & 0.407\\
Share of new labels that recur & 0.290 & 0.243 & 0.213 & 0.213 & 0.183 & 0.152\\
Median orbit count, all materials & 3 & 5 & 6 & 7 & 8 & 9\\
\quad founders of recurring labels & 6 & 7 & 7 & 9 & 11 & 12\\
Four or more elements, all materials (\%) & 10 & 23 & 27 & 42 & 53 & 61\\
\quad founders of recurring labels (\%) & 18 & 30 & 43 & 58 & 64 & 74\\
\multicolumn{7}{l}{\quad Odds, 2010s against 1960s: all 0.45 (0.38--0.53); 1--2 elements 0.41 (0.18--0.94);}\\
\multicolumn{7}{l}{\quad $\geq$3 elements 0.43 (0.36--0.51); $\geq$4 orbits and $\geq$3 elements 0.41 (0.34--0.50)}\\
\addlinespace
\multicolumn{7}{l}{\emph{Merged record to 2024, frameworks}: 10{,}341 founded to 2014, 3{,}000 recurring within 10 years}\\
Founding a recurring label, per material & 0.065 & 0.070 & 0.053 & 0.055 & 0.046 & 0.035\\
\quad stationary reference & 0.080 & 0.045 & 0.030 & 0.022 & 0.015 & 0.007\\
\quad reference within cells & 0.072 & 0.061 & 0.041 & 0.036 & 0.027 & 0.014\\
Founding any new label, per material & 0.172 & 0.202 & 0.186 & 0.199 & 0.197 & 0.183\\
Share of new labels that recur & 0.375 & 0.347 & 0.284 & 0.277 & 0.234 & 0.193\\
\multicolumn{7}{l}{\quad Odds, 2010s against 1960s: all 0.24 (0.20--0.30); 1--2 elements 0.13 (0.04--0.42);}\\
\multicolumn{7}{l}{\quad $\geq$3 elements 0.23 (0.19--0.29); $\geq$4 orbits and $\geq$3 elements 0.21 (0.17--0.26)}\\
\bottomrule\end{tabular}
\end{table}

\begin{table}[p]\centering\scriptsize
\caption{The founders of each decade whose prototypes were adopted within ten years by materials from the most other publications in the merged record to 2024 (ties broken by the number of adopting materials); the first of each decade is shown in Supplementary Fig.~\ref{fig:templates}d--i. A founder is the first material of its prototype in the record, dated by the earlier of its years in the two records; adopters are the later materials with the same prototype reported within ten years, and other publications those reporting them other than the founder's. Framework: new, or the first material on the framework with its year. Formulas as in the source database (Materials Project or COD), labels as in Methods.}\label{tab:templates}
\resizebox{\textwidth}{!}{\begin{tabular}{llrlrrrrl}\toprule
Decade & Founder & Year & Prototype label & Orbits & Elements & Adopters & Publications & Framework\\\midrule
\textbf{1960s} & ZrAlNi & 1966 & \texttt{ABC\_189\_bAcAfBgC} & 4 & 3 & 169 & 43 & Ni$_{2}$P (1938)\\
 & Th(NiGe)$_{2}$ & 1964 & \texttt{A2B2C\_139\_aCdAeB} & 3 & 3 & 155 & 33 & BaAl$_{4}$ (1935)\\
 & Nd$_{5}$Ge$_{4}$ & 1966 & \texttt{A5B4\_62\_cAcBcBdAdAdB} & 6 & 2 & 43 & 17 & Al$_{2}$Si(O$_{2}$F)$_{2}$ (1928)\\
 & Ho$_{2}$Co$_{7}$ & 1965 & \texttt{A7B2\_166\_bAcAcAcBcBeAhA} & 7 & 2 & 26 & 17 & new\\
\addlinespace
\textbf{1970s} & GdMnB$_{4}$ & 1970 & \texttt{A4BC\_55\_gBgChAhAhAhA} & 6 & 3 & 52 & 15 & new\\
 & La(FeP$_{3}$)$_{4}$ & 1977 & \texttt{A12B4C\_204\_aCcBgA} & 3 & 3 & 42 & 13 & new\\
 & BaNiSn$_{3}$ & 1978 & \texttt{A3BC\_107\_aAaBaCbA} & 4 & 3 & 49 & 12 & new\\
 & U$_{2}$Co$_{3}$Si$_{5}$ & 1977 & \texttt{A5B3C2\_72\_aBbAgAjAjBjC} & 6 & 3 & 26 & 11 & new\\
\addlinespace
\textbf{1980s} & Sr(Ni$_{2}$B)$_{6}$ & 1980 & \texttt{A12B6C\_166\_aCgAhAhB} & 4 & 3 & 19 & 19 & new\\
 & Nd$_{3}$Sn$_{13}$Rh$_{4}$ & 1980 & \texttt{A13B4C3\_223\_aAdCeBkA} & 4 & 3 & 22 & 13 & new\\
 & BaY$_{2}$CuO$_{5}$ & 1982 & \texttt{A5B2CD\_62\_cAcBcBcCcDdAdA} & 7 & 4 & 17 & 13 & ZnN$_{3}$Cl$_{5}$ (1944)\\
 & O$_{5}$NiBaNd$_{2}$ & 1986 & \texttt{A5B2CD\_71\_aCcDdAjBlA} & 5 & 4 & 17 & 13 & new\\
\addlinespace
\textbf{1990s} & KZrCuS$_{3}$ & 1992 & \texttt{A3BCD\_63\_aBcAcCcDfA} & 5 & 4 & 31 & 14 & YAl$_{4}$Ni (1972)\\
 & Nd$_{6}$Fe$_{13}$Si & 1990 & \texttt{A13B6C\_140\_aCdAfBkAlAlAlB} & 7 & 3 & 42 & 10 & new\\
 & RbNa$_{2}$NiO$_{2}$ & 1993 & \texttt{A2B2CD\_139\_aCbDdAeB} & 4 & 4 & 34 & 9 & Zr$_{2}$H$_{3}$Pd (1980)\\
 & KFe(SeO$_{3}$)$_{2}$ & 1993 & \texttt{A6B2CD\_62\_cAcAcBcBcCcDdAdA} & 8 & 4 & 10 & 9 & K$_{2}$SN$_{2}$O$_{5}$ (1949)\\
\addlinespace
\textbf{2000s} & Sm$_{4}$MgRh & 2007 & \texttt{A4BC\_216\_eAeBeCfAgA} & 5 & 3 & 31 & 11 & new\\
 & RbGd$_{2}$CuSe$_{4}$ & 2000 & \texttt{A4B2CD\_63\_aAcAcCcDfAfB} & 6 & 4 & 16 & 9 & Ca$_{3}$C$_{3}$Cl$_{2}$ (1991)\\
 & RbSm$_{2}$Ag$_{3}$Se$_{5}$ & 2000 & \texttt{A5B3C2D\_63\_cAcBcDfAfAfBfC} & 7 & 4 & 19 & 8 & Y$_{3}$ReB$_{7}$ (1976)\\
 & BaNpPH$_{2}$O$_{7}$ & 2006 & \texttt{A7B2CDE\_14\_eAeAeAeAeAeAeAeBeBeCeDeE} & 12 & 5 & 7 & 7 & VSO$_{10}$ (1956)\\
\addlinespace
\textbf{2010--14} & Ba$_{2}$InBiS$_{5}$ & 2011 & \texttt{A5B2CD\_36\_aAaAaAaAaAaBaBaCaD} & 9 & 4 & 18 & 6 & La$_{2}$Fe$_{2}$S$_{5}$ (1968)\\
 & HoSi$_{3}$ & 2011 & \texttt{A3B\_139\_dBeBiAmA} & 4 & 2 & 6 & 5 & new\\
 & O$_{14}$S$_{2}$CuTe$_{2}$Ho$_{2}$ & 2013 & \texttt{A14B2C2D2E\_2\_bEiAiAiAiAiAiAiAiBiCiD} & 11 & 5 & 22 & 3 & new\\
 & K$_{2}$Zn$_{5}$As$_{4}$ & 2012 & \texttt{A5B4C2\_63\_cAeCfAfBgAgB} & 6 & 3 & 6 & 3 & new\\
\bottomrule\end{tabular}}
\end{table}

\begin{table}[p]\centering\footnotesize
\caption{Structures of the GNoME catalogue (554{,}054) and experimental materials of 2010--2016 (5{,}656) by their standing relative to the experimental record that precedes them (the whole record for the catalogue, the record before 2010 for the experimental materials): known prototype, new decoration of a known framework, new framework (\% of structures), by number of occupied orbits. Last row: each set reweighted to the other's mix over the 40 cells of the grid of orbit count (10 classes) and element count (4 classes), using cells with at least 30 structures, which carry 99.9\% and 99.9\% of the weights. The experimental materials of 2010--2016 contain 2{,}090 distinct new prototypes and 923 distinct new frameworks; distinct new labels in random and matched sets of catalogue structures are in Supplementary Table~\ref{tab:catalogues}.}\label{tab:gnomecmp}
\begin{tabular}{lrrrrrr}\toprule
 & \multicolumn{3}{c}{GNoME catalogue} & \multicolumn{3}{c}{Experimental, 2010--16}\\
Orbits & known & \shortstack{new\\decoration} & \shortstack{new\\framework} & known & \shortstack{new\\decoration} & \shortstack{new\\framework}\\\midrule
All & 11.6 & 30.8 & 57.6 & 52.7 & 25.7 & 21.6\\
1--3 & 87.3 & 4.4 & 8.3 & 88.9 & 2.8 & 8.3\\
4--6 & 31.7 & 26.9 & 41.4 & 71.6 & 12.3 & 16.1\\
7--11 & 11.2 & 23.2 & 65.6 & 53.2 & 23.4 & 23.5\\
$\geq$12 & 2.1 & 36.8 & 61.1 & 31.0 & 42.1 & 27.0\\
\addlinespace
Reweighted to the other's mix & 25.3 & 26.6 & 48.1 & 43.7 & 31.6 & 24.7\\
\bottomrule\end{tabular}
\end{table}

\begin{table}[p]\centering\footnotesize
\caption{The GNoME catalogue of stable structures labelled with the code used for the experimental record, by number of occupied orbits. Columns 5--7: share of the catalogue's structures whose prototype occurs in the experimental record, whose prototype is new but whose framework occurs in it, and whose framework is new. Last two columns: experimental prototypes of the class and the share of them that occur in the catalogue. The catalogue has 7{,}769 frameworks, of which 4{,}560 do not occur in the experimental record. Space groups $Pm$, $P1$, $Amm2$ and $Cm$ hold 44.4\% of the catalogue, 0.8\% of the experimental materials of 2010--2016 and 0.7\% of the whole experimental record; structures with all atoms on general positions are 17.7\% of the catalogue and 27.3\% of the experimental materials of 2010--2016.}\label{tab:gnome}
\resizebox{\textwidth}{!}{\begin{tabular}{lrrrrrrrr}\toprule
Orbits & Structures & Prototypes & \shortstack{Prototypes not in\\the experimental record} & \shortstack{Known\\prototype (\%)} & \shortstack{New\\decoration (\%)} & \shortstack{New\\framework (\%)} & \shortstack{Experimental\\prototypes} & \shortstack{In the\\catalogue (\%)}\\\midrule
1--3 & 5{,}921 & 370 & 117 & 87.3 & 4.4 & 8.3 & 1{,}058 & 23.9\\
4--6 & 116{,}390 & 4{,}922 & 3{,}535 & 31.7 & 26.9 & 41.4 & 3{,}695 & 37.5\\
7--11 & 147{,}902 & 10{,}686 & 9{,}426 & 11.2 & 23.2 & 65.6 & 4{,}473 & 28.2\\
$\geq$12 & 283{,}841 & 21{,}693 & 20{,}866 & 2.1 & 36.8 & 61.1 & 7{,}440 & 11.1\\
All & 554{,}054 & 37{,}671 & 33{,}944 & 11.6 & 30.8 & 57.6 & 16{,}666 & --\\
\bottomrule\end{tabular}}
\end{table}

\begin{table}[p]\centering\scriptsize
\caption{Distinct new labels in sets of computed structures matched to the experimental materials of 2010--2016 (Supplementary Note~\ref{note:gnome}). Matched sets: 200 draws of catalogue structures with the number of experimental materials in each of the 40 cells of the grid; a cell without catalogue structures is left out (one cell with four experimental materials, so that the GNoME sets hold 5,652 structures), and a cell with fewer catalogue structures than experimental materials is drawn with replacement. Random sets: draws of the same total size without regard to the cells. A catalogue structure is new relative to the whole experimental record and an experimental material relative to the materials dated before 2010, except in the last row of each block, where the catalogue is also judged against the materials dated before 2010. Means and 95\% ranges over the draws. Last column: share of the structures of the matched sets that lie on a new framework (\%), against 22\% of the experimental materials. MP, theoretical: the active entries of the Materials Project without an ICSD identifier.}\label{tab:catalogues}
\resizebox{\textwidth}{!}{\begin{tabular}{lrrrrlllll}\toprule
 & \multicolumn{3}{c}{Experimental, 2010--16} & \multicolumn{3}{c}{Matched sets} & \multicolumn{2}{c}{Random sets} & \\
Structures & $n$ & \shortstack{New\\prototypes} & \shortstack{New\\frameworks} & Size & \shortstack{New\\prototypes} & \shortstack{New\\frameworks} & \shortstack{New\\prototypes} & \shortstack{New\\frameworks} & \shortstack{On a new\\framework (\%)}\\\midrule
\multicolumn{10}{l}{\emph{GNoME}}\\
All & 5{,}656 & 2{,}090 & 923 & 5{,}652 & 2{,}760 (2{,}709--2{,}817) & 790 (757--824) & 3{,}001 (2{,}936--3{,}065) & 755 (722--789) & 48\\
At least one orbit on a special position & 4{,}111 & 1{,}475 & 846 & 4{,}107 & 1{,}963 (1{,}916--2{,}004) & 700 (670--727) & 2{,}290 (2{,}243--2{,}339) & 701 (668--734) & 52\\
Without $Pm$, $P1$, $Amm2$ and $Cm$ & 5{,}611 & 2{,}053 & 906 & 5{,}607 & 2{,}393 (2{,}338--2{,}446) & 795 (760--829) & 2{,}454 (2{,}394--2{,}508) & 789 (758--817) & 49\\
Catalogue judged against the record before 2010 & 5{,}656 & 2{,}090 & 923 & 5{,}652 & 2{,}817 (2{,}758--2{,}876) & 840 (804--882) & 3{,}042 (2{,}984--3{,}101) & 798 (764--835) & 51\\
\addlinespace
\multicolumn{10}{l}{\emph{MP, theoretical}}\\
All & 5{,}656 & 2{,}090 & 923 & 5{,}656 & 2{,}449 (2{,}389--2{,}510) & 1{,}230 (1{,}181--1{,}272) & 2{,}298 (2{,}240--2{,}364) & 1{,}146 (1{,}102--1{,}192) & 41\\
At least one orbit on a special position & 4{,}111 & 1{,}475 & 846 & 4{,}111 & 1{,}810 (1{,}760--1{,}854) & 1{,}157 (1{,}120--1{,}200) & 1{,}603 (1{,}542--1{,}655) & 1{,}051 (1{,}000--1{,}096) & 50\\
Without $Pm$, $P1$, $Amm2$ and $Cm$ & 5{,}611 & 2{,}053 & 906 & 5{,}611 & 2{,}340 (2{,}293--2{,}396) & 1{,}305 (1{,}252--1{,}353) & 1{,}931 (1{,}869--1{,}992) & 1{,}128 (1{,}086--1{,}178) & 40\\
Catalogue judged against the record before 2010 & 5{,}656 & 2{,}090 & 923 & 5{,}656 & 2{,}482 (2{,}421--2{,}547) & 1{,}278 (1{,}229--1{,}332) & 2{,}319 (2{,}261--2{,}382) & 1{,}191 (1{,}142--1{,}240) & 43\\
\addlinespace
\multicolumn{10}{l}{\emph{MP, theoretical within 50 meV per atom}}\\
All & 5{,}656 & 2{,}090 & 923 & 5{,}656 & 2{,}275 (2{,}224--2{,}327) & 1{,}197 (1{,}153--1{,}238) & 2{,}110 (2{,}051--2{,}162) & 1{,}107 (1{,}063--1{,}154) & 36\\
At least one orbit on a special position & 4{,}111 & 1{,}475 & 846 & 4{,}111 & 1{,}673 (1{,}629--1{,}713) & 1{,}069 (1{,}027--1{,}111) & 1{,}482 (1{,}434--1{,}527) & 982 (940--1{,}025) & 41\\
Without $Pm$, $P1$, $Amm2$ and $Cm$ & 5{,}611 & 2{,}053 & 906 & 5{,}611 & 2{,}158 (2{,}110--2{,}201) & 1{,}227 (1{,}187--1{,}267) & 1{,}785 (1{,}733--1{,}837) & 1{,}050 (1{,}009--1{,}099) & 35\\
Catalogue judged against the record before 2010 & 5{,}656 & 2{,}090 & 923 & 5{,}656 & 2{,}312 (2{,}264--2{,}360) & 1{,}248 (1{,}206--1{,}286) & 2{,}139 (2{,}072--2{,}199) & 1{,}154 (1{,}107--1{,}199) & 38\\
\bottomrule\end{tabular}}
\end{table}

\begin{table}[p]\centering\scriptsize
\caption{Poisson regressions of the number of new uses of an existing prototype in a five-year window (76{,}816 prototype--window pairs, 1950--2014) on the logarithms of its cumulative number of uses $k$, its age and one plus its uses in the preceding window. Fixed effects as given in the first column; the cells are those of the grid of orbit count and element count. For the record as dated, $\pm$ is the standard error; for the redrawn records it is the standard deviation over 20 records.}\label{tab:reuse}
\begin{tabular}{llrrr}\toprule
Fixed effects & Record & $\ln k$ & $\ln$ age & $\ln(1+\mathrm{recent})$\\\midrule
\multicolumn{5}{l}{\emph{All materials} (25{,}966 events)}\\
window & record as dated & 0.722 $\pm$ 0.023 & -0.051 $\pm$ 0.025 & 0.523 $\pm$ 0.025\\
 & years shuffled over all materials & 1.164 $\pm$ 0.009 & 0.114 $\pm$ 0.009 & -0.127 $\pm$ 0.014\\
 & redrawn from all materials & 1.356 $\pm$ 0.014 & -0.326 $\pm$ 0.011 & -0.180 $\pm$ 0.016\\
 & redrawn within the cell & 0.815 $\pm$ 0.011 & -0.168 $\pm$ 0.008 & 0.470 $\pm$ 0.015\\
 & redrawn within cell and family & 0.811 $\pm$ 0.013 & -0.174 $\pm$ 0.009 & 0.478 $\pm$ 0.018\\
window $\times$ cell & record as dated & 0.795 $\pm$ 0.023 & -0.044 $\pm$ 0.027 & 0.385 $\pm$ 0.029\\
 & years shuffled over all materials & 1.118 $\pm$ 0.009 & 0.102 $\pm$ 0.011 & -0.094 $\pm$ 0.015\\
 & redrawn from all materials & 1.324 $\pm$ 0.013 & -0.356 $\pm$ 0.011 & -0.155 $\pm$ 0.017\\
 & redrawn within the cell & 1.256 $\pm$ 0.013 & -0.307 $\pm$ 0.008 & -0.099 $\pm$ 0.018\\
 & redrawn within cell and family & 1.132 $\pm$ 0.017 & -0.271 $\pm$ 0.010 & 0.067 $\pm$ 0.022\\
window $\times$ cell $\times$ family & record as dated & 0.826 $\pm$ 0.025 & -0.051 $\pm$ 0.032 & 0.315 $\pm$ 0.031\\
 & years shuffled over all materials & 1.100 $\pm$ 0.010 & 0.127 $\pm$ 0.010 & -0.089 $\pm$ 0.014\\
 & redrawn from all materials & 1.300 $\pm$ 0.013 & -0.324 $\pm$ 0.011 & -0.139 $\pm$ 0.017\\
 & redrawn within the cell & 1.241 $\pm$ 0.014 & -0.280 $\pm$ 0.009 & -0.091 $\pm$ 0.018\\
 & redrawn within cell and family & 1.220 $\pm$ 0.020 & -0.278 $\pm$ 0.012 & -0.073 $\pm$ 0.026\\
\addlinespace
\multicolumn{5}{l}{\emph{One event per publication and prototype} (18{,}610 events)}\\
window & record as dated & 0.795 $\pm$ 0.028 & -0.055 $\pm$ 0.018 & 0.573 $\pm$ 0.027\\
 & years shuffled over all materials & 1.146 $\pm$ 0.012 & 0.192 $\pm$ 0.009 & -0.102 $\pm$ 0.016\\
 & redrawn from all materials & 1.366 $\pm$ 0.014 & -0.173 $\pm$ 0.009 & -0.160 $\pm$ 0.019\\
 & redrawn within the cell & 0.898 $\pm$ 0.010 & -0.074 $\pm$ 0.007 & 0.404 $\pm$ 0.016\\
 & redrawn within cell and family & 0.887 $\pm$ 0.009 & -0.079 $\pm$ 0.009 & 0.429 $\pm$ 0.012\\
window $\times$ cell & record as dated & 0.960 $\pm$ 0.022 & -0.084 $\pm$ 0.017 & 0.350 $\pm$ 0.025\\
 & years shuffled over all materials & 1.096 $\pm$ 0.013 & 0.179 $\pm$ 0.010 & -0.065 $\pm$ 0.018\\
 & redrawn from all materials & 1.328 $\pm$ 0.015 & -0.197 $\pm$ 0.008 & -0.129 $\pm$ 0.018\\
 & redrawn within the cell & 1.267 $\pm$ 0.014 & -0.180 $\pm$ 0.009 & -0.081 $\pm$ 0.019\\
 & redrawn within cell and family & 1.204 $\pm$ 0.011 & -0.171 $\pm$ 0.009 & 0.018 $\pm$ 0.018\\
window $\times$ cell $\times$ family & record as dated & 0.988 $\pm$ 0.023 & -0.091 $\pm$ 0.019 & 0.292 $\pm$ 0.027\\
 & years shuffled over all materials & 1.078 $\pm$ 0.013 & 0.206 $\pm$ 0.009 & -0.061 $\pm$ 0.019\\
 & redrawn from all materials & 1.306 $\pm$ 0.014 & -0.168 $\pm$ 0.008 & -0.112 $\pm$ 0.020\\
 & redrawn within the cell & 1.258 $\pm$ 0.015 & -0.159 $\pm$ 0.009 & -0.077 $\pm$ 0.019\\
 & redrawn within cell and family & 1.258 $\pm$ 0.010 & -0.166 $\pm$ 0.009 & -0.082 $\pm$ 0.020\\
\addlinespace
\multicolumn{5}{l}{\emph{Publications by authors new to the prototype} (12{,}414 events)}\\
window & record as dated & 0.787 $\pm$ 0.025 & 0.041 $\pm$ 0.018 & 0.339 $\pm$ 0.029\\
 & years shuffled over all materials & 0.988 $\pm$ 0.012 & 0.348 $\pm$ 0.012 & -0.155 $\pm$ 0.018\\
 & redrawn from all materials & 1.230 $\pm$ 0.023 & -0.051 $\pm$ 0.013 & -0.190 $\pm$ 0.031\\
 & redrawn within the cell & 0.786 $\pm$ 0.016 & 0.028 $\pm$ 0.012 & 0.325 $\pm$ 0.026\\
 & redrawn within cell and family & 0.787 $\pm$ 0.017 & 0.015 $\pm$ 0.011 & 0.327 $\pm$ 0.027\\
window $\times$ cell & record as dated & 0.944 $\pm$ 0.021 & 0.040 $\pm$ 0.018 & 0.135 $\pm$ 0.027\\
 & years shuffled over all materials & 0.943 $\pm$ 0.012 & 0.361 $\pm$ 0.016 & -0.112 $\pm$ 0.018\\
 & redrawn from all materials & 1.196 $\pm$ 0.024 & -0.055 $\pm$ 0.015 & -0.151 $\pm$ 0.033\\
 & redrawn within the cell & 1.133 $\pm$ 0.017 & -0.038 $\pm$ 0.013 & -0.110 $\pm$ 0.028\\
 & redrawn within cell and family & 1.083 $\pm$ 0.018 & -0.038 $\pm$ 0.011 & -0.031 $\pm$ 0.030\\
window $\times$ cell $\times$ family & record as dated & 0.989 $\pm$ 0.021 & -0.000 $\pm$ 0.019 & 0.097 $\pm$ 0.027\\
 & years shuffled over all materials & 0.947 $\pm$ 0.014 & 0.332 $\pm$ 0.017 & -0.094 $\pm$ 0.020\\
 & redrawn from all materials & 1.196 $\pm$ 0.025 & -0.069 $\pm$ 0.014 & -0.124 $\pm$ 0.038\\
 & redrawn within the cell & 1.150 $\pm$ 0.018 & -0.059 $\pm$ 0.013 & -0.098 $\pm$ 0.032\\
 & redrawn within cell and family & 1.143 $\pm$ 0.020 & -0.067 $\pm$ 0.012 & -0.099 $\pm$ 0.033\\
\bottomrule\end{tabular}
\end{table}

\end{document}